\documentclass[aps,prapplied,twocolumn,superscriptaddress,longbibliography,floatfix]{revtex4-2}

\usepackage{fontspec}
\usepackage{amsmath,amssymb,bm}
\usepackage{graphicx}
\usepackage[dvipsnames]{xcolor}
\usepackage{tikz}

\usepackage{alltt}
\usepackage{newfloat}
\DeclareFloatingEnvironment[fileext=lol,placement={tbp},name=Listing]{listing}
\input{pygments-style}
\newcounter{codeline}
\newcommand{\codeln}{\leavevmode\stepcounter{codeline}%
  \llap{{\rmfamily\tiny\arabic{codeline}}\hspace{\dimexpr4pt+\fboxsep+\fboxrule\relax}}}
\newsavebox{\codebox}
\newenvironment{juliacode}
  {\par\noindent\setcounter{codeline}{0}\setlength{\fboxrule}{0.3pt}%
   \begin{lrbox}{\codebox}%
   \begin{minipage}{\dimexpr\linewidth-2\fboxsep-2\fboxrule\relax}%
   \raggedright\footnotesize\begin{alltt}}
  {\end{alltt}\end{minipage}\end{lrbox}\fbox{\usebox{\codebox}}\par}

\usepackage{booktabs}
\usepackage[colorlinks=true,allcolors=blue]{hyperref}
\usepackage{enumitem}
\usepackage{float}

\makeatletter
\ifdefined\journaledition
  \def\src#1#{\@gobble}
  \def\eqsrc#1#{\link@skip}
  \def\link@skip#1{\ignorespaces}
  \def\srclink#1#{\@secondoftwo}
  \def\srctest#1#{\@gobble}
  \let\filelink\@secondoftwo
  \let\srcdemo\@gobble
  \def\docapi#1#{\@gobble}
  \def\doclink#1#{\@secondoftwo}
  \def\docseclink#1#{\@secondoftwo}
  \def\docsec#1#{\@gobble}
  \def\eqdocsec#1#{\link@skip}
\else
  \@ifpackageloaded{hyperref}{}{\PackageError{paper links}{link-marks.tex needs
    hyperref}{Load hyperref before \string.}}
  \@ifpackageloaded{xcolor}{}{\PackageError{paper links}{link-marks.tex needs
    xcolor}{Load xcolor before \string.}}
  \definecolor{srcink}{HTML}{0F6E6E}
  \definecolor{srcbg}{HTML}{DDF1EF}
  \newcommand{\srcbreak}{\penalty100 }
  \newcommand{\link@ground}[1]{{\color{srcbg}\vrule height .78em depth .28em width #1}}
  \newcommand{\srcpiece}[1]{\setbox\z@\hbox{#1}\rlap{\link@ground{\wd\z@}}\box\z@}
  \newcommand{\linkbase}[1]{\gdef\link@base{#1}}
  \newcommand{\linkanchor}[5][]{%
    \expandafter\gdef\csname link@#2@#3@#1\endcsname{#5}%
    \expandafter\gdef\csname linkshown@#2@#3@#1\endcsname{#4}}
\linkbase{https://brittonlab.github.io/Bifrost.jl-docs/v1.0/}
\linkanchor{api}{BendSegment}{\srcpiece{BendSegment}}{api/path-geometry/\#Bifrost.PathGeometry.BendSegment}
\linkanchor{api}{BudgetNotMetError}{\srcpiece{BudgetNotMetError}}{api/path-integral/\#Bifrost.Utils.BudgetNotMetError}
\linkanchor{api}{CatenarySegment}{\srcpiece{CatenarySegment}}{api/path-geometry/\#Bifrost.PathGeometry.CatenarySegment}
\linkanchor{api}{CrossSectionReport}{\srcpiece{CrossSectionReport}}{api/fiber-cross-section/\#Bifrost.FiberCS.CrossSectionReport}
\linkanchor[struct]{api}{Fiber}{\srcpiece{Fiber}}{api/fiber-path/\#Bifrost.FiberPath.Fiber}
\linkanchor[path::PathModel]{api}{FiberModel}{\srcpiece{FiberModel}}{api/fiber-path/\#Bifrost.FiberPath.FiberModel-Tuple\%7BPathModel\%7D}
\linkanchor[struct]{api}{FiberModel}{\srcpiece{FiberModel}}{api/fiber-path/\#Bifrost.FiberPath.FiberModel}
\linkanchor{api}{HelixSegment}{\srcpiece{HelixSegment}}{api/path-geometry/\#Bifrost.PathGeometry.HelixSegment}
\linkanchor{api}{JonesMatrix}{\srcpiece{JonesMatrix}}{api/polarization-math/\#Bifrost.PolarizationMath.JonesMatrix}
\linkanchor{api}{MetaAdd}{\srcpiece{MetaAdd}}{api/path-geometry/\#Bifrost.PathGeometry.MetaAdd}
\linkanchor{api}{MetaMul}{\srcpiece{MetaMul}}{api/path-geometry/\#Bifrost.PathGeometry.MetaMul}
\linkanchor{api}{MuellerMatrix}{\srcpiece{MuellerMatrix}}{api/polarization-math/\#Bifrost.PolarizationMath.MuellerMatrix}
\linkanchor{api}{Nickname}{\srcpiece{Nickname}}{api/path-geometry/\#Bifrost.PathGeometry.Nickname}
\linkanchor{api}{OutputBudgets}{\srcpiece{OutputBudgets}}{api/path-integral/\#Bifrost.PathIntegral.OutputBudgets}
\linkanchor{api}{ParticleGroup}{\srcpiece{ParticleGroup}}{api/utils/\#Bifrost.Utils.ParticleGroup}
\linkanchor{api}{ParticleGroupSolution}{\srcpiece{ParticleGroupSolution}}{api/utils/\#Bifrost.Utils.ParticleGroupSolution}
\linkanchor{api}{PathModel}{\srcpiece{PathModel}}{api/path-geometry/\#Bifrost.PathGeometry.PathModel}
\linkanchor{api}{PropagationProblem}{\srcpiece{PropagationProblem}}{api/path-integral/\#Bifrost.PathIntegral.PropagationProblem}
\linkanchor{api}{PropagationSolution}{\srcpiece{PropagationSolution}}{api/path-integral/\#Bifrost.PathIntegral.PropagationSolution}
\linkanchor{api}{SMF28}{\srcpiece{SMF28}}{api/fiber-cross-section/\#Bifrost.FiberCS.SMF28-Tuple\%7B\%7D}
\linkanchor{api}{SolveLimits}{\srcpiece{SolveLimits}}{api/path-integral/\#Bifrost.PathIntegral.SolveLimits}
\linkanchor{api}{SolverParams}{\srcpiece{SolverParams}}{api/path-integral/\#Bifrost.PathIntegral.SolverParams}
\linkanchor{api}{StepIndexCrossSection}{\srcpiece{StepIndexCrossSection}}{api/fiber-cross-section/\#Bifrost.FiberCS.StepIndexCrossSection}
\linkanchor{api}{StokesVector}{\srcpiece{StokesVector}}{api/polarization-math/\#Bifrost.PolarizationMath.StokesVector}
\linkanchor{api}{StraightSegment}{\srcpiece{StraightSegment}}{api/path-geometry/\#Bifrost.PathGeometry.StraightSegment}
\linkanchor{api}{_frechet_2x2_coeffs}{\srcpiece{\_frechet\_}\srcbreak\srcpiece{2x2\_}\srcbreak\srcpiece{coeffs}}{paper-linked-internals/\#Bifrost.PathIntegral._frechet_2x2_coeffs}
\linkanchor{api}{_generator_Kω_material}{\srcpiece{\_generator\_}\srcbreak\srcpiece{K$\omega$\_}\srcbreak\srcpiece{material}}{paper-linked-internals/\#Bifrost.FiberPath._generator_K\%CF\%89_material}
\linkanchor{api}{_numerical_aperture}{\srcpiece{\_numerical\_}\srcbreak\srcpiece{aperture}}{api/fiber-cross-section/\#Bifrost.FiberCS._numerical_aperture-Tuple\%7BStepIndexCrossSection\%2C\%20Any\%2C\%20Any\%7D}
\linkanchor{api}{_path_spin_phase}{\srcpiece{\_path\_}\srcbreak\srcpiece{spin\_}\srcbreak\srcpiece{phase}}{paper-linked-internals/\#Bifrost.PathGeometry._path_spin_phase}
\linkanchor{api}{_propagate_interval_sensitivity!}{\srcpiece{\_propagate\_}\srcbreak\srcpiece{interval\_}\srcbreak\srcpiece{sensitivity!}}{paper-linked-internals/\#Bifrost.PathIntegral._propagate_interval_sensitivity\%21}
\linkanchor{api}{_resolve_thermal_and_tension}{\srcpiece{\_resolve\_}\srcbreak\srcpiece{thermal\_}\srcbreak\srcpiece{and\_}\srcbreak\srcpiece{tension}}{paper-linked-internals/\#Bifrost.FiberPath._resolve_thermal_and_tension}
\linkanchor{api}{_scale_length_fields}{\srcpiece{\_scale\_}\srcbreak\srcpiece{length\_}\srcbreak\srcpiece{fields}}{paper-linked-internals/\#Bifrost.PathGeometry._scale_length_fields}
\linkanchor{api}{_sensitivity_update}{\srcpiece{\_sensitivity\_}\srcbreak\srcpiece{update}}{paper-linked-internals/\#Bifrost.PathIntegral._sensitivity_update}
\linkanchor{api}{_β_sq_shift_bend_mode_factor}{\srcpiece{\_$\beta$\_}\srcbreak\srcpiece{sq\_}\srcbreak\srcpiece{shift\_}\srcbreak\srcpiece{bend\_}\srcbreak\srcpiece{mode\_}\srcbreak\srcpiece{factor}}{paper-linked-internals/\#Bifrost.FiberCS._\%CE\%B2_sq_shift_bend_mode_factor}
\linkanchor{api}{aeff}{\srcpiece{aeff}}{api/fiber-cross-section/\#Bifrost.FiberCS.aeff-Tuple\%7BAny\%7D}
\linkanchor{api}{bend!}{\srcpiece{bend!}}{api/path-geometry/\#Bifrost.PathGeometry.bend\%21-Tuple\%7BPathBuilder\%7D}
\linkanchor{api}{catenary!}{\srcpiece{catenary!}}{api/path-geometry/\#Bifrost.PathGeometry.catenary\%21-Tuple\%7BPathBuilder\%7D}
\linkanchor{api}{cross_section_report}{\srcpiece{cross\_}\srcbreak\srcpiece{section\_}\srcbreak\srcpiece{report}}{api/fiber-cross-section/\#Bifrost.FiberCS.cross_section_report-Tuple\%7BStepIndexCrossSection\%7D}
\linkanchor{api}{cutoff_wavelength}{\srcpiece{cutoff\_}\srcbreak\srcpiece{wavelength}}{api/fiber-cross-section/\#Bifrost.FiberCS.cutoff_wavelength-Tuple\%7BStepIndexCrossSection\%2C\%20Any\%7D}
\linkanchor{api}{dgd}{\srcpiece{dgd}}{api/polarization-math/\#Bifrost.PolarizationMath.dgd-Tuple\%7BAbstractMatrix\%2C\%20AbstractMatrix\%7D}
\linkanchor{api}{eigenpolarizations}{\srcpiece{eigenpolarizations}}{api/polarization-math/\#Bifrost.PolarizationMath.eigenpolarizations-Tuple\%7BJonesMatrix\%7D}
\linkanchor{api}{helix!}{\srcpiece{helix!}}{api/path-geometry/\#Bifrost.PathGeometry.helix\%21-Tuple\%7BPathBuilder\%7D}
\linkanchor{api}{jumpto!}{\srcpiece{jumpto!}}{api/path-geometry/\#Bifrost.PathGeometry.jumpto\%21-Tuple\%7BPathBuilder\%7D}
\linkanchor{api}{labframe!}{\srcpiece{labframe!}}{api/path-geometry/\#Bifrost.PathGeometry.labframe\%21-Tuple\%7BPathModel\%7D}
\linkanchor{api}{newparticle!}{\srcpiece{newparticle!}}{api/utils/\#Bifrost.Utils.newparticle\%21-Tuple\%7BParticleGroup\%2C\%20Any\%2C\%20Any\%7D}
\linkanchor{api}{rotator!}{\srcpiece{rotator!}}{api/path-geometry/\#Bifrost.PathGeometry.rotator\%21-Tuple\%7BPathBuilder\%2C\%20PolOperator\%7D}
\linkanchor[fiber::Fiber]{api}{scalarize}{\srcpiece{scalarize}}{api/fiber-path/\#Bifrost.FiberPath.scalarize-Tuple\%7BFiber\%2C\%20Integer\%7D}
\linkanchor{api}{sinhc}{\srcpiece{sinhc}}{api/path-integral/\#Bifrost.PathIntegral.sinhc-Tuple\%7BAny\%7D}
\linkanchor[group::ParticleGroup]{api}{solve}{\srcpiece{solve}}{api/utils/\#CommonSolve.solve-Tuple\%7BParticleGroup\%7D}
\linkanchor[model::FiberModel]{api}{solve}{\srcpiece{solve}}{api/fiber-path/\#CommonSolve.solve-Tuple\%7BFiberModel\%7D}
\linkanchor[problem::PropagationProblem]{api}{solve}{\srcpiece{solve}}{api/path-integral/\#CommonSolve.solve-Tuple\%7BPropagationProblem\%7D}
\linkanchor{api}{spin_phase}{\srcpiece{spin\_}\srcbreak\srcpiece{phase}}{api/path-geometry/\#Bifrost.PathGeometry.spin_phase-Tuple\%7BPath\%2C\%20Real\%7D}
\linkanchor{api}{straight!}{\srcpiece{straight!}}{api/path-geometry/\#Bifrost.PathGeometry.straight\%21-Tuple\%7BPathBuilder\%7D}
\linkanchor{api}{twist_phase}{\srcpiece{twist\_}\srcbreak\srcpiece{phase}}{api/path-geometry/\#Bifrost.PathGeometry.twist_phase-Tuple\%7BPath\%2C\%20Real\%7D}
\linkanchor{api}{β_shift_stress_bend}{\srcpiece{$\beta$\_}\srcbreak\srcpiece{shift\_}\srcbreak\srcpiece{stress\_}\srcbreak\srcpiece{bend}}{api/fiber-cross-section/\#Bifrost.FiberCS.\%CE\%B2_shift_stress_bend-Tuple\%7BStepIndexCrossSection\%2C\%20Any\%2C\%20Any\%7D}
\linkanchor{demo}{berry.jl}{\srcpiece{berry.jl}}{publications/2026_julia_release/notebooks/berry.html}
\linkanchor{demo}{connectors.jl}{\srcpiece{connectors.jl}}{publications/2026_julia_release/notebooks/connectors.html}
\linkanchor{demo}{drift.jl}{\srcpiece{drift.jl}}{publications/2026_julia_release/notebooks/drift.html}
\linkanchor{demo}{paddles.jl}{\srcpiece{paddles.jl}}{publications/2026_julia_release/notebooks/paddles.html}
\linkanchor{demo}{route-frame.jl}{\srcpiece{route-}\srcbreak\srcpiece{frame.jl}}{publications/2026_julia_release/notebooks/route-frame.html}
\linkanchor{demo}{smf28.jl}{\srcpiece{smf28.jl}}{publications/2026_julia_release/notebooks/smf28.html}
\linkanchor{demo}{smf28_table.jl}{\srcpiece{smf28\_}\srcbreak\srcpiece{table.jl}}{publications/2026_julia_release/notebooks/smf28_table.html}
\linkanchor{demo}{spin-bend.jl}{\srcpiece{spin-}\srcbreak\srcpiece{bend.jl}}{publications/2026_julia_release/notebooks/spin-bend.html}
\linkanchor{demo}{spin-constant.jl}{\srcpiece{spin-}\srcbreak\srcpiece{constant.jl}}{publications/2026_julia_release/notebooks/spin-constant.html}
\linkanchor{demo}{spin-pmd.jl}{\srcpiece{spin-}\srcbreak\srcpiece{pmd.jl}}{publications/2026_julia_release/notebooks/spin-pmd.html}
\linkanchor{demo}{spin-sinusoidal.jl}{\srcpiece{spin-}\srcbreak\srcpiece{sinusoidal.jl}}{publications/2026_julia_release/notebooks/spin-sinusoidal.html}
\linkanchor{demo}{spin-thermal.jl}{\srcpiece{spin-}\srcbreak\srcpiece{thermal.jl}}{publications/2026_julia_release/notebooks/spin-thermal.html}
\linkanchor{sec}{2.-Free-propagation-parallel-transports-the-field}{\srcpiece{docs}}{frame-and-gauge/\#2.-Free-propagation-parallel-transports-the-field}
\linkanchor{sec}{6.-The-anchor-e_1(0)-and-continuity}{\srcpiece{docs}}{frame-and-gauge/\#6.-The-anchor-e_1\%280\%29-and-continuity}
\linkanchor{sec}{A-step-that-stays-unitary}{\srcpiece{docs}}{numerics/\#A-step-that-stays-unitary}
\linkanchor{sec}{A-twisted-fiber-with-an-elliptical-core}{\srcpiece{docs}}{propagation-equation/\#A-twisted-fiber-with-an-elliptical-core}
\linkanchor{sec}{Breakpoints}{\srcpiece{docs}}{numerics/\#Breakpoints}
\linkanchor{sec}{Choosing-the-step}{\srcpiece{docs}}{numerics/\#Choosing-the-step}
\linkanchor{sec}{How-the-mode-weighs-a-change-of-the-core}{\srcpiece{docs}}{materials-and-waveguide/\#How-the-mode-weighs-a-change-of-the-core}
\linkanchor{sec}{Integrating-in-the-frame-of-the-core}{\srcpiece{docs}}{numerics/\#Integrating-in-the-frame-of-the-core}
\linkanchor{sec}{Principal-states-and-the-differential-group-delay}{\srcpiece{docs}}{observables/\#Principal-states-and-the-differential-group-delay}
\linkanchor{sec}{Shifts-common-to-both-polarizations}{\srcpiece{docs}}{birefringence-mechanisms/\#Shifts-common-to-both-polarizations}
\linkanchor{sec}{Spin-the-fiber}{\srcpiece{docs}}{how-to/build-a-path/\#Spin-the-fiber}
\linkanchor{sec}{Stage-2-—-one-grid-for-M-domains}{\srcpiece{docs}}{solve-workflow/\#Stage-2-\%E2\%80\%94-one-grid-for-M-domains}
\linkanchor{sec}{Stage-3-—-the-ensemble-generator}{\srcpiece{docs}}{solve-workflow/\#Stage-3-\%E2\%80\%94-the-ensemble-generator}
\linkanchor{sec}{The-change-of-variables,-step-by-step}{\srcpiece{docs}}{solve-workflow/\#The-change-of-variables\%2C-step-by-step}
\linkanchor{sec}{The-common-phase}{\srcpiece{docs}}{observables/\#The-common-phase}
\linkanchor{sec}{The-curve}{\srcpiece{docs}}{connectors/\#The-curve}
\linkanchor{sec}{The-expansion-joint}{\srcpiece{docs}}{connectors/\#The-expansion-joint}
\linkanchor{sec}{The-generator}{\srcpiece{docs}}{propagation-equation/\#The-generator}
\linkanchor{sec}{The-transported-(Bishop)-frame}{\srcpiece{docs}}{path-geometry/\#The-transported-\%28Bishop\%29-frame}
\linkanchor{sec}{Thermal-stress-around-an-elliptical-core}{\srcpiece{docs}}{birefringence-mechanisms/\#Thermal-stress-around-an-elliptical-core}
\linkanchor{sec}{Twist}{\srcpiece{docs}}{birefringence-mechanisms/\#Twist}
\linkanchor{sec}{Two-axes,-one-frame}{\srcpiece{docs}}{frame-and-gauge/\#Two-axes\%2C-one-frame}
\linkanchor{sec}{What-the-accuracy-budgets-promise}{\srcpiece{docs}}{numerics/\#What-the-accuracy-budgets-promise}
\linkanchor{sec}{birefringence-bending}{\srcpiece{docs}}{birefringence-mechanisms/\#birefringence-bending}
\linkanchor{sec}{birefringence-ellipticity}{\srcpiece{docs}}{birefringence-mechanisms/\#birefringence-ellipticity}
\linkanchor{sec}{frame-bend-axis}{\srcpiece{docs}}{frame-and-gauge/\#frame-bend-axis}
\linkanchor{sec}{theory-materials-glass}{\srcpiece{docs}}{materials-and-waveguide/\#theory-materials-glass}
\linkanchor{sec}{theory-materials-waveguide}{\srcpiece{docs}}{materials-and-waveguide/\#theory-materials-waveguide}
\linkanchor[exact effective length]{test}{test_barlow-1981-ao-spun-twisted-fiber.jl}{\srcpiece{test}}{publications/2026_julia_release/tests/\#2026_julia_release-test-test_barlow-1981-ao-spun-twisted-fiber-exact-effective-length}
\linkanchor[twisted birefringent fibre]{test}{test_barlow-1981-ao-spun-twisted-fiber.jl}{\srcpiece{test}}{publications/2026_julia_release/tests/\#2026_julia_release-test-test_barlow-1981-ao-spun-twisted-fiber-twisted-birefringent-fibre}
\linkanchor[out-of-plane axis is slow]{test}{test_birefringence_signs.jl}{\srcpiece{test}}{publications/2026_julia_release/tests/\#2026_julia_release-test-test_birefringence_signs-out-of-plane-axis-is-slow}
\linkanchor[orthonormal over a mixed path]{test}{test_bishop_frame.jl}{\srcpiece{test}}{publications/2026_julia_release/tests/\#2026_julia_release-test-test_bishop_frame-orthonormal-over-a-mixed-path}
\linkanchor[zero twist about the tangent]{test}{test_bishop_frame.jl}{\srcpiece{test}}{publications/2026_julia_release/tests/\#2026_julia_release-test-test_bishop_frame-zero-twist-about-the-tangent}
\linkanchor[PolarizationMath vs pypolar]{test}{test_compare_pypolar.jl}{\srcpiece{test}}{publications/2026_julia_release/tests/\#2026_julia_release-test-test_compare_pypolar-polarizationmath-vs-pypolar}
\linkanchor[literature validation]{test}{test_fiber_cross_section.jl}{\srcpiece{test}}{publications/2026_julia_release/tests/\#2026_julia_release-test-test_fiber_cross_section-literature-validation}
\linkanchor[SMF28 datasheet validation]{test}{test_fiber_presets.jl}{\srcpiece{test}}{publications/2026_julia_release/tests/\#2026_julia_release-test-test_fiber_presets-smf28-datasheet-validation}
\linkanchor[coefficient is g]{test}{test_fiber_twist_validation.jl}{\srcpiece{test}}{publications/2026_julia_release/tests/\#2026_julia_release-test-test_fiber_twist_validation-coefficient-is-g}
\linkanchor[Laming]{test}{test_laming-1989-jlt-spun-fiber-sensors.jl}{\srcpiece{test}}{publications/2026_julia_release/tests/\#2026_julia_release-test-test_laming-1989-jlt-spun-fiber-sensors-laming}
\linkanchor[hand-built scalar ensemble]{test}{test_mcm_correctness.jl}{\srcpiece{test}}{publications/2026_julia_release/tests/\#2026_julia_release-test-test_mcm_correctness-hand-built-scalar-ensemble}
\linkanchor[scalar pins]{test}{test_propagation_pins.jl}{\srcpiece{test}}{publications/2026_julia_release/tests/\#2026_julia_release-test-test_propagation_pins-scalar-pins}
\linkanchor[splitting of the helical modes]{test}{test_przhiyalkovskiy-2020-jlt-bent-spun-fiber.jl}{\srcpiece{test}}{publications/2026_julia_release/tests/\#2026_julia_release-test-test_przhiyalkovskiy-2020-jlt-bent-spun-fiber-splitting-of-the-helical-modes}
\linkanchor[first-order DGD growth rate]{test}{test_spun_fiber_modulated.jl}{\srcpiece{test}}{publications/2026_julia_release/tests/\#2026_julia_release-test-test_spun_fiber_modulated-first-order-dgd-growth-rate}
\linkanchor[no circular birefringence]{test}{test_spun_fiber_modulated.jl}{\srcpiece{test}}{publications/2026_julia_release/tests/\#2026_julia_release-test-test_spun_fiber_modulated-no-circular-birefringence}
\linkanchor[Tomita and Chiao 1986 Fig. 3 rotation]{test}{test_tomita-1986-prl-helical-fiber-rotation.jl}{\srcpiece{test}}{publications/2026_julia_release/tests/\#2026_julia_release-test-test_tomita-1986-prl-helical-fiber-rotation-tomita-and-chiao-1986-fig-3-rotation}
\linkanchor[rotation is the solid angle]{test}{test_tomita-1986-prl-helical-fiber-rotation.jl}{\srcpiece{test}}{publications/2026_julia_release/tests/\#2026_julia_release-test-test_tomita-1986-prl-helical-fiber-rotation-rotation-is-the-solid-angle}
\linkanchor[3.6 mol]{test}{test_validation_deroh2018.jl}{\srcpiece{test}}{publications/2026_julia_release/tests/\#2026_julia_release-test-test_validation_deroh2018-3-6-mol}

  \newcommand{\link@to}[4]{%
    \@ifundefined{link@#1@#2@#3}{\PackageError{paper links}{No link anchor for
      \detokenize{#2} [\detokenize{#3}]}{Run the paper's paper/tools/render.sh.}}{%
    \href{\link@base\csname link@#1@#2@#3\endcsname}{%
      \begingroup\color{srcink}#4\endgroup}}}
  \newcommand{\link@button}[3]{\link@gap\link@to{#1}{#2}{#3}{\link@ground{.15em}%
    \csname linkshown@#1@#2@#3\endcsname\link@ground{.15em}}\def\link@gap{, }}
  \newcommand{\link@named}[2]{\link@button{api}{#1}{#2}}
  \newcommand{\link@apibuttons}[2]{\@for\link@name:=#2\do{%
    \expandafter\link@named\expandafter{\link@name}{#1}}}
  \newcommand{\link@open}{\begingroup\footnotesize\def\link@gap{}[}
  \newcommand{\link@close}{]\endgroup}
  \newcommand{\link@next}{\@ifnextchar\src{\link@joinapi}{\@ifnextchar\docapi{%
    \link@joinapi}{\@ifnextchar\docsec{\link@joinsec}{\link@close}}}}
  \newcommand{\link@joinapi}[1]{\link@moreapi}
  \newcommand{\link@moreapi}[2][]{\link@apibuttons{#1}{#2}\link@next}
  \newcommand{\link@joinsec}[1]{\link@moresec}
  \newcommand{\link@moresec}[2][]{\link@button{sec}{#1}{}\link@next}
  \newcommand{\src}[2][]{\unskip\ \link@open\link@apibuttons{#1}{#2}\link@next}
  \let\docapi\src
  \newcommand{\docsec}[2][]{\unskip\ \link@open\link@button{sec}{#1}{}\link@next}
  \newcommand{\srctest}[2][]{\unskip\ \link@open\link@button{test}{#2}{#1}\link@next}
  \newcommand{\srclink}[3][]{\link@to{api}{#2}{#1}{\setbox\z@\hbox{#3}%
    \rlap{\smash{\link@ground{\wd\z@}}}\box\z@}}
  \let\doclink\srclink
  \newcommand{\docseclink}[3][]{\link@to{sec}{#1}{}{#3}}
  \newcommand{\filelink}[2]{\link@to{file}{#1}{}{#2}}
  \newcommand{\link@demo}[1]{\link@button{demo}{#1}{}}
  \DeclareRobustCommand{\srcdemo}[1]{\unskip\ The demonstration source is \link@open
    \@for\link@name:=#1\do{\expandafter\link@demo\expandafter{\link@name}}\link@close.}
  \newcommand{\link@display}[1]{\par\nobreak\vskip-\belowdisplayskip\vskip1pt
    {\raggedleft\noindent\link@open#1\link@close\par}%
    \nobreak\vskip3pt\noindent\ignorespaces}
  \newcommand{\eqsrc}[2][]{\link@display{\link@apibuttons{#1}{#2}}}
  \newcommand{\eqdocsec}[2][]{\link@display{\link@button{sec}{#1}{}}}
\fi
\makeatother

\newcommand{\dd}{\mathrm{d}}
\newcommand{\That}{\hat{T}}
\newcommand{\kvec}{\bm{k}}
\newcommand{\eone}{\bm{e}_1}
\newcommand{\etwo}{\bm{e}_2}
\newcommand{\Lret}{\mathcal{L}}
\newcommand{\Ccirc}{\mathcal{C}}
\newcommand{\Dbeta}{\Delta\beta}

\newcommand{\bifjl}{Bifrost.jl}
\newcommand{\bifrostdoi}{\url{https://doi.org/10.5281/zenodo.25160271}}
\newcommand{\code}[1]{\texttt{#1}}

\begin{document}

\title{Modeling polarization in spun, arbitrarily routed optical fiber with Bifrost.jl}

\author{Patrick R. Banner}
\affiliation{Department of Physics, Swarthmore College, Swarthmore, PA, USA}

\author{Prakriti Shahi}
\affiliation{Department of Physics, University of Maryland, College Park, MD, USA}
\affiliation{Joint Quantum Institute, National Institute of Standards and Technology and
  University of Maryland, College Park, MD, USA}

\author{Joseph W. Britton}
\email{britton@umd.edu}
\affiliation{Department of Physics, University of Maryland, College Park, MD, USA}
\affiliation{CCDC Army Research Laboratory, Adelphi, MD, USA}
\affiliation{Quantum Technology Center, University of Maryland, College Park, MD, USA}

\date{\today}

\begin{abstract}
The polarization of light leaving an optical fiber depends on how the fiber was drawn, how it is routed, and its environment. Many established models of fiber polarization dynamics have few or no physical inputs, making it challenging to connect changes in output polarization to physical mechanisms. In particular, most models fail to model fiber spinning, used in most commercial telecommunications fiber, in a way that is continuous and connected to a spin profile. We present \bifjl{}, an open-source Julia package that models polarization in fiber from physical parameters, including a three-dimensional route, a step-index cross section of specified glasses, fiber temperature, segment tension and twist, and spin, which enters as a continuous rotation of the core's birefringence axes. We adaptively integrate over the fiber to find its Jones matrix, and we do so following a parallel-transported frame, where geometric polarization rotation emerges naturally. Inputs may be specified as uncertain, and \bifjl{} propagates random ensembles together. We show through demonstrations that \bifjl{} reproduces closed-form results for the differential group delay of spun fiber, the geometric phase gained by helically wound fiber, and other results, agreeing with published measurements. By tying polarization to a fiber's physical state, \bifjl{} can realistically model fiber sensors, fiber-based quantum networks, and a wide variety of other fiber technologies.
\end{abstract}

\maketitle

\section{Introduction}
\label{sec:intro}

The state of polarization of light leaving an optical fiber depends on the fiber's birefringence. The birefringence arises from several sources: stress frozen into the glass as the fiber is drawn; the bends, tension, and twists of the fiber as it is laid; and the fiber's environment, including its temperature. In interferometric fiber sensors, fiber birefringence results in polarization fading~\cite{bibkey:xiao2022a}, but it also allows for directional force sensing~\cite{bibkey:kirkendall2004a,bibkey:hilweg2022a,bibkey:lefevre1997a}; for instance, tracking the state of polarization of ordinary telecom traffic on a 10\,000-km submarine cable has revealed earthquakes and ocean swells~\cite{bibkey:zhan2021a,bibkey:mecozzi2024a}. In communication, birefringence appears as polarization-mode dispersion (PMD), which placed a restrictive upper bound on optical communication rates until the early 2000s~\cite{bibkey:winzer2018a,bibkey:savory2008a}. In polarization-encoded quantum networks, birefringence rotates the qubit, requiring active compensation to recover the information~\cite{bibkey:azuma2023a,bibkey:xavier2009a,bibkey:chapman2024a,bibkey:banner2026a,bibkey:shi2026a,bibkey:mckenzie2024a,bibkey:kucera2024a,bibkey:zalewski2026a,bibkey:craddock2024a}. Predicting these effects requires a model of fiber birefringence, and to mitigate or make use of these effects, the model must be tied to physical parameters that can be measured or controlled.

Modeling PMD in optical fibers has an extensive history, but there exist few numerical models that predict the birefringence of telecommunications fiber under real-world environmental conditions. In the first place, most conventional models do not have physical inputs at all; instead, the fiber is cut into sections which are given random birefringence and orientation~\cite{bibkey:poole1986a,bibkey:foschini1991a,bibkey:gisin1991a,bibkey:wai1996a,bibkey:gordon2000a}, and variation in time is modeled by allowing some sections to perform pre-determined~\cite{bibkey:brodsky2006a} or random~\cite{bibkey:czegledi2016a,bibkey:czegledi2017a} walks on the Poincar\'e sphere. Such models reproduce the Maxwellian statistics and $\sqrt{L}$ scaling of PMD in long links~\cite{bibkey:poole1986a,bibkey:gordon2000a}, but are typically not specified by physical parameters; the fiber segments are simply given a differential group delay (DGD) or other magnitude of birefringence, and the time evolution function or random walk step size is chosen arbitrarily. Our previous work~\cite{bibkey:banner2026a} partially solved this problem by introducing the Birefringence in Fiber: Research and Optical Simulation Toolkit (Bifrost). This library parametrized fiber segments by glass composition, bend radius, tension, twist rate, and temperature, allowing a calculation of birefringence from physical parameters.

Furthermore, because conventional models failed to connect their parameters to physical models, they had no way to model the effects of how a fiber is physically routed. Accounting for the geometry is critical because the axes of a geometric feature, such as the axis of a bend, are independent of the fiber's intrinsic birefringence axes. Previous models, including our previous work, only consider the latter. Keeping track of both requires a three-dimensional centerline model of the fiber's path with a well-defined transverse frame. Such a model could also calculate geometric phases, such as the geometric rotation of polarization observed in helically wound fiber~\cite{bibkey:tomita1986a,bibkey:berry1987a}.

Finally, many fiber PMD models, including our previous work, also fail to properly account for fiber spin. Most modern deployed telecom fiber is spun along its axis during the draw stage~\cite{bibkey:barlow1981a,bibkey:barlow1982a,bibkey:li2003a,bibkey:sarchi2003a,bibkey:galtarossa2008a}, which has the effect of rotating the fiber's intrinsic birefringence axes; when the spin period is short compared with the polarization beat length, the intrinsic birefringence averages away, resulting in greatly reduced PMD. Previous models could statistically reproduce PMD reduction by inserting a large number of discrete random rotations, but such a spin model has no physical parameters (e.g.\ no spin rate, no wavelength or temperature dependence), and is an approximation that only works on length scales much longer than the rotator spacing. Spinning is a continuous, deterministic, rate-specified rotation of the fiber, so modeling it requires a continuous generator. Some theoretical work in this vein has analyzed PMD reduction by uniform and modulated spin profiles~\cite{bibkey:barlow1981a,bibkey:galtarossa2008a,bibkey:sadik2019a} and polarization dynamics in bent spun fiber~\cite{bibkey:przhiyalkovskiy2020a}, but such work has yet to be integrated into a numerical modeling tool.

This paper presents \bifjl{}~\cite{bibkey:banner2026b}, an open-source Julia~\cite{bibkey:bezanson2017a} package which expands our previous work by redesigning the package with the above issues in mind. (The package also has a Python API, which uses Julia as the computational backend, for users more familiar with Python.) Bifrost.jl contributes four major components. (1) Three-dimensional geometry, specified by the user as a set of straight segments, bends, helices, catenaries, and connectors. Bifrost.jl determines the fiber's centerline path and geometric parameters based on the user's inputs, and accounts for temperature and tension attached to individual segments. (2) A birefringence model in which, besides accounting for intrinsic birefringence, fiber spinning is modeled as a scalar phase function that rotates the intrinsic axes. (3) An adaptive integrator with error control for calculating an overall Jones matrix for a fiber. Such an integrator can correctly compute the Jones matrix even in the case of a spun fiber. It also integrates the frequency sensitivity $\partial_\omega J$, allowing for calculation of the DGD. (4) Additionally, in Bifrost.jl, any user-specified input may be specified with uncertainty, allowing for Monte Carlo techniques and uncertainty analysis. (We also note that the package includes models of spontaneous and stimulated Raman and Brillouin scattering. These are described in forthcoming work~\cite{shahi2027a}.) Together, these features resolve many of the challenges of previous models, enabling physically motivated modeling of the polarization dynamics of optical fibers across application domains.

In this paper, we describe the features and architecture of Bifrost.jl in detail, describe validation, and show the software's utility through example demonstrations. We first describe the physical model of fibers implemented in \bifjl{} in Section~\ref{sec:model}, including how we treat spun fibers. Then Section~\ref{sec:numerics} and Section~\ref{sec:software} are devoted to the numerical methods used and the details of the architecture of Bifrost.jl. Finally, the software is demonstrated by example in Section~\ref{sec:demos}, including showing some results that contrast discrete-rotator models with continuous-spin models. We end with a few possible future extensions of \bifjl{} and some application domains to which \bifjl{} is already able to contribute.
\section{Physical model}
\label{sec:model}

\subsection{Overview}

Fundamentally, the goal of Bifrost.jl is to compute the Jones matrix for a fiber. In the weakly guiding, slowly varying envelope approximation, the two transverse field amplitudes of the fundamental mode obey a first-order differential equation along the fiber
(see Appendix~\ref{app:generator}):
\begin{equation}
  \frac{dJ}{ds} = K(s,\omega)J.
  \label{eq:jones}
\end{equation}
Here $s$ is the position along the fiber; $J(s)$ is the Jones matrix for propagation up to $s$, whose initial condition is that $J(0)$ is the identity matrix; and $K$ is a ``generator'' related to the permittivity tensor in the fiber\docsec[The-generator]{generator_K}. After splitting off the polarization-averaged propagation constant $\bar{\beta}$, the generator becomes a traceless, anti-Hermitian matrix $K\in\mathfrak{su}(2)$. The transfer matrix $J$ is therefore in SU(2) for lossless propagation.

\subsection{The transverse frame}

\begin{figure*}[t]
\centering
\includegraphics[width=0.9\textwidth]{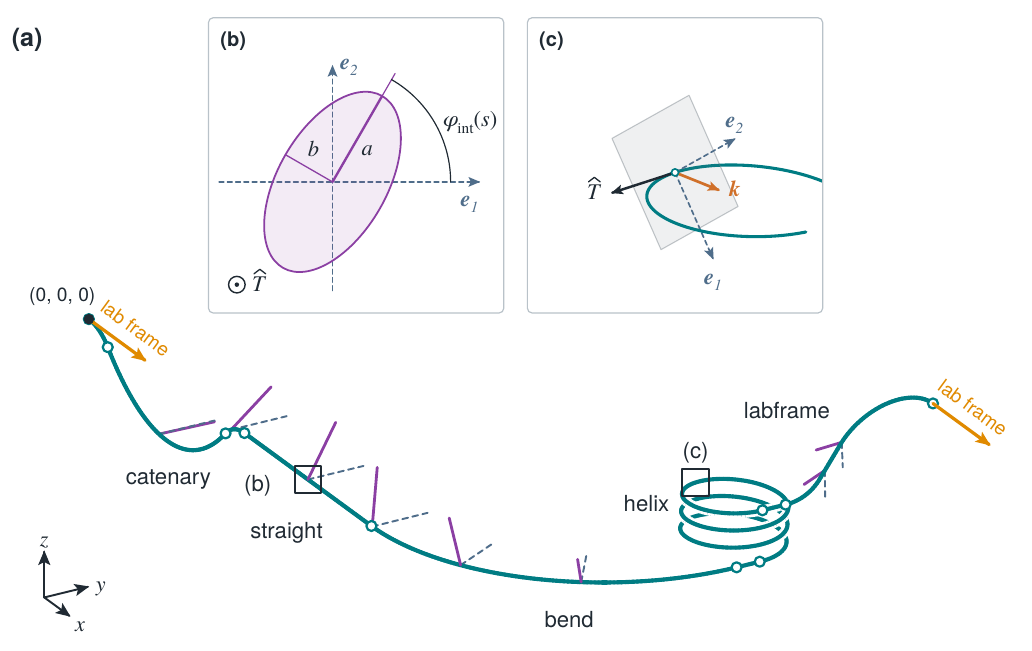}\\[0.5em]
\caption{Illustration of the fiber geometry model of \bifjl{}. The main figure (a) shows a fiber with a three-dimensional geometry composed of the five types of geometric segments in \bifjl{}: a straight segment, a catenary, a bend, a helix, and a ``lab frame'' connector. The lab frame is defined to have tangent $+\hat{x}$ (orange arrows); when a lab frame connector is appended to the end of a fiber, \bifjl{}'s geometry engine solves for a path whose outgoing tangent is $+\hat{x}$ and whose end point is where the user specifies. Hollow circles on the path indicate boundaries between user-specified segments; here, we have added small straight or curved connectors between longer segments to make the path smooth. At various points on the fiber, the Bishop frame basis vector $\eone$ is marked as a gray dashed line. The solid purple lines at those points indicate the orientation of the elliptical core's major axis relative to this parallel-transported frame; the purple line rotates because the fiber is specified to have a (constant) nonzero spin rate. Note that $\eone$ has rotated after the helix compared to before it; this indicates the accumulation of geometric phase by the helix, as discussed more in Sec.~\ref{sec:demos:berry}. (b) The core geometry, with marked semimajor and semiminor axes $a$ and $b$. The semimajor axis makes an angle $\varphi_\mathrm{int}(s)$ with $\eone$ [see Eq.~\eqref{eq:phiint}] depending on the spin and twist of the fiber. The tangent vector is out of the page. (c) The Bishop frame, shown at a point on the helix indicated in the main figure. The tangent $\That$ points along the fiber, and $\eone$ and $\etwo$ are defined relative to the tangent and the curvature vector $\kvec$.\srcdemo{route-frame.jl}}
\label{fig:fiber-example}
\end{figure*}

The generator $K$ contains information about a variety of birefringence mechanisms, including ellipticity of the core, bending, twisting, and spin (as discussed further below). As the example of Fig.~\ref{fig:fiber-example} shows, the geometry of a fiber may be complicated. To correctly account for all birefringence mechanisms, we need to consider not only axes intrinsic to the material, such as the major axis of the core ellipticity, but also axes imposed by the fiber's path, such as the axis around which a fiber bends. To keep track of both, we require a reference transverse frame that can be continuously parallel-transported along the fiber; we use the Bishop frame~\cite{bibkey:bishop1975a}.

Let the fiber's centerline be described by a curve $\bm{r}(s)$ parametrized by the arc length $s\in[0,L]$. At a point $s$ along the fiber, the normalized tangent vector is $\That = d\bm{r}/ds$. The fiber's curvature vector is $\kvec = d\That/ds$, which points toward the local center of curvature and has magnitude $\kappa=|\kvec|=1/R$, where $R$ is the local bend radius. The transverse vectors are then defined as
\begin{equation}
  \frac{d\eone}{ds} = -(\kvec\cdot\eone)\That, \qquad \etwo = \That\times\eone.
  \label{eq:bishop}
\end{equation}
\eqdocsec[The-transported-(Bishop)-frame]{_bishop_basis_at}
The inset panel Fig.~\ref{fig:fiber-example}(c) shows an example of the Bishop frame basis vectors $\eone$ and $\etwo$, the tangent vector $\That$, and the curvature vector $\kvec$, at a particular point on the fiber. The main figure shows the Bishop frame vector $\eone$ at several points on the fiber as gray dashed lines, showing a smooth parallel transport. In the Bishop frame, the intrinsic axes rotate about the tangent only when the glass is spun or twisted; the purple lines along the fiber show how a fiber with a constant spin rate has a rotating core, and how the Bishop frame vectors do not rotate with it. 

The behavior of the Bishop frame axes also matches that of the electric field itself: for a path whose radius of curvature is large compared to the cladding, Maxwell's equations keep the field transverse, following Rytov's law~\cite{bibkey:tomita1986a,bibkey:berry1987a},
\begin{equation}
  \frac{d\bm{E}}{ds} = -(\kvec\cdot\bm{E})\That.
  \label{eq:rytov}
\end{equation}
(Note that $\bm{k}$ is the curvature vector, not the wavevector of the light!) Because of this choice of basis, the generator $K$ in Eq.~\eqref{eq:jones} contains no terms due to free propagation along the centerline curvature of the fiber (see also Appendix~\ref{app:bishop2}). 

We make a few notes about the Bishop frame. First, the Bishop frame is continuous through inflection points and joints where the direction of curvature jumps (even discontinuously), since it only depends on $\bm{k}$ to determine its rate of change. Second, the frame is only unique up to a constant rotation. We fix it with a lab-frame anchor rule at $s=0$, in which we pick the coordinate axis $\hat{a}$ (from $\hat{x}$, $\hat{y}$, $\hat{z}$) least aligned with the tangent vector at $s=0$ and then apply Gram--Schmidt:
\begin{equation}
  \eone(0) = \frac{\hat a-(\hat a \cdot \That) \That}{\|\hat a - (\hat a \cdot \That) \That\|}.
\end{equation}
\eqdocsec[6.-The-anchor-e_1(0)-and-continuity]{_initial_frame_from_tangent}
If there is a tie between two coordinate axes for ``least aligned,'' we pick $\hat{x}$ before $\hat{y}$ and $\hat{y}$ before $\hat{z}$. For instance, for a launch along $+\hat{x}$ (the default), this gives $\eone(s=0) = \hat{y}$ and $\etwo(s=0) = \hat{z}$, the horizontal and vertical axes. Finally, when the tangent traces a closed loop on the unit sphere, the transported frame returns rotated by the enclosed solid angle. That is, geometric phases, such as the geometric rotation of polarization previously observed in helically wound fiber~\cite{bibkey:tomita1986a}, are predicted successfully by this model (see also Section~\ref{sec:demos:berry}). Fig.~\ref{fig:fiber-example}(a) shows an example of this: $\eone$ is rotated after the helix compared to before it. 

\subsection{Building the generator}
\label{sec:model:gen}

To specify a fiber, in addition to the centerline path just described, we must also specify a fiber's transverse cross section and its environment. The transverse cross section modeled by \bifjl{} is a weakly guiding step-index profile \footnote{The cross section is an abstract layer. Other profiles, such as graded-index or depressed-cladding fibers, can be added as new cross-section types without changing the geometry or propagation layers. This release implements and validates the step-index profile.} with core radius $r_\mathrm{co}$, cladding radius $r_\mathrm{cl}$, and core and cladding material refractive indices $n_\mathrm{co}$ and $n_\mathrm{cl}$\docsec[theory-materials-waveguide]{StepIndexCrossSection}. The glasses are silica doped with germania or fluorine\docsec[theory-materials-glass]{SilicaGermaniaGlass,SilicaFluorinatedGlass}. Each is characterized by Young's modulus $E$, Poisson's ratio $\nu$, the photoelastic (Pockels) coefficients $p_{11}$ and $p_{12}$, the thermal expansion coefficients $\alpha_\mathrm{co}$ and $\alpha_\mathrm{cl}$, and the softening temperature $T_S$. For the softening temperature, the Poisson's ratio, and the photoelastic coefficients, we assume core and cladding have the same values, and take the core's values. The environment enters in two ways: as specifications of the temperature $T$ and axial tension $F$ of individual segments, and as mechanical perturbations to the centerline itself, such as changes to segment lengths, bend radii, or angles.

\begin{table*}[t]
\caption{Terms of the generator $K$ [Eq.~\eqref{eq:K}] in the Bishop frame. The last column gives each birefringence for an SMF-28-class fiber (8.2-$\mu$m core, 125-$\mu$m cladding, 3.6~mol\% GeO$_2$ core, pure silica cladding) at 1550~nm and 297~K, in terms of the bend radius $R$, the axial tension $F$, the core axis ratio $\epsilon$, and the twist rate $\tau_m$. The bend, tension, and twist relations are exact. The $K_\mathrm{int}$ row adds the leading-order forms of $\Dbeta_\mathrm{CNC} = 14.4\,e^2 \approx 28.8\,(\epsilon-1)$~rad/m [Eq.~\eqref{eq:cnc}] and $\Dbeta_\mathrm{ATS} = 258\,(\epsilon-1)/(\epsilon+1) \approx 129.2\,(\epsilon-1)$~rad/m [Eq.~\eqref{eq:ats}]; their sum, rounded to $158\,(\epsilon-1)$~rad/m, exceeds the more accurate value by 0.7\% at $\epsilon = 1.01$ and 3.4\% at $\epsilon = 1.05$. While these numbers apply only for one temperature (297~K), note that between 200 and 300~K, only $\Dbeta_\mathrm{ATS}$, which is proportional to $T_S - T$, changes by more than 1.5\%. The variation with wavelength is more extreme.}
\label{tab:mechanisms}
\begin{ruledtabular}
\begin{tabular}{lllll}
Term & Mechanism & Generator & Axis & $\Dbeta$ (rad/m) \\
\hline
$K_\mathrm{b}$ & Bend stress & $\Lret(\Dbeta_\mathrm{b},\theta_\mathrm{b})$ & curvature direction $\theta_\mathrm{b}$ & $-21.1\,(1~\mathrm{cm}/R)^2$ \\
$K_\mathrm{T}$ & Tension on a bend & $\Lret(\Dbeta_\mathrm{T},\theta_\mathrm{b})$ & curvature direction $\theta_\mathrm{b}$ & $-13.5\,(F/1~\mathrm{N})(1~\mathrm{cm}/R)$ \\
$K_\mathrm{int}$ & Core ellipticity and thermal stress & $\Lret(\Dbeta_\mathrm{int},\varphi_\mathrm{int})$ & $\varphi_0+\phi_\mathrm{spin}+\phi_\mathrm{twist}$ & $158\,(\epsilon-1)$ \\
$K_\mathrm{twist}$ & Twist (photoelastic) & $\Ccirc(\Dbeta_\mathrm{twist})$ & --- & $-0.157\,(\tau_m/1~\mathrm{rad/m})$ \\
\end{tabular}
\end{ruledtabular}
\end{table*}

With all of these elements specified, we can determine the fiber's generator $K$. As we have said, in the Bishop frame, $K$ contains no terms due to the centerline curvature of the path (Appendix~\ref{app:bishop2}), so $K$ only contains contributions from anisotropy of the fiber that causes birefringence. The mechanisms we model in this work are summarized in Table~\ref{tab:mechanisms}. The generator is built as the sum of these individual terms: 
\begin{equation}
  K = K_\mathrm{int} + K_\mathrm{b} + K_\mathrm{T} + K_\mathrm{twist}.
  \label{eq:K}
\end{equation}
\eqdocsec[The-generator]{_generator_K_row}
Each term is the generator of either a linear retarder, $\Lret$, or a circular one, $\Ccirc$:
\begin{equation}
    \begin{aligned}
      \Lret(\Dbeta,\varphi) &\equiv \tfrac{i}{2} \Dbeta (\cos2\varphi\,\sigma_z + \sin2\varphi\,\sigma_x),\\
      \Ccirc(\Dbeta_c) &\equiv \tfrac{i}{2} \Dbeta_c \sigma_y.
    \end{aligned}
  \label{eq:retarders}
\end{equation}
\eqdocsec[The-generator]{linear_birefringence_generator,circular_birefringence_generator}
Here $\sigma_x$, $\sigma_y$, and $\sigma_z$ are the Pauli matrices in the basis $(\eone,\etwo)$, and $\varphi$ is measured from $\eone$ toward $\etwo$. For linear retardance, $\Dbeta \equiv \beta(\varphi)-\beta(\varphi+\pi/2)$, so positive $\Dbeta$ places the slow axis at $\varphi$. For circular retardance, we use the convention $\Dbeta_c \equiv \beta_\mathrm{LC}-\beta_\mathrm{RC}$, with time dependence $e^{-i\omega t}$ and handedness determined looking toward the source~\cite{bibkey:born1999a}. When specifying birefringence magnitudes, we sometimes use $\Delta \beta$ in rad/m, and sometimes use a common alternative, the polarization beat length $L_B = 2\pi/|\Dbeta|$, which is the length over which the two polarizations slip by one full wave. Below, we describe each birefringence mechanism as either a linear or circular retarder, and describe their birefringence magnitudes and physical origins. 

First, the intrinsic term $K_\mathrm{int}$ is the sum of two contributions, one due to core ellipticity and one due to asymmetric thermal stress: $\Dbeta_\mathrm{int} = \Dbeta_\mathrm{CNC} + \Dbeta_\mathrm{ATS}$. For the core-noncircularity (CNC), let the core have semimajor and semiminor axes $a$ and $b$, as shown in Fig.~\ref{fig:fiber-example}(b). These are specified in Bifrost.jl by an equivalent-area radius $r_\mathrm{co} = \sqrt{ab}$ and an axis ratio $\epsilon=a/b$. Then, in the Gaussian
approximation~\cite{bibkey:snyder1983a}, for $V>1$ and to order $e^2$, the birefringence is
\begin{equation}
  \Dbeta_\mathrm{CNC} = \frac{e^2}{r_\mathrm{co}} \chi^{3/2} 
  \frac{4(\ln V)^3}{V^3(1+\ln V)},
  \label{eq:cnc}
\end{equation}
\eqdocsec[birefringence-ellipticity]{_birefringence_core_noncircularity}
where $e^2=1-1/\epsilon^2$ is the squared eccentricity of the core, $\chi = 1 -n_\mathrm{cl}^2/n_\mathrm{co}^2$ is the index contrast, and $V = k_0 r_\mathrm{co}(n_\mathrm{co}^2 - n_\mathrm{cl}^2)^{1/2}$ is the normalized frequency\docsec[birefringence-ellipticity]{eccentricity_squared,_normalized_frequency}. Here $k_0 = 2\pi/\lambda_0$ is the vacuum wavenumber of the propagating light.

The second part of the intrinsic term is asymmetric thermal stress (ATS); this arises from the core and cladding being bonded but attempting to shrink at different rates as the fiber cools from the softening temperature $T_S$. Solving for the deformation frozen into an elliptical core gives~\cite{bibkey:jaswon1961a,bibkey:sakai1982a}
\begin{equation}
  \begin{aligned}
    \Dbeta_\mathrm{ATS} = {}&k_0 \frac{n_\mathrm{co}}{n_\mathrm{eff}} q_B \frac{n_\mathrm{co}^3}{2} (p_{11} - p_{12}) \frac{1+\nu}{1-\nu}\\
    &\times (\alpha_\mathrm{cl} - \alpha_\mathrm{co}) (T_S - T) \frac{a-b}{a+b},
  \end{aligned}
  \label{eq:ats}
\end{equation}
\eqdocsec[Thermal-stress-around-an-elliptical-core]{_birefringence_thermal_stress_asymmetric}
where $(n_\mathrm{co}/n_\mathrm{eff})q_B$ weights the stress in the core and the surrounding cladding; to $\mathcal{O}(e^2)$ in the weakly guiding, infinite-cladding limit,
\begin{equation}
  q_B = 1 - \frac{u^2}{V^2}
      + \frac{\ln V}{1+\ln V}\frac{u^2}{V^2}\frac{K_0(W)^2}{K_1(W)^2},
  \qquad W=\sqrt{V^2-u^2}.
  \label{eq:ats-weight}
\end{equation}
\eqdocsec[Thermal-stress-around-an-elliptical-core]{_modal_weight_birefringence}
Here $K_0$ and $K_1$ are modified Bessel functions of the second kind, and $V^2 = u^2 + W^2$. The quantity $u$ is the transverse wavenumber in the core times its radius, found by solving the eigenvalue equation of the $\mathrm{LP}_{01}$ mode of a circular step-index waveguide in the weakly guiding limit~\cite{bibkey:yariv2007a}
\begin{equation}
  u\frac{J_1(u)}{J_0(u)}=W\frac{K_1(W)}{K_0(W)},
  \label{eq:uDefn}
\end{equation}
\eqdocsec[theory-materials-waveguide]{waveguide_factor}
where $J_0$ and $J_1$ are Bessel functions of
the first kind. (To solve this, \bifjl{} initializes Newton's method with the closed-form
approximation of Ref.~\cite{bibkey:gloge1971a}.) Both $\Delta\beta_\mathrm{ATS}$ and $q_B$, including differences with past work~\cite{bibkey:eickhoff1982a,bibkey:sakai1982a,bibkey:gupta2006a}, are discussed in Appendix~\ref{app:ats}. 

The intrinsic birefringence $\Delta\beta_\mathrm{int}$ of the core due to these two mechanisms lies along an axis
\begin{equation}
  \varphi_\mathrm{int}(s)=\varphi_0+\phi_\mathrm{spin}(s)+\phi_\mathrm{twist}(s),
  \label{eq:phiint}
\end{equation}
\eqdocsec[Two-axes,-one-frame]{_ellipticity_term_local}
which depends only on the spin, twist, and geometric rotation of the fiber.

When a fiber is bent (possibly with tension), the bend produces an additional birefringence whose magnitude is~\cite{bibkey:ulrich1980a,bibkey:rashleigh1980a}
\begin{align}
  \Dbeta_\mathrm{b}&=\frac{k_0 n_\mathrm{co}^3}{4}(p_{11}-p_{12})(1+\nu)\,r_\mathrm{cl}^2\kappa^2,
  \label{eq:bend}\\
  \Dbeta_\mathrm{T}&=\frac{k_0 n_\mathrm{co}^3}{2}(p_{11}-p_{12})(1+\nu)\,\frac{2-3\nu}{1-\nu}\,
  r_\mathrm{cl}\kappa\,\frac{F}{\pi r_\mathrm{cl}^2E}.
  \label{eq:tension}
\end{align}
\eqdocsec[birefringence-bending]{_birefringence_bending_coefficient,_birefringence_tension_axial}
In Eq.~\eqref{eq:tension}, $E$ is the core's Young's modulus. In silica and germania, $p_{11}-p_{12} < 0$, so bending and tension make the out-of-plane axis slow ($\Dbeta_\mathrm{b},\Dbeta_\mathrm{T}<0$). The bend axis is
\begin{equation}
  \theta_\mathrm{b} = \operatorname{atan2}(\kvec \cdot \etwo, \kvec \cdot \eone),
\end{equation}
\eqdocsec[frame-bend-axis]{_bend_axis_vector_at}
which depends only on the fiber's geometry\docsec[frame-bend-axis]{_bend_term_local,_tension_term_local}. 

Twisting the fiber introduces a circular birefringence~\cite{bibkey:ulrich1979a,bibkey:tentori2012a}
\begin{align}
  \Dbeta_\mathrm{twist} &= g \tau_m, \qquad g \equiv \tfrac12 n_\mathrm{co}^2 (p_{11}-p_{12}),
  \label{eq:twist}
\end{align}
\eqdocsec[Twist]{_photoelastic_response_to_twist_b}
with $\tau_m$ the twist rate in rad/m. For silica doped with 3.6~mol\% germania, $g \approx -0.157$. Note that the above formula, together with the use of $\phi_\mathrm{twist}$ in Eq.~\eqref{eq:phiint}, reproduces the three-term generator of a twisted fiber derived previously~\cite{bibkey:tentori2013a}\docsec[A-twisted-fiber-with-an-elliptical-core]{_twist_term_local}.

Table~\ref{tab:mechanisms} gives each term as a scaling relation for 1550-nm light and a typical example fiber, an SMF-28-class fiber whose core is silica doped with 3.6~mol\% germania and whose cladding is pure silica.

\subsection{Twist and spin in context}
\label{sec:model:spin}

We have mentioned both spin and twist above, so it is worth distinguishing them explicitly. The two phases $\phi_\mathrm{spin}(s)$ and $\phi_\mathrm{twist}(s)$ rotate the same axes but have different physical origins and different physical effects. \emph{Spin} is imparted during manufacture. The fiber's preform is rotated while the glass is still soft, so the rotation of the anisotropy axes is frozen in \emph{without residual stress}~\cite{bibkey:barlow1981a,bibkey:laming1989a,bibkey:pizzinat2003a,bibkey:galtarossa2008a,bibkey:sadik2019a}. As a result, $\phi_\mathrm{spin}$ only appears as a rotation of the intrinsic birefringence axes. The spin phase at a position $s$ on the fiber $\phi_\mathrm{spin}(s) = \int_0^s \xi(s')\,\dd s'$ is the integral over the spin rate $\xi(s)$\docapi{spin_phase}. On the other hand, \emph{twist} is an elastic torsion of the fiber, imposed after the glass has hardened, e.g.\ when the fiber is laid, coiled, or clamped~\cite{bibkey:ulrich1979a,bibkey:tentori2012a,bibkey:tentori2013a}. Twist also rotates the axes, but because the glass is hard, the torsion creates a shear stress in the glass that produces optical activity through the photoelastic effect, quantified in Eq.~\eqref{eq:twist}. The twist phase is $\phi_\mathrm{twist}(s) = \int_0^s \tau_m(s')\,\dd s'$, the integral of the mechanical twist rate $\tau_m$\docapi{twist_phase}.

As described above, spin has previously been modeled by inserting discrete arbitrary random rotations into the fiber. This model is able to reproduce statistical properties of PMD that result from spinning, but the model is disconnected from the physical parameters of the spinning, namely the spin rate, and how this rate interacts with changes in wavelength or temperature. The demonstrations in Sections~\ref{sec:demos:spin-basic}--\ref{sec:demos:spin-interactions} work out what a continuous spin phase implies for straight, uniformly spun fiber, contrast continuous spin with the rotator model, and explore the interaction between spinning and other parameters of the fiber.

Note that, in our model, temperature and tension expand or compress individual segments of a fiber. Such strain must conserve the number of spin and twist turns in a segment, so the spin and twist rates are scaled inversely with the modified length\src{_scale_length_fields,_path_spin_phase}.

\subsection{Common-mode propagation}
\label{sec:model:common}

The common-mode phase
\begin{equation}
  \Phi = \int_0^L \bar\beta(s)\,\dd s,
  \label{eq:Phi}
\end{equation}
\eqdocsec[The-common-phase]{common_mode_phase}
sets the phase delay $\Phi/\omega$, or timing, of the link, and it is accumulated separately from $J$. Polarization depends on the difference between the propagation constants of the two polarization modes, while timing depends on their mean, so the drift of polarization and the drift of timing are separate: one can be suppressed without suppressing the other, as the demonstration of Sec.~\ref{sec:demos:drift} shows.

The common-mode propagation constant $\bar\beta$ collects the effects that shift both polarization modes equally:
\begin{equation}
  \bar\beta = k_0\left(n_\mathrm{eff} + \delta n_\mathrm{draw} + \delta n_\mathrm{T}\right) + \delta\beta_\mathrm{b}.
  \label{eq:betabar}
\end{equation}
\eqdocsec[Shifts-common-to-both-polarizations]{_common_mode_term_local}
The first term is the effective index of the fundamental LP$_{01}$ mode of the unstressed fiber,
\begin{equation}
  n_\mathrm{eff} = \sqrt{n_\mathrm{co}^2 - \frac{u^2}{k_0^2 r_\mathrm{co}^2}}
  \label{eq:neff}
\end{equation}
\eqdocsec[theory-materials-waveguide]{_propagation_constant}
where $u$ is defined as in Eq.~\eqref{eq:uDefn}. Through $n_\mathrm{co}$ and $n_\mathrm{cl}$, $n_\mathrm{eff}$ follows the Sellmeier dispersion and the thermo-optic coefficients of the glasses\docsec[theory-materials-glass]{_sellmeier_index_from_coefficients}.

The second term is the index shift from the stress frozen in as the fiber cools from its softening temperature. The fact that the core and cladding expand at different rates as they cool adds to the index step at the core-cladding boundary for both polarization modes, even when the core is circular~\cite{bibkey:scherer1980a,bibkey:scherer1980b}:
\begin{equation}
  \begin{aligned}
    \delta n_\mathrm{draw} = {}&-\frac{n_\mathrm{co}^3}{4}\frac{n_\mathrm{co}}{n_\mathrm{eff}}\,\Gamma\, (\alpha_\mathrm{co} - \alpha_\mathrm{cl})(T_S - T)\\
    &\times \left[\frac{(1+\nu)(1-2\nu)}{1-\nu}(p_{11}+p_{12}) + 2 p_\mathrm{ax}\right],
  \end{aligned}
  \label{eq:drawshift}
\end{equation}
\eqdocsec[How-the-mode-weighs-a-change-of-the-core]{_n_shift_stress_thermal}
where $\Gamma = 1-(u^2/V^2)[1-K_0(W)^2/K_1(W)^2]$ is the fraction of the mode's power in the core, and $p_\mathrm{ax} \equiv p_{12} - \nu(p_{11} + p_{12})$ is the strain-optic factor of an axial strain. The first term in brackets comes from the transverse stress, in the same plane-strain inclusion model as Eq.~\eqref{eq:ats}, and the second from the frozen axial stress.

The third term of Eq.~\eqref{eq:betabar} is the strain-optic shift of an applied axial tension $F$ (in newtons), which strains the whole cross section uniformly and so acts on straight and bent fiber alike:
\begin{equation}
  \delta n_\mathrm{T} = -\frac{n_\mathrm{co}^3}{2}\, p_\mathrm{ax}\, \varepsilon_z, \qquad
  \varepsilon_z = \frac{F}{\pi r_\mathrm{cl}^2 \bar E}.
  \label{eq:tensionshift}
\end{equation}
\eqdocsec[Shifts-common-to-both-polarizations]{n_shift_tension_axial}
Here we use a value of the Young's modulus that is the average of the core and cladding values, weighted by cross-sectional area: $\bar E = E_\mathrm{cl} + (r_\mathrm{co}/r_\mathrm{cl})^2 (E_\mathrm{co} - E_\mathrm{cl})$\docsec[Shifts-common-to-both-polarizations]{_tension_strain}. 

The last term of Eq.~\eqref{eq:betabar} is the isotropic shift of a bend. A fiber bent to radius $R$ maps conformally onto a straight fiber whose index profile is tilted, $n(x)\,(1 + x/R_\mathrm{eff})$, with $x$ pointing away from the center of the bend~\cite{bibkey:kiiveri2022a}. Here $R_\mathrm{eff}=R/(1+k)$ is an effective bend radius that includes the strain-optic correction $k = -(n_\mathrm{co}^2/2)p_\mathrm{ax}$. The tilt is odd in $x$, so it shifts the mode only at second order, raising both polarization modes by
\begin{equation}
  \delta\beta_\mathrm{b} = \frac{G}{2\beta R_\mathrm{eff}^2}.
  \label{eq:bendshift}
\end{equation}
\eqsrc{β_shift_stress_bend}
Here $G = R_\mathrm{eff}^2\,\delta(\beta^2)$ is the dimensionless second-order shift of $\beta^2$ for the fundamental mode of the step-index core. Second-order perturbation theory of the scalar wave equation gives an expression for $G$:
\begin{equation}
  \begin{aligned}
    G = \frac{1}{\mathcal{J}^2 + \mathcal{K}^2}
        \Big[&c_\mathrm{co}\big(a_\mathrm{co} m_\mathrm{co} - \tfrac12 A_\mathrm{co} \mathcal{J}^2\big)\\
        &+ c_\mathrm{cl}\big(a_\mathrm{cl} m_\mathrm{cl} - \tfrac12 A_\mathrm{cl} \mathcal{K}^2\big)\Big],
  \end{aligned}
  \label{eq:Gbend}
\end{equation}
\eqsrc{_β_sq_shift_bend_mode_factor}
where $\mathcal{J} = J_1(u)/J_0(u)$, $\mathcal{K} = K_1(W)/K_0(W)$, $c_i = 2k_0^2 n_i^2 r_\mathrm{co}^2$,
\begin{equation}
  \begin{gathered}
    a_\mathrm{co} = \frac{c_\mathrm{co}}{4u^2},\qquad a_\mathrm{cl} = -\frac{c_\mathrm{cl}}{4W^2},\\
    A_i = \frac{2u\mathcal{J}}{V^2}\,(a_\mathrm{cl} - a_\mathrm{co}) - a_i,\\
    m_\mathrm{co} = \frac{1}{6}\left(1 - 2\mathcal{J}^2 - \frac{4\mathcal{J}}{u} + \frac{4\mathcal{J}^2}{u^2}\right),\\
    m_\mathrm{cl} = -\frac{1}{6}\left(1 + 2\mathcal{K}^2 + \frac{4\mathcal{K}}{W} + \frac{4\mathcal{K}^2}{W^2}\right),
  \end{gathered}
\end{equation}
and $u$ is the solution of Eq.~\eqref{eq:uDefn}.

The total common-mode phase $\Phi$ is accumulated over the length of each segment. Temperature and tension change the length of segments: a segment of length $\ell$ at the reference temperature has length $\ell\,(1 + \alpha_\mathrm{cl}\,\Delta T)(1 + \varepsilon_z)$ when heated by $\Delta T$ and pulled with tension $F$. (The cladding's thermal expansion coefficient is used as an approximate area-weighted average of the core and cladding coefficients; for most fibers of interest, the core is small compared to the cladding.) The phase $\Phi$ is accumulated over these stretched lengths\src{_resolve_thermal_and_tension}.

\subsection{Regime of validity}

The above formulas, along with the material data available to us, mean that \bifjl{} has a certain parameter regime in which its model is valid. The regime is:
\begin{itemize}[itemsep=0pt]
\item single-mode operation, $V<2.405$;
\item weak guiding, $n_\mathrm{co} - n_\mathrm{cl} \ll 1$;
\item a nearly circular core, $e^2\ll1$;
\item bend radii much larger than the cladding radius;
\item 200~K~$\lesssim T\lesssim$~300~K;
\item wavelengths of roughly 1.3--1.7~$\mu$m.
\end{itemize}
We also note that, primarily due to lack of available data, we do not model the temperature dependence of the coefficients of thermal expansion or the photoelastic constants. 
\section{Numerical methods}
\label{sec:numerics}

\subsection{Piecewise-smooth propagation}
\label{sec:numerics:basics}

In \bifjl{}, a built fiber is an ordered list of segments, each with uniform properties: a straight segment with a constant twist rate, for example, or a bend of constant radius (Fig.~\ref{fig:fiber-example}(a)). The generator $K(s)$ is therefore smooth along most of the fiber and can jump only at a few points, which we call breakpoints\docsec[Breakpoints]{fiber_breakpoints}. These are the boundaries between segments, features that a segment declares within itself (such as the vertex of a catenary), and features of the spin profile. The Jones equation Eq.~\eqref{eq:jones} implies that $J(s)$ is continuous across a jump in $K$, because $J$ only depends on the generator to determine its derivative. For a bounded, piecewise-continuous generator, Eq.~\eqref{eq:jones} has a unique solution~\cite{bibkey:coddington1955a} which is the intuitive one: \bifjl{} integrates Eq.~\eqref{eq:jones} separately over each smooth interval between breakpoints, and the Jones matrix of the whole fiber is the ordered product of the intervals' Jones matrices, $J=J_N\cdots J_1$\docsec[Breakpoints]{_propagate_fiber_frame}. 

Within an interval, if the generators at different points along the fiber commuted, $K(s_1)K(s_2) = K(s_2)K(s_1)$ for all $s_1$ and $s_2$, the solution would simply be $J(L)=\exp\big(\int_0^L K\,\dd s\big)$. But in general, the order of birefringent elements matters; for instance, a linear retarder with its axis at $0^\circ$ followed by one at $45^\circ$ does not give the same output as the two in the reverse order. 

Because of this noncommutation, \bifjl{} advances $J$ in steps of length $h$, and the solution over one step is still a single exponential, $J(s+h) = \exp(\Omega) J(s)$, but its exponent $\Omega$ is the Magnus expansion~\cite{bibkey:blanes2006a,bibkey:blanes2009a},
\begin{equation}
    \Omega = \int_{s}^{s+h} K(s)\,ds + \frac{1}{2} \iint_{s_2 < s_1} [K(s_1),K(s_2)]\,ds_2\,ds_1 + \cdots
\end{equation}
To evaluate this as simply as possible, trading off computational efficiency with accuracy, we use two points on the interval, $s_{1,2} = s + (1/2 \mp \sqrt{3}/6) h$. Then, to $\mathcal{O}(h^5)$,
\begin{equation}
  \begin{aligned}
    J(s+h)={}&\exp\!\big\{h[ \alpha_1 K(s_1) + \alpha_2 K(s_2)] \big\}\\
    &\times \exp\!\big\{h[ \alpha_2 K(s_1) + \alpha_1 K(s_2)] \big\} \,J(s),
  \end{aligned}
  \label{eq:cf4}
\end{equation}
\eqdocsec[A-step-that-stays-unitary]{_exp_cf4_step}
with $\alpha_{1,2} = 1/4 \mp \sqrt3/6$~\cite{bibkey:blanes2006a}. Each exponent is a weighted sum of the generator at the two points, with no commutator.

Note that each factor in Eq.~\eqref{eq:cf4} is the exponential of an element of $\mathfrak{su}(2)$, evaluated in closed form (App.~\ref{app:expm}), so the step keeps $J$ in SU(2) up to round-off~\cite{bibkey:iserles2000a}\docsec[A-step-that-stays-unitary]{exp_jones_generator}. Additionally, because $\alpha_1 + \alpha_2 = 1/2$, a generator that is constant over the step gives $\exp(hK/2) \exp(hK/2) = \exp(hK)$, so the step is exact there, as on a straight segment or on a constant-radius bend without spin. 

\subsection{Step-size control}

The step size $h$ is chosen by step doubling: one step of length $h$ is compared with two steps of length $h/2$\docsec[Choosing-the-step]{_propagate_interval!}. To compare the two, the Frobenius norm of the difference is used:
\begin{equation}
  \varepsilon = \big\|A -e^{i\vartheta} B\big\|_F, \qquad e^{i\vartheta} = \frac{\operatorname{tr}(B^\dagger A)}{|\operatorname{tr}(B^\dagger A)|}.
  \label{eq:err}
\end{equation}
\eqdocsec[Choosing-the-step]{phase_insensitive_error}
Here $\vartheta$ is a physically irrelevant global phase, removed before the comparison to align the two Jones matrices. The step is accepted, keeping the more accurate two-half-step result of the integration, when $\varepsilon \le \mathrm{tol}$, with the tolerance
\begin{equation}
  \mathrm{tol} = \varepsilon_\mathrm{abs} + \varepsilon_\mathrm{rel} \|J\|_F,
  \label{eq:Jtol}
\end{equation}
with $\|J\|_F$ the Frobenius norm of the computed matrix. Within an interval, to choose the size for the next step (whether the previous one is accepted or rejected), we note that, because the step is fourth order, $\varepsilon$ scales as $h^5$. The step that would just meet the tolerance is therefore $h(\mathrm{tol}/\varepsilon)^{1/5}$; we set the next step size to $0.9$ times that to include a safety margin. The change is limited to a factor between 1 and 2 after an accepted step and between 0.2 and 0.5 after a rejected one\docsec[Choosing-the-step]{SolverParams}. The first step's length is set as one hundredth the length of the first interval. When starting a new interval, the first step is equal in size to the last step chosen by the previous interval (cut to the length of the segment, if necessary).

Because the controller assumes only that $K$ is smooth within an interval, the solver can integrate any generator it can evaluate pointwise, such as a spin rate that varies sinusoidally along the fiber. Conversely, a step across a breakpoint would violate that assumption: the error estimate would not scale as $h^5$, and the controller would waste rejected steps shrinking $h$ around the jump. Integrating each smooth interval separately avoids this.

\subsection{Optimizations}
\label{sec:numerics:optimizations}

We implement two optimizations that reduce the number of steps on spun/twisted fiber and on helices, without changing the results.

\emph{Integration in the material frame.} On a spun or twisted fiber, the axes of the intrinsic birefringence turn with the glass [Eq.~\eqref{eq:phiint}], so the generator turns along a straight segment that is otherwise uniform. For a fast spin, the solver would require many steps just to keep up with the rotation. Instead, \bifjl{} integrates in the frame that spins and twists with the glass, which we call the ``material frame.'' Writing $J = R(\theta) \tilde J$, with $R(\theta) = \exp(-i\theta\sigma_y)$ a rotation of the transverse axes by $\theta$, lets us write the generator equation [Eq.~\eqref{eq:jones}] as
\begin{equation}
  \frac{\dd\tilde J}{\dd s}=\tilde K\tilde J,\qquad
  \tilde K = R(\theta)^{\mathsf T} K\, R(\theta) + \Ccirc(2\xi),
\end{equation}
\eqdocsec[Integrating-in-the-frame-of-the-core]{_generator_K_material}
where $\xi=d\theta/ds$ is the combined rate of spin and twist. (The circular retarder term $\Ccirc(2\xi)$ comes from differentiating $R(\theta)$.) This change of frame is exact for any generator. On a spun or twisted straight segment, $\tilde K$ is constant, so every step of Eq.~\eqref{eq:cf4} is exact. In this scenario, the step-doubling error of the integrator then vanishes, so the step size doubles at each step, and the segment only takes a few steps to integrate regardless of how long it is.

\emph{Floquet propagation on helices.} On a helix with a constant spin rate (including zero), every term of $\tilde K$ is constant except the bend and tension terms, whose axis is the curvature direction. That direction turns relative to the Bishop frame at the helix's geometric torsion $\tau_g$, and relative to the material frame at $\tau_g-\xi$. The bend and tension terms depend on twice that angle, so $\tilde K$ repeats with period $P=\pi/|\tau_g-\xi|$. The propagator over $n$ whole periods is then the propagator over one period raised to the $n$th power. When an interval holds two or more periods, \bifjl{} checks that $\tilde K$ does repeat, integrates one period, raises it to the $n$th power by repeated squaring, and integrates the remainder of the interval as usual\docsec[Integrating-in-the-frame-of-the-core]{_interval_floquet}.

\subsection{Frequency sensitivity and DGD}
\label{sec:numerical-methods-dgd}

The fiber's DGD is a common measure of PMD that can be calculated from the frequency derivative of $J$~\cite{bibkey:banner2026a}. Rather than taking a numerical derivative, which requires choosing a step in frequency~\cite{bibkey:heffner1992a}, \bifjl{} integrates the sensitivity $G \equiv \partial_\omega J$ alongside $J$:
\begin{equation}
  \frac{dG}{ds} = (\partial_\omega K) J + K G,\qquad G(0) = 0.
  \label{eq:sens}
\end{equation}
\eqsrc{_propagate_interval_sensitivity!}
Together with Eq.~\eqref{eq:jones}, this is one linear equation for the pair $(G,J)$, with the block generator $\left[\begin{smallmatrix} K & \partial_\omega K \\ 0 & K \end{smallmatrix}\right]$. The solver applies the same step, Eq.~\eqref{eq:cf4}, to this block generator\docsec[A-step-that-stays-unitary]{_exp_sensitivity_cf4_step}. Each of its two factors is a block exponential~\cite{bibkey:vanloan1978a},
\begin{equation}
  \exp \!\left(h \begin{bmatrix} M & M_\omega \\ 0 & M \end{bmatrix} \right)
  = \begin{bmatrix} E & F \\ 0 & E \end{bmatrix},
\end{equation}
\eqdocsec[A-step-that-stays-unitary]{exp_block_upper_triangular_2x2}
where $M$ and $M_\omega$ are the weighted sums of $K$ and $\partial_\omega K$ at the two sampling points [Eq.~\eqref{eq:cf4}], $E=\exp(hM)$, and $F$ is the Fr\'echet derivative of the exponential, also evaluated in closed form (App.~\ref{app:expm}). Each factor updates $J\leftarrow EJ$ and $G\leftarrow EG+FJ$\src{_sensitivity_update}. The pair shares one list of breakpoints and one step controller, but each is required to meet a tolerance in its own units: $J$ must meet the tolerance in Eq.~\eqref{eq:Jtol}, while $G$ must meet a tolerance of a similar form
\begin{equation}
    \varepsilon_{\mathrm{abs},\omega} + \varepsilon_\mathrm{rel} \|G\|_F.
\end{equation}
Each error is measured as in Eq.~\eqref{eq:err}, after the global phase of $J$ is removed\docsec[Choosing-the-step]{sensitivity_phase_insensitive_error}. Whichever of the two is closer to its tolerance sets the next step\docsec[Choosing-the-step]{_propagate_interval_sensitivity!}. Note that integrating in the material frame works with $G$ as well as $J$ since the spin/twist phase does not depend on $\omega$\src{_generator_Kω_material}.

At the output, the matrix $H=-iJ^{-1}G$ defines several properties of interest~\cite{bibkey:yariv2007a}: its eigenvalues are the group delays of the two principal states of polarization, which are its eigenvectors\docsec[Principal-states-and-the-differential-group-delay]{pmd_generator}. The DGD is the difference between the two eigenvalues, $\sqrt{(H_{11} - H_{22})^2 + 4|H_{12}|^2}$\docsec[Principal-states-and-the-differential-group-delay]{_dgd_from_hermitian}.

\subsection{Output budgets}
\label{sec:numerics:budgets}

The tolerances $\varepsilon_\mathrm{rel}$, $\varepsilon_\mathrm{abs}$, and $\varepsilon_{\mathrm{abs},\omega}$ bound the error of each step, not of the result. A user is usually interested in the accuracy of the output, so \bifjl{} allows a user-specified output budget instead, defining the largest acceptable change in each output \footnote{The budget controls only the error of the integration. Errors that the two numerical integrations share cannot be discerned. These are errors in the steps before the integration (placing the geometry, transporting the frame and integrating the spin), and errors in the physical model itself: the material coefficients, the birefringence formulas, and the approximations behind them. The budget therefore states how faithfully \bifjl{} solves its model, not how faithfully the model describes a fiber.}. For $J$, this is specified as the angle on the Poincar\'e sphere through which the difference between two solutions rotates the output polarization; for $\partial_\omega J$ and the DGD, the specification has units of time\docsec[What-the-accuracy-budgets-promise]{_jones_angle_difference}. The defaults are $1^\circ$ and 0.1~fs\docapi{OutputBudgets}. \bifjl{} chooses initial tolerances from the budgets, solves, and then solves again with every tolerance divided by 32, repeating until two successive solutions agree within every budget, for every realization of an uncertain fiber (Sec.~\ref{sec:numerics:ensemble})\docsec[What-the-accuracy-budgets-promise]{_initial_budget_params,_tighter_budget_params}. After a set number of attempts (four by default), it reports that the budget was not met rather than returning an unconverged result\docapi{SolveLimits,BudgetNotMetError}. The step tolerances can also be set directly; their defaults are $\varepsilon_\mathrm{rel} = 10^{-9}$, $\varepsilon_\mathrm{abs} = 10^{-12}$, and $\varepsilon_{\mathrm{abs},\omega} = 10^{-12}$\docapi{SolverParams}.

\subsection{Uncertainty and Monte Carlo techniques}
\label{sec:numerics:ensemble}

In \bifjl{}, any user-specified input (e.g.\ segment dimensions, cross-section parameters, bend radii, temperature, tension, twist and spin rates) may be specified as a single number or as an ensemble of samples. Because the map from these inputs to the fiber's polarization transfer function is highly nonlinear, and one of its outputs is periodic, first-order linear error propagation would fail.

Instead, \bifjl{} solves each sample exactly, propagating the samples together for efficiency. The integrator cannot use the same position coordinate for every realization, since some inputs, such as temperature, change the length of a segment. All realizations do, however, share the same list of segments, in the same order and of the same kinds; their parameters may differ, but only a change of length changes the coordinate along which the integrator steps. We therefore map every realization onto the ``nominal'' realization, the one in which every uncertain input takes the mean value of the ensemble of samples\docsec[Stage-2-—-one-grid-for-M-domains]{_nominal_realization}. Quantitatively, let segment $c$ occupy a span $[u_{0c}, u_{0c}+L_{0c}]$ of the nominal arc length $u$, and map it onto realization $j$'s physical segment by the affine map $q_j(u)=\tau_{cj}(u-u_{0c})$, with $\tau_{cj}=A_{cj}/L_{0c}$ and $A_{cj}$ the physical length of segment $c$ in realization $j$. By the chain rule, Eq.~\eqref{eq:jones} becomes
\begin{equation}
  \frac{dJ_j}{dq_j} = K_j(q_j)J_j \quad\Rightarrow\quad \frac{dJ_j}{du} = \tau_{cj} K_j\big(q_j(u)\big) J_j.
\end{equation}
\eqdocsec[The-change-of-variables,-step-by-step]{_ensemble_closure}
Every realization can then be integrated along one shared coordinate, with one shared set of breakpoints. Each realization is still integrated exactly, with no assumption that the map from inputs to outputs is linear, so the full output distribution and every correlation between uncertain inputs are preserved~\cite{bibkey:joint2008a}.

The solve for an uncertain fiber thus has four stages. First, the geometry of every realization is built separately: the segments are placed, connectors are solved, the Bishop frame is computed, and thermal and tension strain are applied. Second, every realization is mapped onto the nominal one, segment $c$ of realization $j$ being stretched by $\tau_{cj}$\docsec[Stage-2-—-one-grid-for-M-domains]{_ensemble_lane_tables}. Third, the realizations' generators are stacked into one ensemble-valued generator, $\tilde K_j(u)=\tau_{cj}K_j\big(\tau_{cj}(u-u_{0c})\big)$\docsec[Stage-3-—-the-ensemble-generator]{_generator_K_ensemble}. Finally, one solve integrates all realizations in lockstep, each as its own $2\times2$ matrix, with steps shared among them. The step controller takes the largest error over all realizations, so every realization meets the tolerance, and the output budgets of Sec.~\ref{sec:numerics:budgets} must hold for every realization\docsec[What-the-accuracy-budgets-promise]{_mcm_pmax}. Because $q_j$ only relabels where a realization is along its own path, each realization's matrix at the end of the nominal fiber is its own Jones matrix, and \bifjl{} returns these as one ensemble whose samples stay paired with their inputs.

\section{Software}
\label{sec:software}

\begin{figure*}[t]
\centering
\resizebox{\textwidth}{!}{\usetikzlibrary{arrows.meta,calc,positioning}
\begin{tikzpicture}[
  node distance=24pt,
  stage/.style={
    draw=stageborder, fill=stagefill, rounded corners=3.5pt, line width=.9pt,
    minimum width=226pt, minimum height=41pt, inner sep=0pt, align=center,
    font=\fontsize{8.5}{10}\selectfont
  },
  aux/.style={stage, minimum width=150pt, inner xsep=5pt},
  input/.style={
    draw=stageborder, fill=stagefill, rounded corners=3.5pt, line width=.9pt,
    minimum height=20.5pt, inner sep=0pt, align=center,
    font=\fontsize{8.5}{11}\selectfont\ttfamily\bfseries
  },
  flow/.style={draw=ink, line width=.8pt, -{Stealth[length=6.5pt,width=6pt]}},
  sampled/.style={flow, draw=inputborder, dash pattern=on 2.7pt off 2.4pt},
  code/.style={font=\fontsize{7.5}{10.5}\selectfont\ttfamily, align=left, inner sep=0pt},
  call/.style={code, right=7pt},
  note/.style={font=\fontsize{8.3}{10.3}\selectfont\itshape, text=ink!70, align=left, inner sep=0pt}
]
\definecolor{ink}{HTML}{202D38}
\definecolor{stageborder}{HTML}{587A9B}
\definecolor{stagefill}{HTML}{E8EEF7}
\definecolor{inputborder}{HTML}{AE793A}
\tikzset{every node/.style={text=ink}}
\node[stage] (path) {\texttt{\doclink{PathModel}{PathModel}}\\[2pt]
  Specify the route as a sequence of segments,\\
  each with its own twist, temperature, and tension.};
\node[stage, below=of path] (model) {\texttt{\doclink[struct]{FiberModel}{FiberModel}}\\[2pt]
  Combine the path with a cross section, a spin\\
  profile, and a reference temperature.};
\node[stage, below=of model] (fiber) {\texttt{\doclink[struct]{Fiber}{Fiber}}\\[2pt]
  Apply strain, resolve connectors, and compute the\\
  Bishop frame and the spin and twist phases.};
\node[stage, below=of fiber] (problem) {
  \texttt{\doclink{PropagationProblem}{PropagationProblem}}\\[2pt]
  Specify the wavelength and the quantities\\to solve for.};
\node[stage, below=of problem] (solution) {\texttt{\doclink{PropagationSolution}{PropagationSolution}}\\[2pt]
  Read off fiber observables in the lab frame\\
  with solver convergence estimates.};

\draw[flow] (path) -- node[call]
  {\doclink[path::PathModel]{FiberModel}{FiberModel}(path; cross\_section, T\_ref\_K, spin)} (model);
\draw[flow] (model) -- coordinate[midway] (realize) node[call]
  {\doclink[model::FiberModel]{solve}{solve}(model; uncertainty = draw1)} (fiber);
\draw[flow] (fiber) -- node[call]
  {\doclink{PropagationProblem}{PropagationProblem}(fiber, wavelength\_m; quantities)} (problem);
\draw[flow] (problem) -- coordinate[midway] (propagate) node[call]
  {\doclink[problem::PropagationProblem]{solve}{solve}(problem; budgets)} (solution);

\node[aux, left=44pt of path] (group) {\texttt{\doclink{ParticleGroup}{ParticleGroup}}\\[2pt]
  Register distributions for the\\uncertain inputs, jointly if correlated.};
\node[aux, minimum height=52pt] (samples) at (group |- model)
  {\texttt{\doclink{ParticleGroupSolution}{ParticleGroupSolution}, Particles}\\[2pt]
  A record of the draw, and an array\\of samples for each registered input.};
\draw[flow] (group) --
  node[code, left=7pt] {draw1, p1, p2 =}
  node[call] {\doclink[group::ParticleGroup]{solve}{solve}(group; nsamples)} (samples);
\draw[sampled] ([yshift=12pt]samples.east) to[out=0,in=180] (path.west);
\draw[sampled] (samples.east) -- (model.west);
\draw[sampled, shorten >=2pt] ([yshift=-14pt]samples.east) to[out=0,in=180]
  ($(samples.east |- realize)+(30pt,0)$) -- (realize);

\node[aux] (budgets) at (group |- propagate) {\texttt{\doclink{OutputBudgets}{OutputBudgets}}\\[2pt]
  Convergence targets for $J$ (rad) and\\
  $\partial J/\partial\omega$ (s) referenced to the fiber end.};
\draw[sampled, shorten >=2pt] (budgets.east) -- (propagate);

\node[code, right=34pt of path] (segments)
  {\doclink{straight!}{straight!}, \doclink{bend!}{bend!}, \doclink{helix!}{helix!},\\\doclink{catenary!}{catenary!}, \doclink{jumpto!}{jumpto!},\\\doclink{rotator!}{rotator!}, \doclink{labframe!}{labframe!}};
\draw[flow, shorten <=3pt] (segments.west) -- (path.east);
\node[aux, right=30pt of model] (section)
  {\texttt{\doclink{StepIndexCrossSection}{StepIndexCrossSection}}\\[2pt]
  Specify the core and cladding glasses,\\diameters, and core ellipticity.};
\draw[sampled] (section.west) -- (model.east);
\node[input, minimum width=58pt] (smf) at (section |- fiber) {\doclink{SMF28}{SMF28}()};
\draw[flow] (smf) -- (section);
\node[code, right=34pt of solution] (fields)
  {\doclink{PropagationSolution}{solution.J}, \doclink{PropagationSolution}{solution.J\_dw},\\\doclink{dgd}{solution.dgd}, \doclink{PropagationSolution}{solution.phase}};
\draw[flow, shorten >=3pt] (solution.east) -- (fields.west);
\end{tikzpicture}}
\caption{The workflow and primary objects of a \bifjl{} calculation and how they relate to one another. Dashed arrows mark inputs, e.g.\ the cross section or the sampled values for an uncertain calculation
(Sec.~\ref{sec:software:uncertainty}).}
\label{fig:workflow}
\end{figure*}
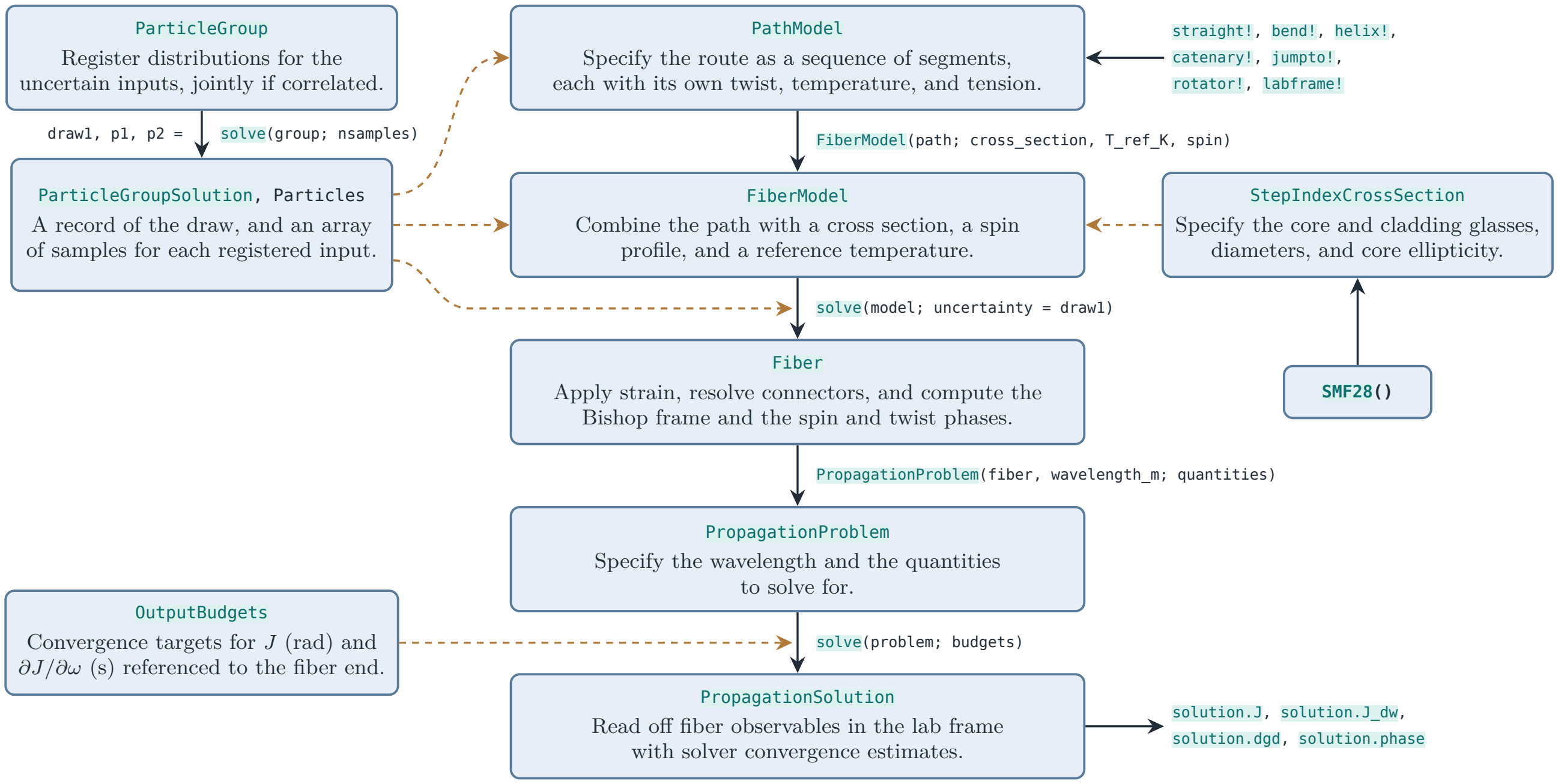

\subsection{Specifying and solving a fiber}

\bifjl{} is designed to separate the different pieces of a fiber that a user must describe---its route, its material, its cross-sectional geometry, and its environment---so that one description can be analyzed under different conditions. As such, a \bifjl{} calculation passes through five objects, each made from the one before, as shown in Fig.~\ref{fig:workflow}. Listing~\ref{lst:author} shows a complete example of this workflow in code. 

First, a fiber's three-dimensional route is specified as a \code{\doclink{PathModel}{PathModel}}, a set of segments whose geometry is parametrized. A \code{PathModel} starts at the lab origin, pointing along $+x$, and each segment is appended in the frame in which the previous one ends, so the path's tangent is continuous by construction. The canonical segment types available are straights, circular bends, helices, and catenaries, as in Fig.~\ref{fig:fiber-example}; a bend, helix, or catenary takes an angle that orients it about the incoming tangent\docapi{StraightSegment,BendSegment,HelixSegment,CatenarySegment}. Additionally, the segment type \code{\docseclink[The-curve]{jumpto!}{jumpto!}} allows the fiber to reach a user-specified global target point, optionally with a prescribed tangent, by two arcs of a minimum bend radius joined by a straight segment. The ending connector \code{\doclink{labframe!}{labframe!}} is a special \code{jumpto!} that ends the path along $+x$, a tangent and direction we call the ``lab output port,'' which fixes the basis of the output Jones matrix.

\begin{listing}[ht!]
\caption{Specifying a routed, spun fiber and solving for its DGD. This computation gives a DGD of 8.6~fs.}
\label{lst:author}
\begin{juliacode}
\codeln\PYG{k}{using}\PYG{+w}{ }\PYG{n}{Bifrost}
\codeln
\codeln\PYG{n}{xs}\PYG{+w}{ }\PYG{o}{=}\PYG{+w}{ }\PYG{n}{SMF28}\PYG{p}{(}\PYG{n}{ellipticity\PYGZus{}axis\PYGZus{}ratio}\PYG{+w}{ }\PYG{o}{=}\PYG{+w}{ }\PYG{l+m+mf}{1.01}\PYG{p}{)}
\codeln
\codeln\PYG{n}{path}\PYG{+w}{ }\PYG{o}{=}\PYG{+w}{ }\PYG{n}{PathModel}\PYG{p}{()}\PYG{+w}{ }\PYG{c}{\PYGZsh{} lab origin, along +x}
\codeln\PYG{n}{helix!}\PYG{p}{(}\PYG{n}{path}\PYG{p}{;}\PYG{+w}{ }\PYG{n}{radius}\PYG{+w}{ }\PYG{o}{=}\PYG{+w}{ }\PYG{l+m+mf}{0.08}\PYG{p}{,}\PYG{+w}{ }\PYG{n}{pitch}\PYG{+w}{ }\PYG{o}{=}\PYG{+w}{ }\PYG{l+m+mf}{0.002}\PYG{p}{,}\PYG{+w}{ }\PYG{n}{turns}\PYG{+w}{ }\PYG{o}{=}\PYG{+w}{ }\PYG{l+m+mi}{20}\PYG{p}{,}
\codeln\PYG{+w}{      }\PYG{n}{meta}\PYG{+w}{ }\PYG{o}{=}\PYG{+w}{ }\PYG{p}{[}\PYG{n}{Nickname}\PYG{p}{(}\PYG{l+s}{\PYGZdq{}spool\PYGZdq{}}\PYG{p}{)])}
\codeln\PYG{n}{straight!}\PYG{p}{(}\PYG{n}{path}\PYG{p}{;}\PYG{+w}{ }\PYG{n}{length}\PYG{+w}{ }\PYG{o}{=}\PYG{+w}{ }\PYG{l+m+mf}{1.0}\PYG{p}{,}\PYG{+w}{ }\PYG{n}{twist}\PYG{+w}{ }\PYG{o}{=}\PYG{+w}{ }\PYG{l+m+mf}{0.5}\PYG{p}{)}\PYG{+w}{ }\PYG{c}{\PYGZsh{} rad/m}
\codeln\PYG{n}{catenary!}\PYG{p}{(}\PYG{n}{path}\PYG{p}{;}\PYG{+w}{ }\PYG{n}{a}\PYG{+w}{ }\PYG{o}{=}\PYG{+w}{ }\PYG{l+m+mf}{5.0}\PYG{p}{,}\PYG{+w}{ }\PYG{n}{length}\PYG{+w}{ }\PYG{o}{=}\PYG{+w}{ }\PYG{l+m+mf}{6.0}\PYG{p}{,}
\codeln\PYG{+w}{          }\PYG{n}{meta}\PYG{+w}{ }\PYG{o}{=}\PYG{+w}{ }\PYG{p}{[}\PYG{n}{MetaAdd}\PYG{p}{(}\PYG{l+s+ss}{:T\PYGZus{}K}\PYG{p}{,}\PYG{+w}{ }\PYG{l+m+mf}{3.0}\PYG{p}{)])}\PYG{+w}{ }\PYG{c}{\PYGZsh{} +3 K}
\codeln\PYG{n}{bend!}\PYG{p}{(}\PYG{n}{path}\PYG{p}{;}\PYG{+w}{ }\PYG{n}{radius}\PYG{+w}{ }\PYG{o}{=}\PYG{+w}{ }\PYG{l+m+mf}{0.05}\PYG{p}{,}\PYG{+w}{ }\PYG{n}{angle}\PYG{+w}{ }\PYG{o}{=}\PYG{+w}{ }\PYG{n+nb}{π}\PYG{o}{/}\PYG{l+m+mi}{2}\PYG{p}{,}
\codeln\PYG{+w}{      }\PYG{n}{axis\PYGZus{}angle}\PYG{+w}{ }\PYG{o}{=}\PYG{+w}{ }\PYG{n+nb}{π}\PYG{o}{/}\PYG{l+m+mi}{4}\PYG{p}{,}
\codeln\PYG{+w}{      }\PYG{n}{meta}\PYG{+w}{ }\PYG{o}{=}\PYG{+w}{ }\PYG{p}{[}\PYG{n}{MetaAdd}\PYG{p}{(}\PYG{l+s+ss}{:tension}\PYG{p}{,}\PYG{+w}{ }\PYG{l+m+mf}{0.5}\PYG{p}{)])}\PYG{+w}{ }\PYG{c}{\PYGZsh{} 0.5 N}
\codeln\PYG{n}{labframe!}\PYG{p}{(}\PYG{n}{path}\PYG{p}{)}\PYG{+w}{ }\PYG{c}{\PYGZsh{} connect to the lab output port}
\codeln
\codeln\PYG{n}{model}\PYG{+w}{ }\PYG{o}{=}\PYG{+w}{ }\PYG{n}{FiberModel}\PYG{p}{(}\PYG{n}{path}\PYG{p}{;}\PYG{+w}{ }\PYG{n}{cross\PYGZus{}section}\PYG{+w}{ }\PYG{o}{=}\PYG{+w}{ }\PYG{n}{xs}\PYG{p}{,}
\codeln\PYG{+w}{      }\PYG{n}{T\PYGZus{}ref\PYGZus{}K}\PYG{+w}{ }\PYG{o}{=}\PYG{+w}{ }\PYG{l+m+mf}{293.15}\PYG{p}{,}\PYG{+w}{ }\PYG{n}{spin}\PYG{+w}{ }\PYG{o}{=}\PYG{+w}{ }\PYG{l+m+mi}{2}\PYG{n+nb}{π}\PYG{p}{)}\PYG{+w}{ }\PYG{c}{\PYGZsh{} 1 turn/m}
\codeln\PYG{n}{fiber}\PYG{+w}{ }\PYG{o}{=}\PYG{+w}{ }\PYG{n}{solve}\PYG{p}{(}\PYG{n}{model}\PYG{p}{)}
\codeln\PYG{n}{problem}\PYG{+w}{ }\PYG{o}{=}\PYG{+w}{ }\PYG{n}{PropagationProblem}\PYG{p}{(}\PYG{n}{fiber}\PYG{p}{,}\PYG{+w}{ }\PYG{l+m+mf}{1550e\PYGZhy{}9}\PYG{p}{;}
\codeln\PYG{+w}{      }\PYG{n}{quantities}\PYG{+w}{ }\PYG{o}{=}\PYG{+w}{ }\PYG{p}{(}\PYG{l+s+ss}{:J}\PYG{p}{,}\PYG{+w}{ }\PYG{l+s+ss}{:J\PYGZus{}dw}\PYG{p}{,}\PYG{+w}{ }\PYG{l+s+ss}{:dgd}\PYG{p}{))}
\codeln\PYG{n}{budgets}\PYG{+w}{ }\PYG{o}{=}\PYG{+w}{ }\PYG{n}{OutputBudgets}\PYG{p}{(}\PYG{n}{J}\PYG{+w}{ }\PYG{o}{=}\PYG{+w}{ }\PYG{n}{deg2rad}\PYG{p}{(}\PYG{l+m+mi}{1}\PYG{p}{),}\PYG{+w}{ }\PYG{n}{J\PYGZus{}dw}\PYG{+w}{ }\PYG{o}{=}\PYG{+w}{ }\PYG{l+m+mf}{0.1e\PYGZhy{}15}\PYG{p}{)}
\codeln\PYG{n}{solution}\PYG{+w}{ }\PYG{o}{=}\PYG{+w}{ }\PYG{n}{solve}\PYG{p}{(}\PYG{n}{problem}\PYG{p}{;}\PYG{+w}{ }\PYG{n}{budgets}\PYG{p}{)}
\codeln\PYG{n}{dgd}\PYG{+w}{ }\PYG{o}{=}\PYG{+w}{ }\PYG{n}{solution}\PYG{o}{.}\PYG{n}{dgd}
\end{juliacode}

\end{listing}

Also allowed in the path is a zero-length \code{\doclink{rotator!}{rotator!}} which inserts a fixed polarization rotation. This exists mainly for compatibility with previous conventional models~\cite{bibkey:brodsky2006a}, to compute with random orientations as needed.

Each segment may carry a constant twist rate, a temperature offset [\code{\doclink{MetaAdd}{MetaAdd}(:T\_K, ΔT)}], an axial tension [\code{MetaAdd(:tension, F)}], and/or an additive or multiplicative change to any of its geometric fields\docapi{MetaMul}. Segments may also carry nicknames in their metadata\docapi{Nickname}. Listing~\ref{lst:author} shows examples of this.

This model of a fiber's path is passed into the second layer of a \bifjl{} calculation, a \code{\doclink[path::PathModel]{FiberModel}{FiberModel}}, which bundles the path together with a cross section, a reference temperature, and the material spin profile. The spin profile is allowed to be either constant or sinusoidal along the fiber\docsec[Spin-the-fiber]{_author_spin}. A cross section is a step-index profile built from glass compositions, from which the library computes the mode, the dispersion, and the birefringence coefficients of Sec.~\ref{sec:model}. The preset cross section \code{\doclink{SMF28}{SMF28}()} used in Listing~\ref{lst:author} matches the datasheet of Corning SMF-28e+ fiber, a common commercial telecommunications fiber, as closely as our binary-glass step-index model allows (see also Sec.~\ref{sec:demos:smf28}). 

Once constructed, a \code{FiberModel} must be ``solved'' via a call to \code{\doclink[model::FiberModel]{solve}{solve}(model)}. This solving process does several things: (1) applies the strain of thermal changes and tension forces onto each segment's length; (2) builds the \code{jumpto!} connectors, which require knowledge of where the path prior to the connector ends and in what orientation; and (3) determines the Bishop frame and spin and twist phases at all points on the path. Solving a \code{FiberModel} returns a \code{\doclink[struct]{Fiber}{Fiber}}, whose geometric and optical properties can be queried anywhere along the fiber.

To calculate properties of the fiber as a whole, e.g.\ its Jones matrix or DGD, one must specify the wavelength of the light propagating in the fiber along with what quantities one desires. A user specifies these with a \code{\doclink{PropagationProblem}{PropagationProblem}}. \bifjl{} can find the fiber's Jones matrix $J$ and its frequency derivative $\partial_\omega J$, the fiber's DGD, and/or the fiber's common-mode phase delay. Broadcasting the problem over a list of wavelengths reuses the realized \code{Fiber}, one of the benefits of our layered architecture.

Finally, \code{\doclink[problem::PropagationProblem]{solve}{solve}(problem)} integrates the generator of Sec.~\ref{sec:model} by the methods of Sec.~\ref{sec:numerics}, repeating until two successive solutions agree within the output budgets of Sec.~\ref{sec:numerics:budgets}. The \code{\doclink{PropagationSolution}{PropagationSolution}} object holds the values of the requested quantities along with the step counts and error estimates of each run.

\subsection{Connectors}
\label{sec:software:connectors}

\begin{figure*}[t]
\centering
\includegraphics[width=0.95\textwidth]{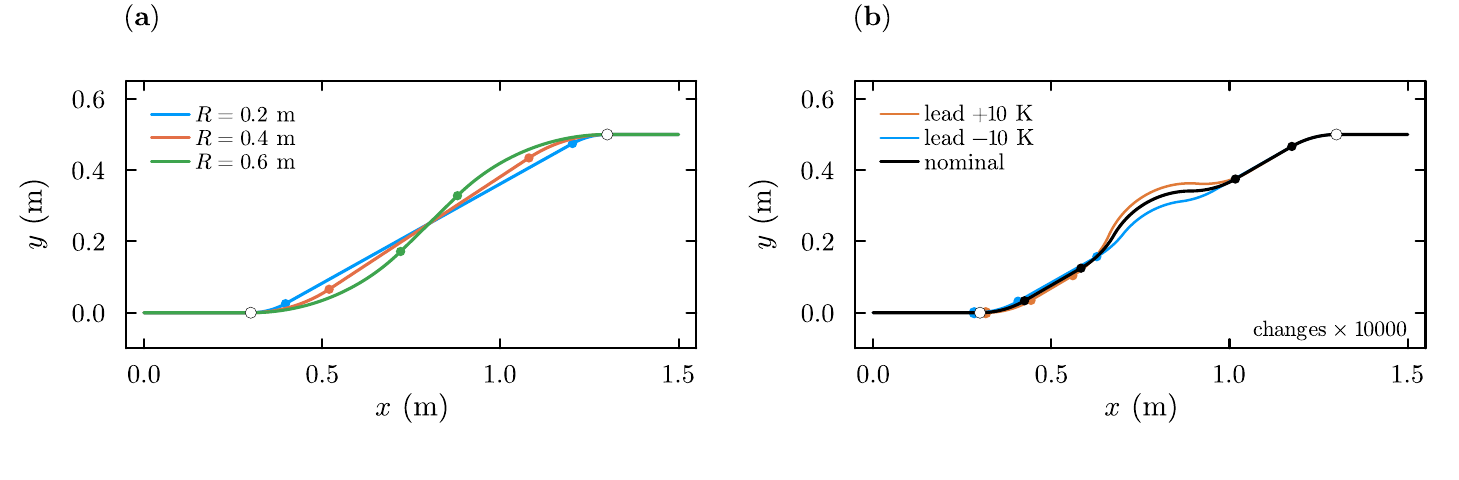}
\caption{Behaviors of \code{jumpto!} connectors as a function of input parameters. (a)~A \code{jumpto!} connector, from the end of a 0.3-m straight lead-in (left open circle) to a fixed point which it reaches with its tangent along $+x$ (right open circle), for minimum bend radii $R$ from 0.2 to 0.6~m. Each connector is two arcs of radius $R$ joined by a straight segment; filled dots mark where arcs and straights meet. (b)~A connector with $R = 0.25$~m, in a fiber whose lead-in carries a temperature offset. Because of the temperature offset, \bifjl{} gives the connector an expansion joint (black, between the two inner dots), made of three arcs in the middle of the straight part of the connector. Heating (orange) or cooling (blue) the lead by 10~K lengthens or shortens it by 1.6~$\mu$m, and the joint opens or closes by 10.5~$\mu$rad, so that the connector keeps its length and still reaches its target. The changes are magnified by $10^4$ here for scale. Filled dots mark the end of the connector's first arc, the start and end of the expansion joint, and the end of the connector's straight segment.\srcdemo{connectors.jl}}
\label{fig:connectors}
\end{figure*}

Real fibers often run between fixed points, such as a connector on an optical table and a port on a rack, and the exact shape of the fiber between them is rarely known or even worth specifying. The \code{jumpto!} connector segment type fills such a gap. Given the point the fiber must reach (in the global coordinate system), and optionally the direction in which it arrives, \bifjl{} builds a route consisting of an arc, a straight, and a second arc, with both arcs at the connector's minimum bend radius $R$. Figure~\ref{fig:connectors}(a) shows connectors between the same two points for three values of $R$. A smaller radius gives tighter arcs and a longer straight; a larger radius gives a gentler route that is slightly longer, here 1.126~m for $R = 0.2$~m and 1.155~m for $R = 0.6$~m. A connector's arcs are ordinary bends, so they contribute bend birefringence [Eq.~\eqref{eq:bend}] like any other bend in the route.

Because real fiber ends are usually fixed in space, a connector must also absorb changes in the rest of the fiber. Solving a fiber applies the strain of temperature and tension before it builds the connectors, so a segment that lengthens moves the start of every connector after it. A real fiber held at two points takes up such a change by changing its shape without changing its length, since the parts of the fiber that are not heated do not stretch. \bifjl{} does the same: in a fiber where any segment carries a temperature offset or a tension, each connector carries an ``\docseclink[The-expansion-joint]{jumpto!}{expansion joint},'' three arcs of radius $R$ that turn the fiber by $+\varphi$, $-2\varphi$, and $+\varphi$, placed in the middle of its straight segment. The joint stores a little slack, and its angle $\varphi$ adjusts so that the connector keeps the length of its own glass while it still reaches its target. Figure~\ref{fig:connectors}(b) shows this for a connector with bend radius $R = 0.25$~m. The joint angle is $30^\circ$ at the nominal temperature; heating its 0.3-m lead by 10~K lengthens the lead by 1.6~$\mu$m, and the joint opens by 10.5~$\mu$rad to take up the difference. (These changes are magnified $10^4$ times to be visible in Fig.~\ref{fig:connectors}.) The same behavior keeps the fixed points of a route in place when temperatures are uncertain (see below), as in the thermal drift demonstration of Sec.~\ref{sec:demos:drift}.

\subsection{Uncertainty}
\label{sec:software:uncertainty}

Any input that has some uncertainty, or that a user would like to simulate as having uncertainty, may be described that way in \bifjl{}. This includes lengths, bend radii, temperatures, spin rates, and core axis ratios, along with the rotation in \code{rotator!} segments. Listing~\ref{lst:mcm} shows an example. The distributions of the uncertain parameters are registered with a \code{ParticleGroup}, and \code{\doclink[group::ParticleGroup]{solve}{solve}(group; nsamples)} draws samples jointly; this includes joint distributions if a user specifies these, allowing correlations to stay preserved\docapi{newparticle!}. The call to \code{solve()} returns a record of the sampling (a ``draw'') as well as the sampled values, which are \code{Particles} from MonteCarloMeasurements.jl~\cite{bibkey:baggecarlson2020a}, arrays of samples whose arithmetic acts on every sample at once. The sampled values are then given to the corresponding parameter when the user specifies their \code{PathModel} or cross section.

When the user solves their \code{FiberModel}, they pass in the draw, and the solver builds one fiber per sample. Propagation advances all realizations together (Sec.~\ref{sec:numerics:ensemble}), and each output (the Jones matrix, the DGD, etc.) is a \code{Particles} whose $n$th sample belongs to the $n$th realization, so correlations between outputs are kept\docapi[fiber::Fiber]{scalarize}.

\begin{listing}[t]
\caption{A 30-m outdoor fiber at an uncertain temperature, $-5^\circ$C$\,+\,\Delta T$ with $\Delta T$ a normal distribution with mean zero and width 10~K. The resulting DGD (for the seeded draw) is about $106.6\pm0.7$~fs, representing the mean and standard deviation of 200 samples.}
\label{lst:mcm}
\begin{juliacode}
\codeln\PYG{k}{using}\PYG{+w}{ }\PYG{n}{Bifrost}\PYG{p}{,}\PYG{+w}{ }\PYG{n}{Distributions}\PYG{p}{,}\PYG{+w}{ }\PYG{n}{Random}
\codeln
\codeln\PYG{n}{group}\PYG{+w}{ }\PYG{o}{=}\PYG{+w}{ }\PYG{n}{ParticleGroup}\PYG{p}{()}
\codeln\PYG{n}{newparticle!}\PYG{p}{(}\PYG{n}{group}\PYG{p}{,}\PYG{+w}{ }\PYG{l+s}{\PYGZdq{}ΔT\PYGZus{}K\PYGZdq{}}\PYG{p}{,}\PYG{+w}{ }\PYG{n}{Normal}\PYG{p}{(}\PYG{l+m+mi}{0}\PYG{p}{,}\PYG{+w}{ }\PYG{l+m+mi}{10}\PYG{p}{))}
\codeln\PYG{n}{Random}\PYG{o}{.}\PYG{n}{seed!}\PYG{p}{(}\PYG{l+m+mi}{2026}\PYG{p}{)}
\codeln\PYG{n}{draw1}\PYG{p}{,}\PYG{+w}{ }\PYG{n}{ΔT\PYGZus{}K1}\PYG{+w}{ }\PYG{o}{=}\PYG{+w}{ }\PYG{n}{solve}\PYG{p}{(}\PYG{n}{group}\PYG{p}{;}\PYG{+w}{ }\PYG{n}{nsamples}\PYG{+w}{ }\PYG{o}{=}\PYG{+w}{ }\PYG{l+m+mi}{200}\PYG{p}{)}
\codeln
\codeln\PYG{n}{path}\PYG{+w}{ }\PYG{o}{=}\PYG{+w}{ }\PYG{n}{PathModel}\PYG{p}{()}
\codeln\PYG{n}{straight!}\PYG{p}{(}\PYG{n}{path}\PYG{p}{;}\PYG{+w}{ }\PYG{n}{length}\PYG{+w}{ }\PYG{o}{=}\PYG{+w}{ }\PYG{l+m+mf}{30.0}\PYG{p}{,}\PYG{+w}{ }\PYG{n}{meta}\PYG{+w}{ }\PYG{o}{=}\PYG{+w}{ }\PYG{p}{[}\PYG{n}{MetaAdd}\PYG{p}{(}\PYG{l+s+ss}{:T\PYGZus{}K}\PYG{p}{,}\PYG{+w}{ }\PYG{n}{ΔT\PYGZus{}K1}\PYG{p}{)])}
\codeln\PYG{n}{labframe!}\PYG{p}{(}\PYG{n}{path}\PYG{p}{)}
\codeln\PYG{n}{xs}\PYG{+w}{ }\PYG{o}{=}\PYG{+w}{ }\PYG{n}{SMF28}\PYG{p}{(}\PYG{n}{ellipticity\PYGZus{}axis\PYGZus{}ratio}\PYG{+w}{ }\PYG{o}{=}\PYG{+w}{ }\PYG{l+m+mf}{1.01}\PYG{p}{)}
\codeln\PYG{n}{model}\PYG{+w}{ }\PYG{o}{=}\PYG{+w}{ }\PYG{n}{FiberModel}\PYG{p}{(}\PYG{n}{path}\PYG{p}{;}\PYG{+w}{ }\PYG{n}{cross\PYGZus{}section}\PYG{+w}{ }\PYG{o}{=}\PYG{+w}{ }\PYG{n}{xs}\PYG{p}{,}\PYG{+w}{ }\PYG{n}{T\PYGZus{}ref\PYGZus{}K}\PYG{+w}{ }\PYG{o}{=}\PYG{+w}{ }\PYG{l+m+mf}{268.15}\PYG{p}{)}
\codeln\PYG{n}{fiber}\PYG{+w}{ }\PYG{o}{=}\PYG{+w}{ }\PYG{n}{solve}\PYG{p}{(}\PYG{n}{model}\PYG{p}{;}\PYG{+w}{ }\PYG{n}{uncertainty}\PYG{+w}{ }\PYG{o}{=}\PYG{+w}{ }\PYG{n}{draw1}\PYG{p}{)}
\codeln\PYG{n}{problem}\PYG{+w}{ }\PYG{o}{=}\PYG{+w}{ }\PYG{n}{PropagationProblem}\PYG{p}{(}\PYG{n}{fiber}\PYG{p}{,}\PYG{+w}{ }\PYG{l+m+mf}{1550e\PYGZhy{}9}\PYG{p}{;}
\codeln\PYG{+w}{      }\PYG{n}{quantities}\PYG{+w}{ }\PYG{o}{=}\PYG{+w}{ }\PYG{p}{(}\PYG{l+s+ss}{:dgd}\PYG{p}{,))}
\codeln\PYG{n}{solution}\PYG{+w}{ }\PYG{o}{=}\PYG{+w}{ }\PYG{n}{solve}\PYG{p}{(}\PYG{n}{problem}\PYG{p}{)}
\codeln\PYG{n}{dgd}\PYG{+w}{ }\PYG{o}{=}\PYG{+w}{ }\PYG{n}{solution}\PYG{o}{.}\PYG{n}{dgd}
\end{juliacode}

\end{listing}

\subsection{Other tools}

Beyond the fundamental workflow of the last few sections, several of \bifjl{}'s lower layers work on their own. The material layer gives the dispersion and the elastic, photoelastic, and thermal material constants of doped silica glasses. \code{\doclink{cross_section_report}{cross\_section\_report}} gives a fiber's optical properties at a chosen wavelength and temperature (see Sec.~\ref{sec:demos:smf28}). The path layer answers geometric queries, such as position, curvature, and the Bishop frame.

There are a few additional modules for inspecting, using, and understanding the results of a \bifjl{} calculation. The \code{PolarizationMath} module provides Jones, Stokes, and Mueller types, with conversions and standard elements such as wave plates and rotators\docapi{JonesMatrix,StokesVector,MuellerMatrix}. This module also allows for calculation of the eigenstates of a Jones matrix, including an uncertain one\docapi{eigenpolarizations}. With Plots.jl loaded, a user has access to plot recipes to draw a path's centerline, a cross-section report, and polarization states, either on the Poincar\'e sphere or as polarization ellipses. The plot recipes include quantile bands or sample clouds for uncertain results, and an interactive inspector steps along a path's arc length with a live readout of its geometry and spin phase. Some of the plots in the demonstrations of Sec.~\ref{sec:demos} are made with these recipes. Finally, the \code{Nonlinear} module computes Raman and Brillouin gain and noise, which are described in companion work~\cite{shahi2027a}.

Though written in Julia, \bifjl{} also includes a Python wrapper API. This allows users to access all the functionalities of \bifjl{} via Python if desired. Running a \bifjl{} Python code starts a Julia environment under the hood, and all computation takes place within Julia; data is passed between the Julia environment and Python as needed. This allows users to take advantage of optimization offered by Julia while in a Python environment, which may be more familiar to some users. 

\subsection{Automated test suite}

An automated test suite verifies and validates \bifjl{} with about 22\,000 tests, which we can broadly sort into five kinds. 

Two kinds of tests, guardrail and regression tests, verify fundamental behaviors of the library. Guardrail tests check invariants that must hold for every input. For instance, a set of guardrail tests verifies that the Bishop frame stays orthonormal along a path\srctest[orthonormal over a mixed path]{test_bishop_frame.jl}; another set checks that the ensemble solver, which integrates all realizations of an uncertain fiber at once, agrees with a set of independent solves of each realization to within solver tolerance\srctest[hand-built scalar ensemble]{test_mcm_correctness.jl}. Regression tests record \bifjl{}'s own reviewed output for a set of calculations; when a change is made, the calculation is re-run and the result compared to the recorded value, and any change is flagged\srctest[scalar pins]{test_propagation_pins.jl}.

The other three kinds of tests examine the physics that \bifjl{} produces against independent implementations (comparison tests), independently derived closed-form or limiting-case physics results (physics tests), and measured or tabulated data published in prior work (validation tests). Comparison tests check agreement with independent implementations; among these, the Jones, Stokes, and Mueller algebra is checked against the library \texttt{pypolar}~\cite{bibkey:prahl2026a}\srctest[PolarizationMath vs pypolar]{test_compare_pypolar.jl}, and the effective index and effective area of SMF-28-like fiber are checked against the finite-element values of Ref.~\cite{bibkey:deroh2018a} (see Sec.~\ref{sec:demos:smf28})\srctest[3.6 mol]{test_validation_deroh2018.jl}. The physics tests include checks on the exact DGD of a fiber spun at a constant rate, Eq.~\eqref{eq:dgdexact}, and its fast-spin limit~\cite{bibkey:barlow1981a}\srctest[exact effective length]{test_barlow-1981-ao-spun-twisted-fiber.jl}; the residual circular birefringence of such fiber, Eq.~\eqref{eq:residualcirc}~\cite{bibkey:laming1989a}\srctest[Laming]{test_laming-1989-jlt-spun-fiber-sensors.jl}; the Jones matrix of a twisted fiber with an elliptical core~\cite{bibkey:barlow1981a}\srctest[twisted birefringent fibre]{test_barlow-1981-ao-spun-twisted-fiber.jl}; the DGD growth rate under sinusoidal spin~\cite{bibkey:pizzinat2003a}\srctest[first-order DGD growth rate]{test_spun_fiber_modulated.jl}, and the absence of residual circular birefringence when the spin profile is symmetric over each period~\cite{bibkey:galtarossa2008a}\srctest[no circular birefringence]{test_spun_fiber_modulated.jl}; the net birefringence of a spun fiber wound in a coil~\cite{bibkey:przhiyalkovskiy2020a} (see Sec.~\ref{sec:demos:spin-interactions})\srctest[splitting of the helical modes]{test_przhiyalkovskiy-2020-jlt-bent-spun-fiber.jl}; the coefficient and sign of twist-induced circular  birefringence~\cite{bibkey:tentori2012a,bibkey:ulrich1979a,bibkey:rashleigh1983a}\srctest[coefficient is g]{test_fiber_twist_validation.jl}; the out-of-plane slow axis of a bent fiber~\cite{bibkey:ulrich1980a}\srctest[out-of-plane axis is slow]{test_birefringence_signs.jl}; the absence of twist in the Bishop frame, $\langle d\eone/ds, \etwo\rangle = 0$, on straight segments\srctest[zero twist about the tangent]{test_bishop_frame.jl}; and the rotation of linear polarization by the solid angle $\Omega = 2\pi N(1-\cos\theta_p)$ after $N$ turns of a uniform helix of pitch angle $\theta_p$~\cite{bibkey:tomita1986a} (see Sec.~\ref{sec:demos:berry})\srctest[rotation is the solid angle]{test_tomita-1986-prl-helical-fiber-rotation.jl}. Finally, some examples of validation tests include the magnitudes of bend and tension birefringence~\cite{bibkey:ulrich1980a,bibkey:rashleigh1980a}\srctest[literature validation]{test_fiber_cross_section.jl}, the rotation measured in a helically wound fiber~\cite{bibkey:tomita1986a} (see Sec.~\ref{sec:demos:berry})\srctest[Tomita and Chiao 1986 Fig. 3 rotation]{test_tomita-1986-prl-helical-fiber-rotation.jl}, and the optical properties of SMF-28 fiber against its datasheet~\cite{bibkey:corning2024a} (see Sec.~\ref{sec:demos:smf28})\srctest[SMF28 datasheet validation]{test_fiber_presets.jl}. 

\subsection{Computational cost}
\label{sec:software:cost}

To give a sense of computational cost for a typical \bifjl{} calculation, we used the benchmark harness in the repository, run with Julia~1.12.7 on a 20-core Arm desktop with ten Cortex-X925 cores and ten Cortex-A725 cores and 128~GB of memory. We report the fastest~\cite{bibkey:chen2016a} of three to five runs, timed after compilation. Every solve asks for $J$ with an output budget of 0.25${}^\circ$ (Sec.~\ref{sec:numerics:budgets}). The time taken to complete a solve is determined both by the number of steps and by the time each step takes, so we present step counts along with time below. The step counts include both accepted and rejected steps. We also present memory allocated for each benchmark.

The results, presented in Table~\ref{tab:cost}, come from solving two routes of spun SMF-28-like fiber, with a core axis ratio of 1.02 and a spin period of 12~m. The 914-m route has a 30-m spool of 25-cm diameter, eight $90^\circ$ bends of 15-cm radius, and 840~m of gently curved transit; the 10.2-km route repeats this construction with three spools.

In a \bifjl{} calculation, the step count for a calculation depends only on the fiber and the requested accuracy, not on the device doing the computation. Since \bifjl{} integrates in the material frame (Sec.~\ref{sec:numerics:optimizations}), the generator is constant along a straight segment, whatever its beat length or spin. Thus, for instance, a 100-m straight segment takes 20 steps for every core axis ratio from 1.005 to 1.05 and every spin period from 12~m down to 1~m. More steps are needed where the generator varies, for instance at bends. The cost of a route therefore grows with its number of segments, especially those that bend. The cost grows only weakly with its length: the 914-m route used for benchmarking below takes 249 steps, while the 10.2-km route takes 987. Additionally, it is relatively inexpensive to increase accuracy, since the integrator is fourth order [Eq.~\eqref{eq:cf4}]; each tenfold reduction of the budget on $J$, starting from $0.25^\circ$, multiplies the step count of the 914-m route by 1.4 to 1.6, and a thousandfold reduction multiplies it by 3.3. Requesting $\partial_\omega J$ and the DGD along with $J$ multiplies the step count by roughly four.

Across the routes tested, on the hardware described above, a step takes about 2.2~$\mu$s. Steps on a helix take longer due to the Floquet propagation calculation (Sec.~\ref{sec:numerics:optimizations}), in exchange for fewer steps on the helix. Requesting $\partial_\omega J$ and the DGD roughly doubles the time for a step to complete. 

Also included in the 1.0~ms of the 914-m route are building the fiber from its model (0.1~ms) and a fixed cost of the benchmark, which runs a full garbage collection before each solve.
A profile of the 914-m route puts about 45\% of the time in evaluating the generator $K(s)$ at the integrator's sampling points. The $2\times2$ matrix exponentials take about 7\%, and the material and stress models take about 5\%.

When a fiber has uncertain parameters, the samples are integrated together, through one shared sequence of steps (Sec.~\ref{sec:numerics:ensemble}), so the time of a step grows with the number of samples. When the uncertain input leaves the geometry unchanged, the step count grows only very weakly with sample count: 100 samples of the core axis ratio of the 914-m route take 271 steps, against 249 for one fiber. An uncertain input that moves the geometry of the fiber, such as a temperature which expands segments, requires that every sample resolve its own downstream \code{jumpto!} and lab-frame connectors. The segments of each sample's connector then begin and end at different points, and the shared sequence must stop at all of them, so its step count grows with the number of samples (Table~\ref{tab:cost}). For 100 samples of a 2-K temperature spread, the shared sequence takes 1463 steps, where one sample alone takes 263.

Solves at different wavelengths are independent and run in parallel as tasks on Julia's threads. Table~\ref{tab:cost} gives the time of 20 wavelengths against the number of threads: on twenty threads the 914-m route is solved 6 times faster than on one, and a fiber with 100 temperature samples 11 times faster. Beyond ten threads the gain is small only because the desktop's other ten cores, Cortex-A725, are slower.

During initial development stages, the 914-m route took up to 250\,000 steps. Integrating in the material frame cut this to about 3000, the fourth-order integrator to about 400, and Floquet propagation on helices to 249. We also took care to significantly reduce memory allocation at each step. These changes made the solve of this route about a thousand times faster, from 2.3~s to about 2~ms on one machine, and cut the first solve of a session (which is necessarily longer due to compilation) from 13~s to 0.3~s.
We do not yet explicitly exploit SIMD parallelism across MonteCarloMeasurements.jl particles.

\begin{table}[t]
\caption{Cost of solving for $J$ with a budget of $0.25^\circ$; the machine is described in the main text. Step counts include both accepted and rejected steps. The time and the memory allocated include building the fiber from its model; the memory allocated is the total over the call, not the peak in use. For the uncertain fiber, each realization has the temperature of every segment shifted by a value sampled from a normal distribution of width 2~K. The computations in the upper part of the table are done at 1550~nm, on one core. The computations in the lower part of the table are done at 20 wavelengths between 1500 and 1600~nm, one task per wavelength, against the number of threads; the ``Route'' column uses the 914-m route (5063 steps and 0.84~MB allocated in all), while the ``100 samples'' column uses 17~m of the same kinds of segment as the longer route (25\,299 steps and 1.95~GB allocated). The steps and the memory allocated do not depend on the number of threads.}
\label{tab:cost}
\begin{ruledtabular}
\begin{tabular}{lrrr}
Fiber & Steps & Time & Allocated \\
\hline
914-m route & 249 & 1.0~ms & 0.15~MB \\
\quad with $\partial_\omega J$ and DGD & 972 & 4.4~ms & 0.16~MB \\
914-m route, uncertain $T$: & & & \\
\quad 1 sample & 263 & 2.2~ms & 1.2~MB \\
\quad 10 samples & 383 & 10.7~ms & 6.5~MB \\
\quad 100 samples & 1463 & 375~ms & 140~MB \\
10.2-km route & 987 & 2.7~ms & 0.41~MB \\
\hline
Threads & Route & 100 samples & \\
\hline
1 & 10.9~ms & 6.26~s & \\
2 & 7.7~ms & 3.19~s & \\
4 & 4.7~ms & 1.67~s & \\
10 & 2.6~ms & 0.72~s & \\
20 & 1.8~ms & 0.56~s & \\
\end{tabular}
\end{ruledtabular}
\end{table}

\section{Demonstrations}
\label{sec:demos}

We demonstrate some of \bifjl{}'s capabilities in this section. Some of these demonstrations serve to validate the library by successful comparison to prior work; others show that we can learn something new from \bifjl{}. Each demonstration below highlights a capability of \bifjl{}, including calculations involving continuous spin profiles (which are contrasted with discrete-rotator models) and calculations that are enabled by \bifjl{}'s connection to physical parameters. 

\subsection{Basic optical properties of a standard fiber}
\label{sec:demos:smf28}

We first demonstrate the calculation of a fiber's optical properties. \bifjl{} includes an \code{SMF28()} preset where we have tuned the germania doping of a silica core to most closely match refractive index values as given by a Corning SMF-28e+ datasheet~\cite{bibkey:corning2024a}. As a result, our preset \code{SMF28()} has an 8.2-$\mu$m-diameter core of silica doped with 3.6~mol\% germania, inside a 125~$\mu$m-diameter pure-silica cladding. We analyze at 23${}^\circ$C, the reference temperature of the datasheet. 

\begin{figure}[t]
\centering
\includegraphics[width=\columnwidth]{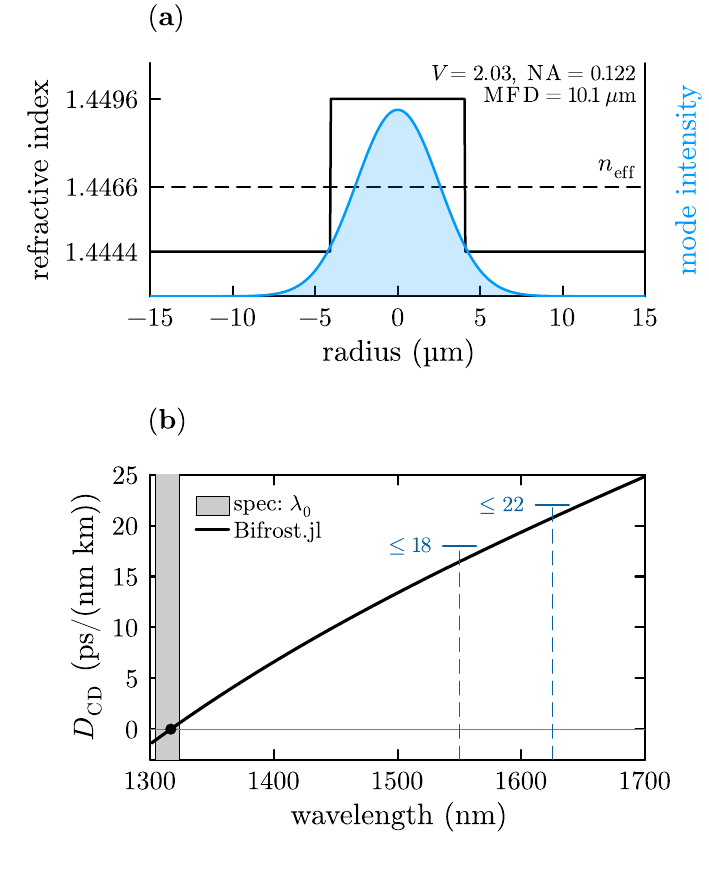}
\caption{The \code{SMF28()} optical properties at 23${}^\circ$C. (a) The solid black line shows the refractive index profile, with the step-up due to the doping of the core; the dashed horizontal line is the fundamental mode's effective index. The blue Gaussian, with the computed effective area, shows the mode's intensity on the same position axis. (b) Chromatic dispersion $D_\mathrm{CD}$ of the fiber. The solid line shows \bifjl{}'s computed curve. The gray band is the specified zero-dispersion band for SMF-28 fiber~\cite{bibkey:corning2024a}. The blue bars show the datasheet's specified upper limits of the dispersion at 1550 and 1625~nm. \code{SMF28()} is within all specifications, as Table~\ref{tab:smf28} also shows.\srcdemo{smf28.jl}}
\label{fig:smf28}
\end{figure}

The function \code{cross\_section\_report} returns, in one record at a given wavelength and temperature, the effective and group indices of the LP$_{01}$ mode, the normalized frequency $V$, the numerical aperture, the cutoff wavelength, the dispersion, and the effective mode area\docapi{CrossSectionReport}. Figure~\ref{fig:smf28}(a) draws \bifjl{}'s report for \code{SMF28()} at 1550~nm; the solid black line shows the refractive index step between the core and cladding, the dashed line indicates the fundamental mode's effective index, and the blue curve indicates the mode's intensity within the waveguide. Figure~\ref{fig:smf28}(b) shows the fiber's dispersion parameter $D_\mathrm{CD}$ as a function of wavelength, comparing favorably to various specifications.

Table~\ref{tab:smf28} compares these calculated properties with the datasheet and with the values listed in Ref.~\cite{bibkey:deroh2018a} for a fiber with this level of doping. Ref.~\cite{bibkey:deroh2018a}'s values are calculated rather than measured. Across the two comparisons, with three exceptions discussed below, every quantity calculated by \bifjl{} either falls within range (when the specification is a range) or agrees with the specified value to within 0.05\%. In the Corning comparison, the two mismatches are the cutoff wavelength and the numerical aperture; as described in the table footnotes, these differ because Corning defines them differently than \bifjl{} does. Against Ref.~\cite{bibkey:deroh2018a}, the only mismatch is the effective area, which disagrees by 1.4\%. \bifjl{} estimates the effective area from a closed-form fit for the mode's Petermann spot size~\cite{bibkey:hussey1985a} rather than by numerically integrating the mode field; for $1.2 \le V \le 2.4$, this fit is within 5\% of the exact effective area\docapi{aeff}. 

Thus, \bifjl{} is able to calculate optical properties given a cross section, and its calculated values are able to match the specifications of a common telecommunications fiber.

\begin{table}[t]
\caption{Optical properties of the \code{SMF28()} cross section at 23${}^\circ$C, against the Corning SMF-28e+ datasheet (PI1463)~\cite{bibkey:corning2024a} and the values of Ref.~\cite{bibkey:deroh2018a} at 1550~nm. The abbreviated quantities are the mode-field diameter (MFD), the zero-dispersion slope $S_0$ and wavelength $\lambda_0$, the group velocity dispersion parameter $D_\mathrm{CD}$, the effective group index $n_{g,\mathrm{eff}}$, the core index $n_\mathrm{co}$, and the effective (phase) index $n_\mathrm{eff}$. The cutoff wavelength and numerical aperture are measured differently in \bifjl{} than in the Corning spec sheet; see footnotes.\srcdemo{smf28_table.jl}}
\label{tab:smf28}
\begin{ruledtabular}
\begin{tabular}{lcc}
Quantity & Reference & \bifjl{} \\
\hline
\multicolumn{3}{l}{\emph{Corning SMF-28e+ Datasheet}} \\
\hline
MFD, 1310~nm ($\mu$m) & $9.2\pm0.4$ & 8.87 \\
MFD, 1550~nm ($\mu$m) & $10.4\pm0.5$ & 10.05 \\
$\lambda_0$ (nm) & 1304--1324 & 1317 \\
$S_0$ (ps/(nm$^2$\,km)) & $\le 0.092$ & 0.086 \\
$D_\mathrm{CD}$, 1550~nm (ps/(nm\,km)) & $\le 18$ & 16.5 \\
$D_\mathrm{CD}$, 1625~nm (ps/(nm\,km)) & $\le 22$ & 20.8 \\
$n_{g,\mathrm{eff}}$, 1310~nm & 1.4674 & 1.4675 \\
$n_{g,\mathrm{eff}}$, 1550~nm & 1.4679 & 1.4682 \\
Cutoff wavelength (nm)\footnote{In \bifjl{}, the cutoff wavelength is calculated from the optical properties of a straight fiber\docapi{cutoff_wavelength}. The spec sheet reference does a measured test against cabled fiber, which includes bends that strip away higher-order modes, lowering the \emph{de facto} cutoff.} & $\le 1260$ & 1306 \\
Numerical aperture\footnote{The \bifjl{} column is the NA calculated from the indices as $\sqrt{n_\mathrm{co}^2 - n_\mathrm{cl}^2}$\docapi{_numerical_aperture}. The NA measured by Corning is the far-field angle at which the power has dropped to 1\% of its peak; this can be estimated from \bifjl{}'s numbers as $1.52 \times (2 \lambda/\pi \, \mathrm{MFD}) = 0.14$, matching the measured value.} & 0.14 & 0.122 \\
\hline
\multicolumn{3}{l}{\emph{Ref.~\cite{bibkey:deroh2018a}, 1550~nm}} \\
\hline
$n_\mathrm{co}$ & 1.449 & 1.4496 \\
$n_\mathrm{eff}$ & 1.446 & 1.4466 \\
Effective area ($\mu$m$^2$) & 78.3 & 79.4 \\
\end{tabular}
\end{ruledtabular}

\end{table}

\subsection{Fiber paddles as a broadband polarization compensator}
\label{sec:demos:paddles}

\begin{figure*}[t]
\centering
\includegraphics[width=0.95\textwidth]{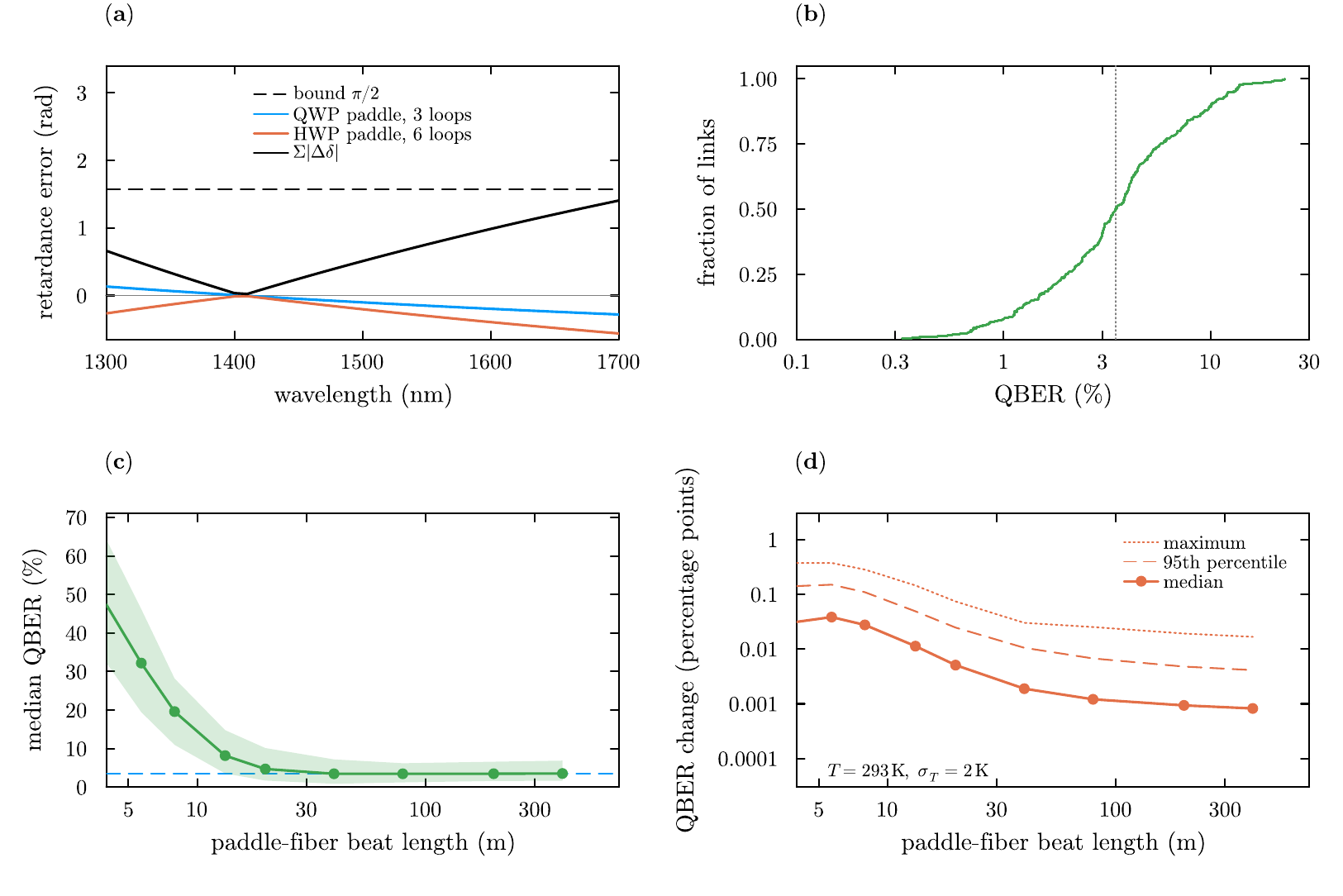}
\caption{Analysis of a set of four fiber paddles as a Q-Q-Q-H compensator of Ref.~\cite{bibkey:shi2026b}. (a)~Retardance errors of the 3-loop (blue) and 6-loop (orange) paddles vs.\ wavelength, and the summed error $\Sigma|\Delta\delta|$ of the stack (black); over the entire range shown, the total retardance error stays below $\pi/2$ (gray dashed line). (b)~Cumulative distribution of the excess QBER after compensating 300 random links at 1550~nm, for unspun circular-core fiber. The vertical dotted line shows the median QBER of 3.5\%. (c)~Median excess QBER vs.\ paddle-fiber beat length. The solid line shows the median  QBER while the shaded area is the 20\%--80\% range over 300 samples per point. (d)~The effect on the QBER when the compensating device's temperature is uncertain. The vertical axis is a statistic (either median, 95th percentile, or maximum) of the per-sample differences between the QBER when the temperature has drifted and when it is known. Here the temperature was sampled randomly from a Gaussian $\mathcal{N}(293\,\mathrm{ K}, \sigma_T = 2\,\mathrm{K})$.\srcdemo{paddles.jl}}
\label{fig:paddles}
\end{figure*}

Ref.~\cite{bibkey:shi2026b} describes the broadband polarization compensation of an optical fiber link, across the range 515--700~nm. Their compensating device consists of four (rather than three) quartz wave plates which are specified as quarter- or half-wave plates at a particular wavelength; away from that wavelength, they have a different retardance. The authors show that, as long as the four retardance errors sum to less than $\pi/2$, the fourth plate allows the full stack to reach all possible polarization rotations, allowing broadband compensation. Under these conditions, Ref.~\cite{bibkey:shi2026b} presents an algorithm that solves for the plate angles for a given wavelength. 

In telecom, an analogous compensator might be constructed via motorized fiber paddles. However, fiber paddles have additional birefringences, such as the twist in between paddles; \bifjl{} allows us to examine whether na\"ive application of the algorithm of Ref.~\cite{bibkey:shi2026b} compensates well when used with fiber paddles.

For this section, we model a set of four paddles with diameter 56~mm, holding 3, 3, 3, and 6 loops of SMF-28-like fiber, at 293.15~K. This paddle geometry produces exact quarter- and half-wave plates near 1406~nm (for 3 and 6 loops, respectively), but the birefringence depends strongly on wavelength [see Eq.~\eqref{eq:bend}]. Away from 1406~nm, the retardances do not match a quarter- or half-wave plate but are calculable by \bifjl{}. We confirm that from 1300 to 1700~nm, the summed retardance errors remain below $\pi/2$ in magnitude, as is shown in Fig.~\ref{fig:paddles}(a). Translated into \bifjl{} objects, the paddles are created with \code{bend!} and are connected by \code{straight!} segments of 4~cm each and clamped 5~cm beyond each end paddle. Turning a paddle to angle $a_k$ turns its loop plane and also twists the fiber between it and its neighbors by the difference of their angles; it turns out that this twist plays an important role in compensating the fiber paddles.

To test the algorithm of Ref.~\cite{bibkey:shi2026b}, we draw 300 pairs of random rotations $M_\alpha$ and $M_\beta$ for the link segments on either side of the compensator. Then we use the algorithm of Ref.~\cite{bibkey:shi2026b} to solve their wave-plate model with the paddles' true retardances. Then we set the \bifjl{} paddles to the resulting angles and compute the excess quantum bit error rate (QBER) of the compensated link, averaged over linear input states. For a particular linear input state of azimuthal angle $\theta$, the QBER is calculated as~\cite{bibkey:shi2026b}
\begin{equation}
    \mathrm{QBER}(\theta) = \frac{1}{2} [ 1 - \vec{S}(\theta) \cdot \vec{S}'(\theta) ].
\end{equation}

We first attempted compensation of unspun circular-core fiber, which has no birefringence beyond that of the bends and twists in the paddle geometry. Using the algorithm of Ref.~\cite{bibkey:shi2026b}, the resulting distribution of QBERs across samples is shown in Fig.~\ref{fig:paddles}(b). The median QBER was 3.5\%, with 23 of 300 links having a QBER of 1\% or lower. This can be compared with Ref.~\cite{bibkey:shi2026b}'s results, where the observed median post-compensation QBER was 0.115\%. The cause of the large calculated excess QBER is the twist in the fiber between the paddles: each twisted length of fiber rotates the polarization about the circular axis by $|g| = 0.157$ times its twist [Eq.~\eqref{eq:twist}], representing an additional orientation-dependent birefringence.

In addition to this twist birefringence, which is unavoidable in a fiber paddle setup, the fiber itself may also have some intrinsic birefringence. Fig.~\ref{fig:paddles}(c) shows the effect of changing the ellipticity of the core, which changes the magnitude of the intrinsic birefringence and thus the paddle fiber's beat length. The median QBER is shown with a solid line; the shading indicates the 20\%--80\% range. For large beat lengths, corresponding to small birefringences, the intrinsic birefringence is irrelevant and the median QBER matches that of the circular-core case. But when the intrinsic birefringence is large, it contributes, possibly significantly, to the failing of the compensation algorithm, resulting in large excess QBER. The 4.0-m and 8.0-m beat length points correspond to ellipticity axis ratios of 1.01 and 1.005, respectively.

We further examined the effect of an uncertain temperature on the QBER. If the compensating device's temperature drifts from the temperature at which its retardances were measured, this would represent an additional error in the system. To test this, we repeat the experiment of Fig.~\ref{fig:paddles}(c), this time assuming that the paddle retardances were measured at $T_0 = 293.15$~K, and then measure the QBER after fiber paddles at a temperature drawn randomly from a Gaussian $\mathcal{N}(T_0, \sigma_T = 2\,\mathrm{K})$, a realistic variation inside a weakly temperature-controlled room. The median QBER is essentially unchanged by this action, because the temperature difference can either help or hurt the already imperfect compensation, so we examine the difference in QBER between the temperature-drifted device and the device whose temperature is known, for each sample individually. Fig.~\ref{fig:paddles}(d) shows these differences. The vertical axis is percentage points of QBER; for instance, if one sample has a known-temperature QBER of 5.720\% and the temperature-drifted QBER is 5.740\%, this is a difference of 0.02 percentage points. When the birefringence is large, the algorithm's ability to compensate varies more; but Fig.~\ref{fig:paddles}(d) also makes clear that the temperature drift is a small effect relative to the twist and the intrinsic birefringence. One of the advantages of \bifjl{} is that it can help determine and rank the magnitudes of errors induced by different physical mechanisms.

In short, the algorithm of Ref.~\cite{bibkey:shi2026b} on its own is insufficient for fiber paddles, because the fiber paddle system has birefringences that do not exist in a stack of free-space wave plates. \bifjl{} is able to connect sources of error in compensation to their physical origins. Using \bifjl{}, it may be possible to design a version of the algorithm that works for fiber paddles and explore that algorithm's working with different fiber properties and as a function of environmental variables like temperature.

\subsection{PMD on a straight, spun fiber}
\label{sec:demos:spin-basic}
\label{sec:demos:spin}

\begin{figure*}[t]
\centering
\includegraphics[width=0.95\textwidth]{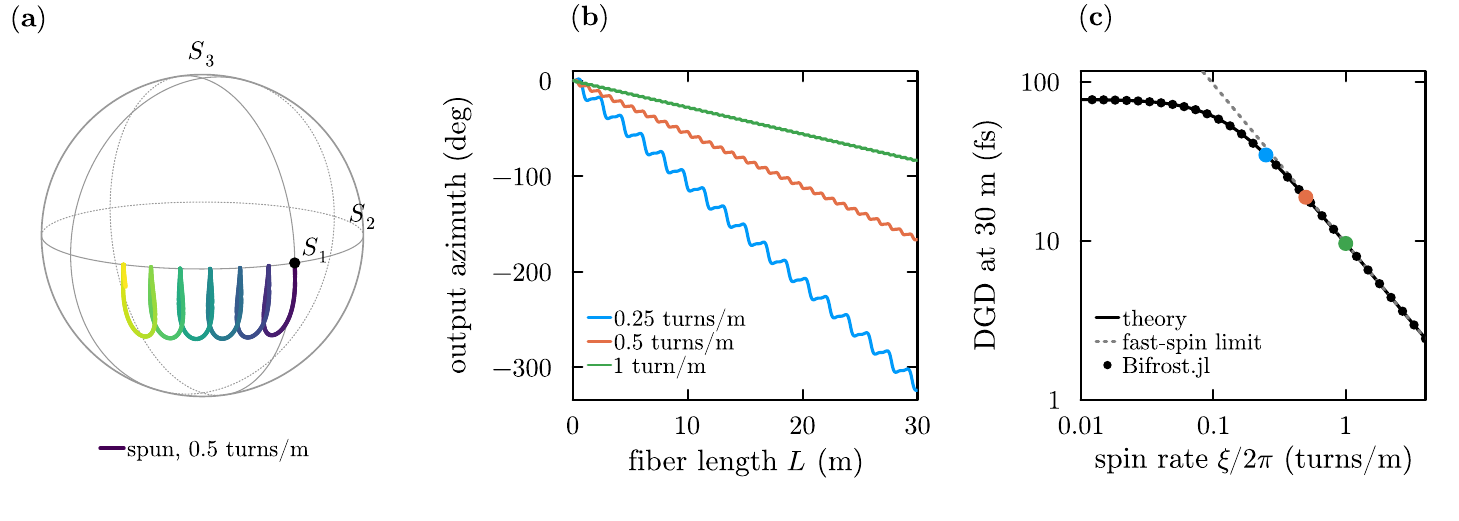}
\caption{Properties of a straight fiber with constant spin ($L_B=4.00$~m). (a)~Output polarization on the Poincar\'e sphere for a fiber spun at 0.5~turns/m with input horizontal light ($S_1$, black dot); the solid line is the output colored from dark to light for length 0 to 6~m. (b)~Output azimuth vs.\ length for horizontal input at $\xi/2\pi=0.25$, 0.5, and 1~turn/m; the 0.5-turns/m curve is the same fiber as the solid curve in (a). The line is made by sampling \bifjl{}'s calculation every 2~cm; it matches the theoretical result (the exact $J(L)=R(\xi L)\exp(\tilde KL)$ from Appendix~\ref{app:spin}). The dominant linear behavior is the mean rotation $-(\Omega-2\xi)L/2$ of Eq.~\eqref{eq:residualcirc}. (c)~DGD at 30~m vs.\ spin rate, comparing \bifjl{} (markers), theory [Eq.~\eqref{eq:dgdexact}] (solid), and the fast-spin limit $(\Dbeta/2\xi)(\partial_\omega\Dbeta)L$ (dotted). The colored markers are the rates of panel (b).\srcdemo{spin-constant.jl}}
\label{fig:spin}
\end{figure*}

Next, we demonstrate \bifjl{}'s ability to simulate spun fibers. We begin with the simplest case: a straight, spun fiber of length $L$ and constant spin rate $\xi$ in rad/m, such that the spin phase is $\phi_\mathrm{spin}(s) = \xi s$. (We investigate sinusoidal spin profiles in later sections.) Let the fiber also have intrinsic birefringence $\Delta\beta = \Delta \beta_\mathrm{int}$. The DGD of such a fiber can be found exactly (see Refs.~\cite{bibkey:barlow1981a,bibkey:laming1989a} and Appendix~\ref{app:spin}):
\begin{align}
    \tau &= (\partial_\omega \Delta \beta) L_\mathrm{eff}, \nonumber \\
    L_\mathrm{eff} &= \sqrt{\left( \frac{\Dbeta}{\Omega} \right)^2 L^2 + 4\sin^2 \left( \frac{\Omega L}{2} \right) \left( \frac{2\xi}{\Omega^2} \right)^2}.
    \label{eq:dgdexact}
\end{align}
where $\Omega = \sqrt{\Dbeta^2 + 4\xi^2}$. The effective length has a useful interpretation: the spun fiber's DGD is reduced by $L_\mathrm{eff}/L$ relative to an unspun fiber of the same length. In the long-length limit and the fast-spin limit $\xi \gg \Dbeta$, the second term drops away, so Eq.~\eqref{eq:dgdexact} implies that the DGD is suppressed by $\Dbeta/\Omega \approx \Dbeta/2\xi$ over the unspun value $(\partial_\omega \Delta \beta) L$. In this fast-spin limit, the fiber's generator can be approximated by a circular retarder $\Ccirc(\Delta\beta_c^\mathrm{eff})$ with retardance (see Appendix~\ref{app:spin}) 
\begin{equation}
    \Delta\beta_c^\mathrm{eff} = \Omega - 2\xi \approx \Delta\beta^2/4\xi.
    \label{eq:residualcirc}
\end{equation}

We test these predictions on a straight, untwisted, untensioned SMF-28-like fiber (generated with the \texttt{SMF28()} preset in \bifjl{}) with spin $\xi$ and a slightly elliptical core (axis ratio 1.01) at 1550~nm. For this fiber, \bifjl{} gives $\Dbeta = 1.569$~rad/m, corresponding to a beat length of $L_B = 4.00$~m, and $\partial_\omega \Dbeta = 2.58$~fs/m. Figure~\ref{fig:spin} shows a few results of analyzing this fiber with \bifjl{}. The solid line of panel (a) traces the output polarization state, given horizontal input light, as the fiber's length is increased, for a fiber with $\xi = 0.5$~turns/m; dark to light indicates the direction of increasing fiber length. The state of polarization (SOP) turns slowly about the $S_3$ axis, opposite to the spin, as Eq.~\eqref{eq:residualcirc} predicts, while its ellipticity oscillates with period $2\pi/\Omega$. The latter behavior comes from the fact that the eigenmodes have a slight tilt of angle $\alpha = \arctan(\Dbeta/2\xi)$; this is also the source of the second term in $L_\mathrm{eff}$. Panel (b) shows the azimuthal angle of the output SOP, for three different spin rates including the one shown in (a). All three follow the theoretical result (the exact $J(L)$ of Appendix~\ref{app:spin}), exhibiting both the residual circular birefringence term (the dominant linear behavior) as well as the ripple corresponding to the tilting eigenmodes, which is a more prominent effect at lower spin rates. The predicted suppression of DGD with spin rate is shown in panel (c) to adhere to Eq.~\eqref{eq:dgdexact} at all spin rates and to the residual $(\Dbeta/2\xi) \partial_\omega \Dbeta L$ at large spin rates. Thus \bifjl{} is able to match theoretical results for a straight spun fiber, in particular exhibiting the DGD reduction expected of spun fiber.

A fiber's Jones matrix and DGD rarely have closed forms when the spin profile is not constant. A non-constant spin rate profile of particular interest is the sinusoidal profile, used to reduce residual strain buildup during manufacture. \bifjl{} allows for sinusoidal spin rates to be specified by the user\docsec[Spin-the-fiber]{_SinusoidalSpinRate}. Let a straight fiber have spin profile $\xi(s) = A\sin ps$, giving a spin modulation period $\Lambda = 2\pi/p$. When the modulation is fast compared to the intrinsic birefringence ($p \gg \Dbeta$), then to leading order in $\Dbeta/p$, it is expected (see Refs.~\cite{bibkey:galtarossa2008a,bibkey:sadik2019a,bibkey:pizzinat2003a} and Appendix~\ref{app:spin}) that the DGD grows with length at the reduced rate $\rho\approx|J_0(2A/p)|$ relative to an unspun fiber of the same length, where $J_0$ is the Bessel function of order zero. In particular, this suggests that sinusoidal spin suppresses PMD most when the ratio $2A/p$ sits at a zero of $J_0$: 2.405, 5.520, and so on.

\begin{figure}[t]
\centering
\includegraphics[width=\columnwidth]{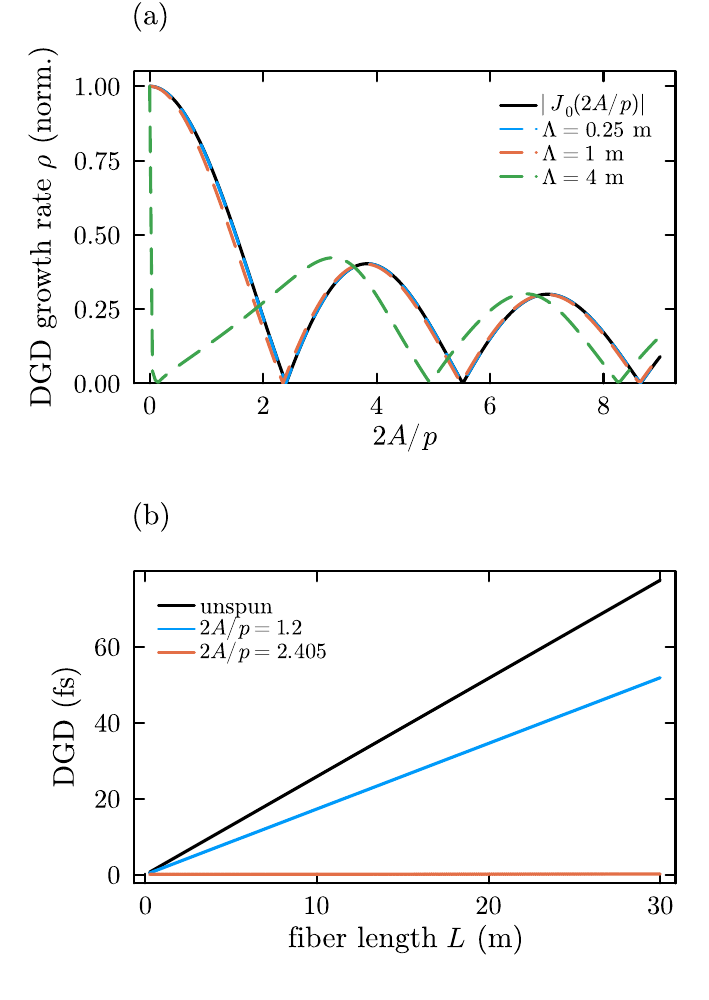}
\caption{The effect of sinusoidal spin $\xi(s)=A\sin ps$ on a fiber. (a)~DGD growth rate $\rho$, normalized to that of the unspun fiber, as a function of $2A/p$, for modulation periods $\Lambda=0.25$, 1, and 4~m (dashed). The period-average estimate $|J_0(2A/p)|$ of Eq.~\eqref{eq:sinavg} is shown as the solid black line; this period-averaging works well for fast modulation, where $J$ is nearly constant over a spin period, and less well for slow modulation. (b)~DGD vs.\ length for unspun fiber (black) compared to spun fiber ($\Lambda=0.25$~m) with $2A/p=1.2$ (blue) and $2A/p=2.405$ (orange), the first zero of $J_0$.\srcdemo{spin-sinusoidal.jl}}
\label{fig:spin-sin}
\end{figure}

Figure~\ref{fig:spin-sin}(a) compares this theoretical estimate with \bifjl{}, which directly integrates the sinusoidal profile. The vertical axis $\rho$ is the rate at which the DGD grows with length, for lengths much longer than the spin period, relative to the unspun fiber. For fast spin choices $\Lambda = 0.25$~m (corresponding to $p/\Dbeta = 16$) and $\Lambda = 1$~m ($p/\Dbeta = 4$), the computed $\rho$ stays within a few percent of the theoretical estimate $|J_0(2A/p)|$ for a wide range of spin profile parameters $2A/p$. For $\Lambda = 4$~m ($p/\Dbeta = 1$), the spin is no longer fast relative to the birefringence, so the period average no longer describes the fiber, and the minima move.

At the first zero of $J_0$, the leading-order DGD growth vanishes, leaving $\rho = 1.76 \times 10^{-3}$ for $\Lambda = 0.25$~m and $2.77 \times 10^{-2}$ for $\Lambda = 1$~m. The ratio is about 16, consistent with the expected residual $(\Dbeta/p)^2$ scaling ($\Dbeta$ is held fixed between the two). Panel (b) shows what $\rho$ looks like in terms of the observable DGD as a function of fiber length: with $\Lambda=0.25$~m and the value of $2A/p$ chosen at the first zero, a peak spin rate of 4.8~turns/m, the DGD at 30~m is 0.137~fs, against 77.5~fs unspun and 2.42~fs for constant spin at 4~turns/m.

These demonstrations confirm that \bifjl{} can reproduce theoretical results~\cite{bibkey:barlow1981a,bibkey:laming1989a,bibkey:pizzinat2003a,bibkey:galtarossa2008a,bibkey:sadik2019a} for spun fibers.

\subsection{Continuous spinning vs.\ discrete-rotator models}
\label{sec:demos:spin-microbending}

The previous theoretical work all predicts that a spun fiber's DGD scales linearly with its length. In the 1970s and 1980s, early measurements on short fibers ($\approx 1$--$10$~m)~\cite{bibkey:rashleigh1978a} also suggested linear scaling with $L$, and based on this, PMD was predicted to limit data rates to $\sim 10$~Gb/s$\cdot$km, a strict limit. Subsequent direct measurements on long ($\approx 1$~km) fiber links \cite{bibkey:mochizuki1981a} showed that PMD actually scales as the square root of the length. This increased the estimated limit due to PMD to tens of Tb/s$\cdot$km. Accompanying theoretical work~\cite[e.g.][]{bibkey:poole1986a,bibkey:foschini1991a,bibkey:gisin1991a} required stochasticity to reproduce this $\sqrt{L}$ scaling. This was the original motivation for early discrete-rotator models, in which arbitrary polarization rotations were placed throughout the fiber to simulate random mode coupling. Though such models can reproduce the $\sqrt{L}$ scaling, they have no relation to any physical spin rate; furthermore, they produce a $\sqrt{L}$ scaling even for relatively short fibers if the rotators are spaced closely enough. 

One physical source of randomness in deployed fibers is microbending~\cite{bibkey:gloge1975a,bibkey:gardner1975a,bibkey:marcuse1984a,bibkey:arya1995a,bibkey:jin2016a}. Microbending refers to bending that occurs on millimeter or sub-millimeter lengths of the fiber; this can occur because of manufacturing imperfections, such as uneven coating or air bubbles that get trapped during manufacture and push on the core as it cools, or cabling and routing errors, like over-tightened zip ties or inconsistent tension while bundling fibers into cables. The attenuation due to microbending has been well studied~\cite{bibkey:gardner1975a,bibkey:arya1995a,bibkey:jin2016a}, but there is virtually no literature on PMD due to microbending; few prior PMD models have been sufficiently connected to physical parameters to be able to model this. 

To simulate microbending in \bifjl{}, we choose \code{SMF28()} fiber with a core axis ratio of 1.0045 and a spin of 1~turn/m. We work at 1550~nm and $T = 297.15$~K. For this fiber, \bifjl{} gives $\Dbeta = 0.709$~rad/m ($L_B = 8.9$~m). When laid straight and without microbending, from Eq.~\eqref{eq:dgdexact}, this fiber's DGD grows as $bL$, with $b = (\Dbeta/\Omega) \,\partial_\omega \Dbeta = 0.0656$~fs/m. We then impose sinusoidal ripples on the fiber path. The wavenumber $k$ of each ripple is randomly drawn from a Gaussian of mean $2\pi/(1~\mathrm{mm})$ and standard deviation 10\%; the amplitude $A$ is chosen randomly from a Gaussian of mean 0.24~$\mu$m and standard deviation 30\%. The curvature $\kappa = Ak^2\sin ks$ then has mean square $\langle\kappa^2\rangle = 49.9$~m$^{-2}$, the curvature of a 14-cm bend radius, at which Eq.~\eqref{eq:bend} gives a bend birefringence $\Dbeta_\mathrm{b} = 0.105$~rad/m with $\partial_\omega\Dbeta_\mathrm{b} = 0.090$~fs/m. We chose the microbending amplitude and the core axis ratio of the fiber so that the PMD of long fibers, 0.072~ps/$\sqrt{\mathrm{km}}$, lies within the SMF-28e+ specification of $\leq 0.1$~ps/$\sqrt{\mathrm{km}}$~\cite{bibkey:corning2024a}. The direction of the bend is chosen uniformly, but kept constant over spans of $300$ ripple periods.

\bifjl{} does not have a sinusoidal segment type. Though such sinusoids could be approximated by simple bends, resolving every 1-mm period of a 30-km fiber would take more than $10^8$ bends. Instead, we replace the ripple in each section by a constant curvature with the section's rms $\kappa$. This is a good approximation because the ripple period is far shorter than the length over which the polarization evolves, $2\pi/\Omega \approx 0.5$~m, so the polarization responds only to the rms $\kappa$. We also split each constant-curvature section into two \code{bend!} segments that bend in opposite directions but stay in the same plane, so each section ends with the same tangent direction it began with. This is allowable since the bend birefringence only depends on $\kappa^2$, so opposite bends in one plane give the same birefringence. We verified that this replacement changed the resulting calculated DGD by at most 0.4\% (with a median change of 0.05\%) across 64 random samples.

\begin{figure}[t]
\centering
\includegraphics[width=\columnwidth]{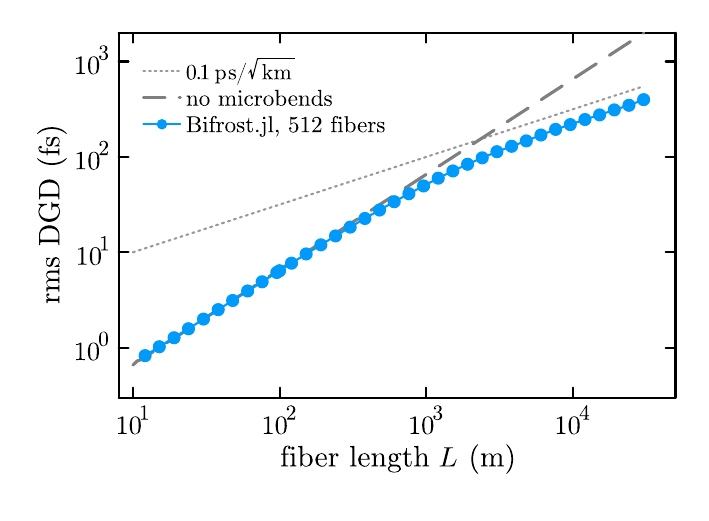}
\caption{The rms DGD of a spun fiber with random microbends (axis ratio 1.0045, 1~turn/m, 1550~nm) versus the fiber length. \bifjl{}'s calculation with 512 random fibers (blue dots) is compared to two limits of interest: the fiber's DGD growth without microbends (gray dashed), and the 0.1~ps/$\sqrt{\mathrm{km}}$ specification limit of SMF-28e+ fiber~\cite{bibkey:corning2024a}. The DGD grows as $L$ up to $\approx 600$~m and as $\sqrt{L}$ beyond.\srcdemo{spin-pmd.jl}}
\label{fig:spin-pmd}
\end{figure}

Figure~\ref{fig:spin-pmd} shows the resulting DGD calculated by \bifjl{}. We solve 512 fibers, each a different realization of the microbends, to a length of 30.3~km, and take the rms DGD over the fibers at each length. For short fibers $L \lesssim 200$~m, the slope indicates a linear increase of the DGD with $L$; for long fibers $L \gtrsim 1$~km, the DGD grows as $\sqrt{L}$. At 30.3~km, the rms DGD is $398\pm7$~fs, for a PMD coefficient of $0.0724\pm0.0012$~ps/$\sqrt{\mathrm{km}}$. This analysis shows that microbends alone could account for the Corning PMD specification. In practice, we expect a range of imperfections to contribute to a fiber's PMD. 

A discrete-rotator model would have one free parameter, the rotator spacing, which allows that model to specify a DGD only at a particular length, and has no connection to the true physical origins of the stochasticity. Additionally, such models grow as $\sqrt{L}$ for all fiber lengths for which at least a few rotators are included; there is no linear-scaling regime. Both linear and root-length scaling regimes have been observed; \bifjl{} obtains both regimes successfully.

\subsection{Interaction of spin with other physical parameters}
\label{sec:demos:spin-interactions}

\begin{figure}[t]
\centering
\includegraphics[width=\columnwidth]{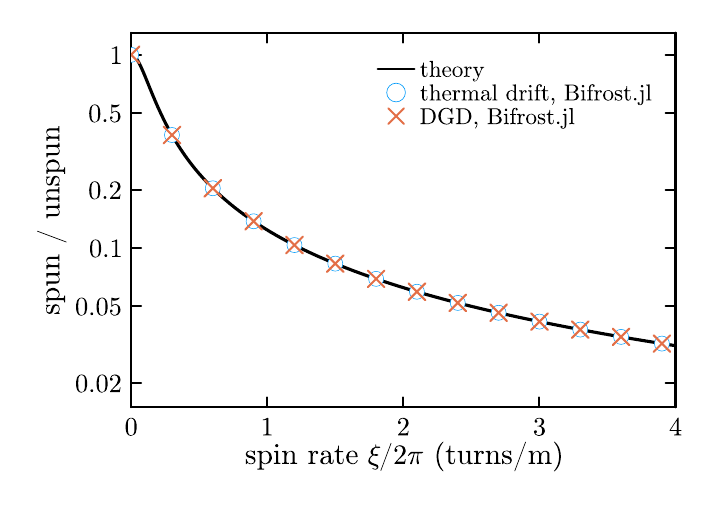}
\caption{Suppression of both DGD and thermal drift in a 30-m fiber with constant spin and $L_B = 4.00$~m. The vertical axis shows the ratio of either DGD or thermal drift between a spun and an unspun fiber of the same length. Thermal drift (circles) was measured as the Poincar\'e-sphere angle change per kelvin of the output, maximized over inputs; DGD is shown by crosses. The solid line is $L_\mathrm{eff}/L$ of Eq.~\eqref{eq:dgdexact}.\srcdemo{spin-thermal.jl}}
\label{fig:spin-thermal}
\end{figure}

\bifjl{} also allows for examination of how fiber spinning interacts with other physical parameters. Here we examine two such interactions, that of temperature drift and that of large-scale fiber bending.

The mathematical argument that tells us that DGD in spun fibers is suppressed by $L_\mathrm{eff}/L$ also works for temperature drift (see Appendix~\ref{app:spin}). Figure~\ref{fig:spin-thermal} tests this for a fiber of length $L = 30$~m. We heat the fiber by $\pm0.5$~K from $T = 297.15$~K, letting it lengthen by thermal expansion, and take the angle on the Poincar\'e sphere of $J(T + 0.5 \, \mathrm{K}) J(T - 0.5 \, \mathrm{K})^\dagger$, a scalar metric of the difference between the fiber polarization transformations at the two temperatures. This metric is calculated for both the spun and unspun fiber; their ratio is the vertical axis of Fig.~\ref{fig:spin-thermal}. The drifts, shown as the blue circles, agree with the prediction (solid line of Fig.~\ref{fig:spin-thermal}). The suppression of DGD due to spinning (red crosses) follows the same curve, in agreement with theory. These calculations are made possible by \bifjl{}'s handling of continuous spinning and physical parametrization of the fiber.

\begin{figure}[t]
\centering
\includegraphics[width=\columnwidth]{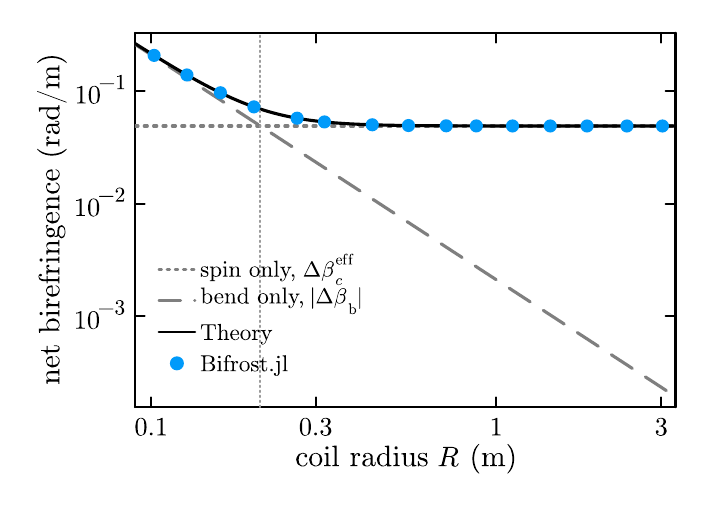}
\caption{The birefringence of a spun fiber in a coil vs.\ the coil radius. The spin rate is 2~turns/m and the coil is modeled as flat (to match the theory in Ref.~\cite{bibkey:przhiyalkovskiy2020a}). \bifjl{}'s computed values are the dots; they are compared to the theory of  Ref.~\cite{bibkey:przhiyalkovskiy2020a}'s Eqs.~(22)--(23) (solid). The birefringence has two contributions: the residual circular birefringence $\Dbeta_c^\mathrm{eff}$ left by spin (dotted), and the bend birefringence $|\Dbeta_\mathrm{b}|$ (dashed). The net birefringence is calculated as the angle through which the fiber rotates the state of polarization per unit length over whole spin periods. The vertical dotted line shows the radius at which the two contributions are equal.\srcdemo{spin-bend.jl}}
\label{fig:spin-bend}
\end{figure}

Spin cannot, however, suppress birefringence whose axis is set externally, such as that of a bend or a helix. Ref.~\cite{bibkey:przhiyalkovskiy2020a} analyzed a spun fiber wound in a coil of radius $R$, whose bending adds a linear birefringence $\Dbeta_\mathrm{b}$ on a fixed axis. As the coil tightens, the eigenmodes of the spun fiber change from nearly circular, set by the spin, to nearly linear, set by the bending. Over whole spin periods, the fiber acts as a retarder whose net birefringence adds the residual circular birefringence $\Dbeta_c^\mathrm{eff}$ of Eq.~\eqref{eq:residualcirc} and the bend birefringence in quadrature, $\sqrt{(\Dbeta_c^\mathrm{eff})^2 + [\Dbeta_\mathrm{b}/(1+a^2)]^2}$, where the factor $1/(1+a^2)$, with $a \approx \Dbeta/4\xi$, accounts for the ellipticity of the spun fiber's polarization modes [Eqs.~(22)--(23) of Ref.~\cite{bibkey:przhiyalkovskiy2020a}]. Figure~\ref{fig:spin-bend} compares this with \bifjl{} for an untwisted, untensioned SMF-28-like fiber with a slightly elliptical core (axis ratio 1.01) at 1550~nm, spun at 2~turns/m and wound into flat coils of radius 0.1 to 3~m. The two contributions are equal at $R = 0.208$~m, where the bend's beat length is 128~m. In larger coils, the spin sets the net birefringence, $\Dbeta_c^\mathrm{eff} = 0.049$~rad/m; in smaller ones, the bend sets the birefringence, and the spin no longer suppresses it. Note that Ref.~\cite{bibkey:przhiyalkovskiy2020a} treats fibers with millimeter beat lengths, but their result depends only on the ratios of the two beat lengths to the spin period, so the fiber here reaches the same regime within \bifjl{}'s operating envelope.

\subsection{Geometric phase}
\label{sec:demos:berry}

Next we demonstrate a consequence of our use of the parallel-transported Bishop frame for computing geometry: \bifjl{} tracks geometric (Rytov--Berry) rotation of polarization~\cite{bibkey:tomita1986a,bibkey:berry1987a} for free. When a fiber's tangent $\That$ traces a closed loop on the unit sphere, the frame of Eq.~\eqref{eq:bishop} returns rotated about $\That$ by the solid angle $\Omega$ the loop encloses. Since the electric field follows this parallel-transport law (Rytov's law, Eq.~\eqref{eq:rytov}), linearly polarized light is also rotated by $\Omega$ in the lab.

\begin{figure}[H]
\centering
\includegraphics[width=0.9\columnwidth]{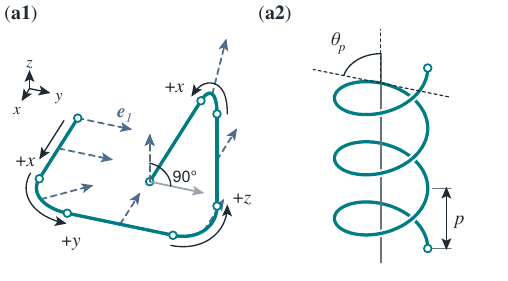}\\
\includegraphics[width=0.9\columnwidth]{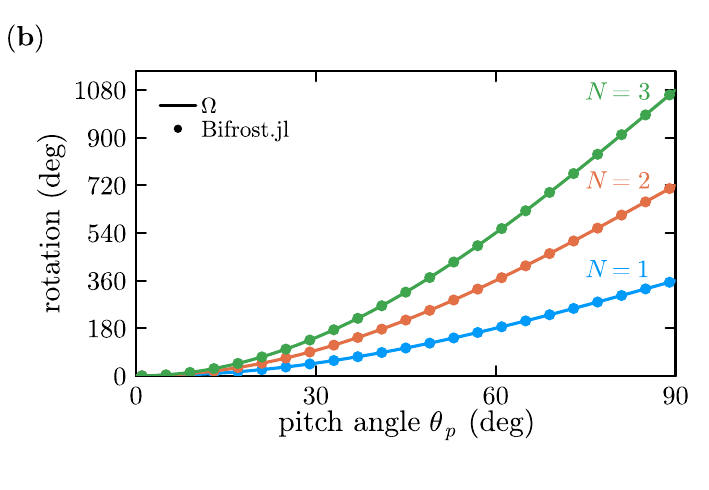}\\
\includegraphics[width=0.9\columnwidth]{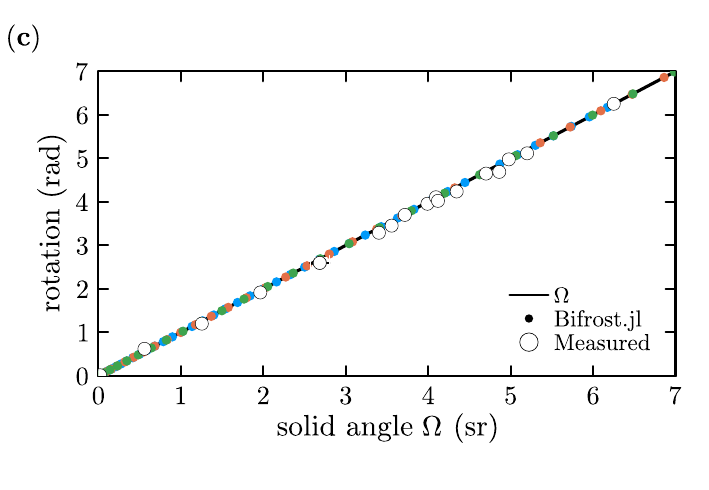}
\caption{Geometric rotation of polarization. (a1) A path that begins along $+x$ and bends $90^\circ$ to $+y$, then to $+z$, and back to $+x$ (shown by the thin arrows). The Bishop frame vector $\eone$ (dashed) leaves rotated by $90^\circ$ from its entry direction (gray) due solely to the geometry of the path. (a2) Illustration of the pitch $p$ and pitch angle $\theta_p$ of a helix. (b)~Rotation of linear polarization after a uniform helix of $N$ turns with 1.8~m of fiber per turn, against pitch angle $\theta_p$. The figure compares the theoretical solid angle $\Omega=2\pi N(1-\cos\theta_p)$ (solid lines) to \bifjl{}'s calculated rotation at 1550~nm (dots). (c)~The rotations of (b) against $\Omega$, with all colors as in (b), together with all of Ref.~\cite{bibkey:tomita1986a}'s measurements, which include a variety of paths that enclose a nonzero solid angle. The uncertainties of Ref.~\cite{bibkey:tomita1986a}'s measurements are about the size of the marker.\srcdemo{berry.jl}}
\label{fig:berry}
\end{figure}

The rotation can be seen by drawing the frame on a fiber path, as we do in Fig.~\ref{fig:berry}(a1). The fiber shown there starts along $+x$, then bends to $+y$, to $+z$, and back to $+x$. Thus its tangent visits three corners of the unit sphere and encloses one octant, $\Omega=\pi/2$. The frame vector $\eone$ starts along $+y$, turns with the fiber in the first bend to $-x$, keeps that direction through the second, and turns in the third to $+z$, so it ends rotated by $90^\circ$ about the fiber axis, despite the fiber having no twist or spin.

This geometric polarization rotation has been measured. Ref.~\cite{bibkey:tomita1986a} measured the rotation in single-mode fiber wound on single-turn helices of fixed total length (1.8~m) where the pitch angle was varied. A uniform helix of $N$ turns whose tangent makes the pitch angle $\theta_p$ with the helix axis [Fig.~\ref{fig:berry}(a2)] has a tangent that traces a circle, enclosing solid angle $\Omega = 2\pi N (1 - \cos\theta_p)$\docsec[2.-Free-propagation-parallel-transports-the-field]{_parallel_transport_local}. This rotation by $\Omega$ may be observed in \bifjl{}. 

Figure~\ref{fig:berry}(b) shows the rotation of the frame due to a helix whose geometry is that of Ref.~\cite{bibkey:tomita1986a}, with 1.8~m of fiber per turn, so the bend radius never falls below 0.29~m. Over $\theta_p = 1^\circ$--$89^\circ$, the rotation computed by \bifjl{} follows $\Omega$ to within $0.01^\circ$, $0.04^\circ$, and $0.10^\circ$ for $N=1$, 2, and 3. The residual is the bend birefringence of the coil. For their uniform helix, Ref.~\cite{bibkey:tomita1986a} measured 2.60~rad against $\Omega=2.69$~rad, within their typical error of $\pm0.11$~rad. Figure~\ref{fig:berry}(c) plots the same rotations against $\Omega$, together with all of Ref.~\cite{bibkey:tomita1986a}'s measurements, on uniform and nonuniform helices and planar paths, which follow the same line. Note that Ref.~\cite{bibkey:tomita1986a} worked at 633~nm while we compute at 1550~nm; the geometric rotation does not depend on wavelength.

Thus \bifjl{}'s geometry engine correctly calculates geometric phases, in agreement with measurements.

\subsection{Thermal drift of a routed laboratory fiber}
\label{sec:demos:drift}

\begin{figure*}[t]
\centering
\includegraphics[width=0.665\textwidth]{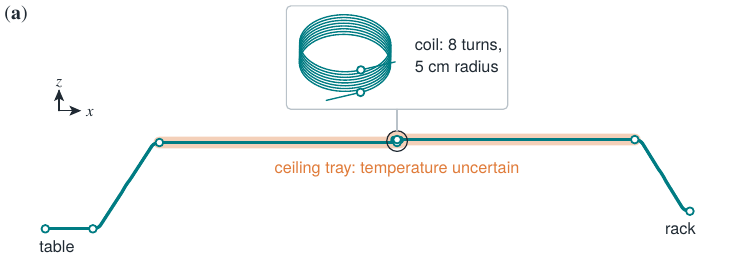}\\
\includegraphics[width=0.665\textwidth]{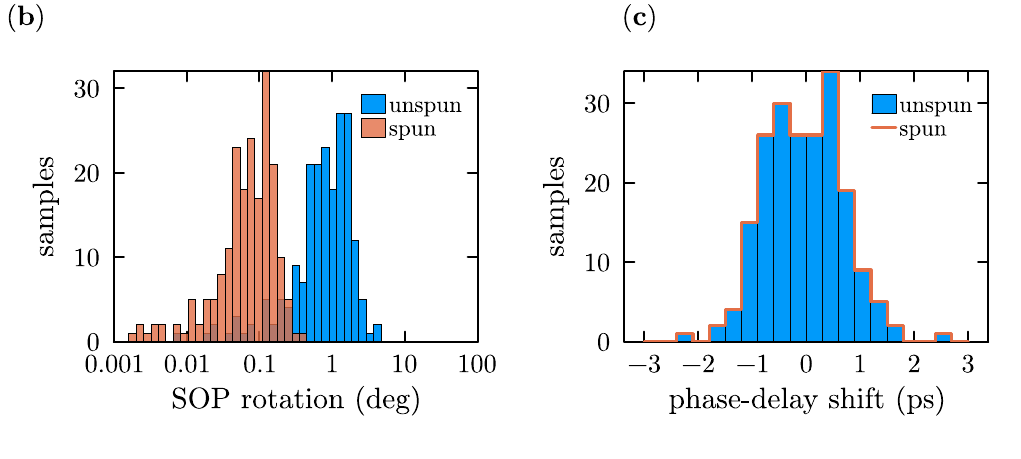}
\caption{The effect of an uncertain temperature on a fiber. (a) The chosen path for this demonstration, to scale: from the table up to a ceiling tray, where the fiber runs straight, then is coiled (inset), and then runs straight again, then down to a rack, for a total of 10.2~m in length. Only the tray (orange) has an uncertain temperature, $\Delta T\sim\mathcal N(0, 3~\mathrm{K})$, represented by 200 samples. (b) Histogram of the angle on the Poincar\'e sphere between each sample's output SOP and the room-temperature output SOP, for unspun fiber (blue) and fiber spun at 1~turn/m (orange). Diagonal linear input light at 1550~nm was used. (c) Histogram of the change in the phase delay $\Phi/\omega$ for each sample. The phase delay change is identical between the spun and unspun fibers for every sample.\srcdemo{drift.jl}}
\label{fig:drift}
\end{figure*}

Finally, we demonstrate \bifjl{}'s handling of uncertainty by simulating thermal drift in a routed laboratory fiber. As shown in Fig.~\ref{fig:drift}(a), the fiber for this demo starts on an optical table, and a 1.2-m connector (\code{jumpto!}) lifts it to a cable tray at the ceiling. In the tray, it runs straight for 2.5~m, then is coiled in 8 turns of 5-cm radius to take up excess length, and then runs straight for another 2.5~m; a 1.0-m connector finally brings it down to a rack. The fiber is 10.2~m long altogether. The air near the ceiling is the least controlled in the room, so the 7.5~m of fiber in the tray is subject to air temperature fluctuations. We model this by giving these parts of the fiber an uncertain temperature offset $\Delta T \sim \mathcal N(0, \sigma_T)$ with $\sigma_T=3$~K about the mean of $T_0 = 293.15$~K; the rest of the route stays at $T_0$. We take 200 samples of $\Delta T$ and, as described above, \bifjl{} solves all samples at once, returning 200 output SOPs and 200 common-mode phases. When the tray fiber warms and lengthens, the connector down to the rack keeps its length and changes shape, as a real fiber would. We run the same calculation twice, once with unspun fiber and once with fiber spun at 1.0~turn/m, both with the core ellipticity axis ratio of 1.01. We launch diagonal linear polarization at 1550~nm and compute the rotation of the SOP at the output; by histogramming this rotation across the 200 samples, we get a sense of how far the output SOP drifts. 

Fig.~\ref{fig:drift}(b) shows the results. For unspun fiber, the output SOP moves from its room-temperature value by $0.99^\circ$ on average and by at most $4.12^\circ$ on the Poincar\'e sphere. For contrast, the spun fiber moves by $0.09^\circ$ on average and at most $0.37^\circ$, with a mean rotation
about 9\% of the unspun value; this is the same suppression of drift by spinning seen in Sec.~\ref{sec:demos:spin-basic}. The phase delay $\Phi/\omega$, in contrast, spreads by 0.72~ps (standard deviation) for both fibers, as shown in Fig.~\ref{fig:drift}(c); each sample individually is identical.

The output SOP and common phase shift differently because polarization and timing depend on different parts of the propagation constant: the output SOP depends on the difference $\Dbeta$ between the propagation constants of the two polarizations and the orientation of its axes, while the timing depends only on the mean propagation constant $\bar\beta$ and the fiber length. The same temperature change causes both to shift, but does so through different properties of the glass: the fiber's thermal expansion coefficient and thermo-optic coefficient ($dn/dT$) shift the phase delay, while the polarization only shifts through the temperature dependence of the birefringence specifically. Since the two are separate, one can be suppressed without changing the other, as the spun fiber shows. Because \bifjl{} is physically parametrized, it is able to tease apart these different effects.

\section{Conclusion}
\label{sec:conclusion}

We have developed a physical model of polarization in optical fiber and implemented it in the open-source package \bifjl{}~\cite{bibkey:banner2026b}. Every input is a physical parameter: the fiber's route, specified by a user as a three-dimensional curve of straight segments, bends, helices, and catenaries; the glasses and geometry of the fiber's core and cladding; and the temperature and tension along the fiber. Analytical results for weakly guiding step-index fiber, measured properties of doped silica glasses, and models of each birefringence mechanism are used to turn these inputs into the generator of a Jones equation written in the transported frame, where geometric phase effects appear on their own. Spin enters as what it physically is: a continuous, deterministic rotation of the glass's own birefringence axes at a specified rate, rather than as discrete random rotators inserted along the fiber. The Jones equation is integrated with error control, together with its exact frequency derivative, and any input may carry an uncertainty that is propagated through an ensemble of realizations. The model reproduces the closed-form physics of spun, bent, twisted, and helically wound fiber, and it agrees with published measurements.

Several effects are not yet modeled: cladding noncircularity, an offset between the core and the fiber axis, external lateral stress, polarization-dependent loss, and birefringence induced by electric and magnetic fields. All of these would be useful future work. Additionally, \bifjl{} could be extended to support other kinds of fiber, including graded-index fiber, which better fits most commercial telecom fiber; polarization-maintaining fiber~\cite{bibkey:noda1986a,bibkey:penninckx2006a}; hollow-core fibers~\cite{bibkey:nasti2022a,bibkey:antesberger2024a}, whose air core has little birefringence; and multicore fibers~\cite{bibkey:canas2017a,bibkey:gomez2021a,bibkey:bacco2021a}, whose cores share one environment. The latter two are of interest in quantum networks, for example. One extension already present in \bifjl{} is nonlinear scattering; this is the subject of forthcoming work~\cite{shahi2027a}.

Even without the extensions just listed, \bifjl{} has a wide range of uses. First, it opens new opportunities for validation. Because each birefringence mechanism is computed from measurable parameters, the model makes quantitative predictions that experiments can test in controlled ways, one mechanism at a time. To our knowledge, few published experiments isolate individual contributions, such as asymmetric thermal stress or the interplay of spin and bending; many works do not document their fibers in enough detail to permit a direct comparison. Second, \bifjl{} can model physical systems, from a paddle controller (Sec.~\ref{sec:demos:paddles}) to a routed laboratory fiber (Sec.~\ref{sec:demos:drift}). In fiber sensors~\cite{bibkey:lu2019a}, birefringence may reduce sensitivity through polarization fading, but the birefringence may also enable directional sensing~\cite{bibkey:zhan2021a,bibkey:mecozzi2024a}; \bifjl{} can relate a sensor's response to the temperature, tension, and routing of its fiber. In polarization-encoded quantum networks, \bifjl{} can model how a link's polarization drifts with temperature~\cite{bibkey:karlsson2000a,bibkey:waddy2005a,bibkey:ramaswamy2026a}, informing the design of the compensation schemes that track that drift~\cite{bibkey:schrenk2007a,bibkey:xavier2008a,bibkey:treiber2009a,bibkey:chen2009a,bibkey:ding2017a,bibkey:jones2018a,bibkey:shi2026b} and the channel models of quantum network simulators~\cite{bibkey:wu2021a,bibkey:coopmans2021a}. By tying polarization to the physical state of a fiber, including both its three-dimensional path and its environment, we expect \bifjl{} to be a useful tool for researchers across a wide variety of technologies built on optical fiber.

\begin{acknowledgments}
This work was supported by
MAQP in partnership with the CCDC Army Research Laboratory (ARL) W911NF2420107. We are grateful to Ari Smith and William Jin for adding to our understanding of this work and for contributions to the codebase through the plotting recipes and \code{PolarizationMath} module respectively. 
\end{acknowledgments}

\section*{Code availability}
\bifjl{} is licensed under the MIT License. The source is available at
\url{https://github.com/brittonlab/Bifrost.jl}, with documentation at
\url{https://brittonlab.github.io/Bifrost.jl-docs}.

If you use \bifjl{}, please cite us at \bifrostdoi{}.

\appendix
\section{The generator from the wave equation}
\label{app:generator}

Let a fiber be laid along $z$ and let the electric field's time dependence be $e^{-i\omega t}$. The transverse field obeys $\partial_z^2 \bm{E} = -k_0^2 \epsilon \bm{E}$, where $\epsilon$ is the $2 \times 2$ transverse permittivity tensor of the guided mode. The tensor $\epsilon$ can be separated into a common term $\bar{n}^2$, representing the average index of the two guided polarization modes, plus a traceless part. So we factor out the common phase by defining an envelope  $\bm{E} = \bm{\mathcal E} e^{ik_0\bar nz}$. When the anisotropy is weak such that $|\epsilon - \bar n^2| \ll \bar n^2$, the second derivative of the envelope $\partial_z^2 \bm{\mathcal E}$ is negligible. This is the slowly varying envelope approximation, and it leaves
\begin{equation}
  \frac{\dd\bm{\mathcal E}}{\dd z} = \frac{ik_0}{2\bar n} (\epsilon - \bar n^2) \bm{\mathcal E} \equiv K \bm{\mathcal E}.
\end{equation}
We simply identify $\mathcal{E}$ with the Jones vector, and identify $z$ with the fiber coordinate $s$, to obtain Eq.~\eqref{eq:jones}.

The traceless symmetric part of $\epsilon - \bar n^2$ gives the linear retarders of Eq.~\eqref{eq:retarders}, with $\Dbeta = k_0\Delta n$. For example, a slow axis along $x$ gives $K = (i/2)\Dbeta \sigma_z$, in agreement with the sign convention of Sec.~\ref{sec:model:gen}. The antisymmetric part of $\epsilon - \bar n^2$ gives the circular term.

\section{The generator in the Bishop frame}
\label{app:bishop2}

An advantage of the Bishop frame is that the centerline curvature of the fiber has no effect on the generator $K$. To see this, write the field as $\bm{E} = a_1\eone + a_2\etwo$. Then evaluate Rytov's law Eq.~\eqref{eq:rytov}. The derivative is
\begin{equation}
    \frac{d\bm{E}}{ds} = (a_1'\eone + a_2'\etwo) + (a_1\eone' + a_2\etwo').
    \label{eq:dEdS_App}
\end{equation}
Primes indicate differentiation with respect to $s$. The first term is the variation of the Jones vector components in the Bishop frame, while the second term is the variation of the frame vectors. Examining the second term, we first find that $\eone'$ is dictated by Eq.~\eqref{eq:bishop}. The other vector is $\etwo' = (d\That/ds) \times \eone + \That \times d\eone/ds = \bm{k} \times \eone$ by the definition of $\bm{k}$ and using the fact that, according to Eq.~\eqref{eq:bishop}, $\eone'$ is parallel to $\That$. Now, since $\bm{k}$ is perpendicular to $\That$, we can write $\bm{k} = (\bm{k} \cdot \eone)\eone + (\bm{k} \cdot \etwo)\etwo$ (i.e.\ without a term along $\That$), so we find $\bm{k} \times \eone = -(\bm{k} \cdot \etwo)\That$. Thus $\etwo' = -(\bm{k} \cdot \etwo)\That$. Putting it all together, the second term of Eq.~\eqref{eq:dEdS_App} is
\begin{align*}
    a_1\eone' + a_2\etwo' &= -a_1(\bm{k} \cdot \eone)\That - a_2(\bm{k} \cdot \etwo)\That \\
    &= -(\bm{k}\cdot\bm{E})\That.
\end{align*}
Comparing with Rytov's law Eq.~\eqref{eq:rytov}, we conclude that $a_1'\eone + a_2'\etwo = 0$ and therefore that $a_1' = a_2' = 0$. Thus $K$, which governs $a_1'$ and $a_2'$, cannot have contributions due to the centerline geometry of the fiber. This leaves a generator that can only change Jones matrix components if the fiber is anisotropic, i.e.\ birefringent. 

\section{Asymmetric thermal stress in an elliptical core}
\label{app:ats}

This appendix derives Eq.~\eqref{eq:ats}. Above the softening temperature $T_S$, the glass flows, so the fiber is drawn free of stress. Below $T_S$, the glass is an elastic solid, and as it cools to $T$, the core and cladding try to shrink by different amounts, because their thermal expansion coefficients differ. Fused together, neither is able to shrink by the amount it would like; both are left deformed and under stress, and stress changes the refractive index. A circular core is deformed equally in every transverse direction, so both polarizations see the same index (but the index is different due to the stress; that is Eq.~\eqref{eq:drawshift}). An elliptical core is not deformed equally in every direction, so the two indices differ.

This physical intuition gives us a starting point for deriving the birefringence: the strain is the difference between each material's free expansion $\alpha_\mathrm{co,cl}\Delta T$ and an average expansion $\bar{\alpha}\Delta T$. Explicitly, if the fiber is laid along $z$, then the axial mechanical strain in the core is
\begin{equation}
    \epsilon_z^\text{mech} = \bar{\alpha}\Delta T - \alpha_\mathrm{co}\Delta T = -\Delta \alpha_\mathrm{co} \Delta T,
\end{equation}
where $\Delta T = T - T_S$ and 
\begin{equation}
    \bar{\alpha} = \frac{1}{A} \iint \alpha(x,y)\,dA
\end{equation}
is the area-weighted average thermal expansion coefficient. The integral goes over the entire cross section. Note that $\bar{\alpha} \approx \alpha_\mathrm{cl}$ for SMF-28-like fibers, where the cladding is much larger than the core, but we keep the derivation general below. 

Thus the axial stress in the core is
\begin{equation}
    \sigma_z = -E\Delta\alpha_\mathrm{co} \Delta T + \nu(\sigma_x + \sigma_y).
    \label{eqn:StressZ}
\end{equation}
Note that Eq.~\eqref{eqn:StressZ} is the starting point, Eq.~(3), of Ref.~\cite{bibkey:sakai1982a}.

Finding the transverse stresses $\sigma_x$ and $\sigma_y$ requires treating the core as an Eshelby inclusion and satisfying compatibility, equilibrium, and relevant boundary conditions. The result is~\cite{bibkey:jaswon1961a}
\begin{subequations}
\begin{align}
    \sigma_x &= - \frac{E(\alpha_\text{co} - \alpha_\text{cl})\Delta T}{1-\nu} \frac{a}{a+b}, \label{eqn:JBStressX} \\
    \sigma_y &= - \frac{E(\alpha_\text{co} - \alpha_\text{cl})\Delta T}{1-\nu} \frac{b}{a+b}. \label{eqn:JBStressY}
\end{align}
\end{subequations}
Note that Ref.~\cite{bibkey:jaswon1961a}'s Eq.~(14) gives stress results in terms of $E_{11}^0$ and $E_{22}^0$, the free strain in the two directions. For us, these are both equal to $(1+\nu) \Delta \alpha \Delta T$, where the $1$ term comes from simple free thermal expansion and the $\nu$ term comes from the fact that the stress along the axial direction couples to the transverse directions via the Poisson ratio. 

This result already makes two approximations. First, it is in the infinite-cladding limit. Corrections, which are worked out in Ref.~\cite{bibkey:sakai1982a}, are hard to write analytically, but go as $(a/R_\text{clad})^2$. Since this is quite small for our fibers, we can safely neglect it. Second, this result assumes the material properties, such as $E$ and $\nu$, are the same for the core and the cladding. This introduces some errors on the order of a few percent because, although our typical doping is very weak, the material properties of silica and germania differ greatly.

We are now in a position to calculate the birefringence. Fundamental photoelasticity theory combined with stress-strain relations allows us to write the change in refractive index in direction $i$ in terms of the stresses $\sigma_{i,j,k}$ as
\begin{equation}
    \Delta n_i = -\frac{n_0^3}{2} \left[ C_1 \sigma_i + C_2 (\sigma_j + \sigma_k) \right]
    \label{eqn:StressOpticEqns}
\end{equation}
where $n_0$ is the material index without stresses, and the two ``stress-optic coefficients'' are
\begin{equation}
    C_1 = \frac{1}{E} (p_{11} - 2\nu p_{12}), \hspace{3em} C_2 = \frac{1}{E} [p_{12} - \nu(p_{11} + p_{12})].
    \label{eqn:StressOpticCoeffs}
\end{equation}
The birefringence can thus be written
\begin{equation}
    \Delta n_x - \Delta n_y = -\frac{n_0^3}{2} (C_1 - C_2)(\sigma_x - \sigma_y)
\end{equation}
with the difference in the stress-optic coefficients being 
\begin{equation}
    C_1 - C_2 = \frac{1}{E}(1+\nu)(p_{11} - p_{12}).
\end{equation}
Combining this with Eqs.~\eqref{eqn:JBStressX} and \eqref{eqn:JBStressY}, we obtain
\begin{equation}
    \Delta n_x - \Delta n_y = \frac{n_0^3}{2} \frac{(1+\nu)(p_{11} - p_{12})}{1-\nu} \Delta\alpha \Delta T \frac{a-b}{a+b}
\end{equation}
where $\Delta\alpha = \alpha_\text{co} - \alpha_\text{cl}$.

The above relation holds for the core only, but the mode has nonzero power outside the core as well. To first order in the index change, the scalar wave equation gives the shift of the propagation constant of the mode polarized along $i$ as
\begin{equation}
    \delta\beta_i = k_0\frac{n_0}{n_\mathrm{eff}} \frac{\iint \Delta n_{i}(x,y) |E(x,y)|^2\,dA}{\iint |E(x,y)|^2\,dA},
    \label{eqn:DeltaNCoreClad}
\end{equation}
where we have used $\beta = k_0 n_\mathrm{eff}$ and, in the weakly guiding limit, $\Delta(n^2) \approx 2 n_0 \Delta n_i$. Thus we must account for the cladding and the fraction of the mode in the core.

A circularly symmetric mode averages away the leading azimuthal stress in the cladding. For an elliptical core, the guided mode also deforms, and the cladding contributes to the difference between the effective indices of the two polarizations. Including this effect and evaluating Eq.~\eqref{eqn:DeltaNCoreClad} gives $k_0(n_\mathrm{co}/n_\mathrm{eff})q_B$, where $q_B$ is defined by Eq.~\eqref{eq:ats-weight}. 

The expression for $\Delta\beta_\mathrm{ATS}$ commonly used in the literature~\cite{bibkey:eickhoff1982a,bibkey:gupta2006a} has $1/(1-\nu^2)$ in place of $(1+\nu)/(1-\nu)$, a ratio of $(1+\nu)^2\approx1.37$. We believe our expression to be correct. It is possible that Ref.~\cite{bibkey:eickhoff1982a} used a 1D version of Hooke's law, $\sigma_x - \sigma_y = E(\epsilon_x - \epsilon_y)$, instead of the 3D version which contains the factors of $\nu$ due to the transverse Poisson coupling. Ref.~\cite{bibkey:eickhoff1982a} may also have followed Ref.~\cite{bibkey:jaswon1961a} as we did, but used the free strain $E^0=\Delta \alpha \Delta T$ rather than accounting for the fact that the axial stress contributes as well.

\section{Closed-form SU(2) exponential}
\label{app:expm}

Every step of the integrator [Eq.~\eqref{eq:cf4}] exponentiates $2\times2$ matrices, and the sensitivity step also needs the derivative of the exponential. Both have closed forms for $2\times2$ matrices, which \bifjl{} uses instead of a general-purpose matrix exponential. For any $2 \times 2$ matrix $A$, if we define the traceless $\tilde A = A -(1/2)\operatorname{tr}(A) \hat{I}$ (where $\hat{I}$ is the identity), then the Cayley--Hamilton theorem gives $\tilde{A}^2 = \mu^2 \hat{I}$ with $\mu^2 = -\det \tilde A$. So every even power of $\tilde A$ is a multiple of $\hat{I}$ and every odd power a multiple of $\tilde A$. The exponential series then splits into even and odd powers, and can be resummed to give
\begin{equation}
  e^{A} = e^{\operatorname{tr}(A/2)} \left[\cosh\mu\,\hat{I} + \frac{\sinh\mu}{\mu} \tilde{A} \right].
  \label{eq:expm2}
\end{equation}
\eqdocsec[A-step-that-stays-unitary]{exp_jones_generator}
For a generator in $\mathfrak{su}(2)$, the trace vanishes and $\mu^2 < 0$, so $\mu = i\vartheta/2$ is imaginary. Eq.~\eqref{eq:expm2} then reads
\begin{equation}
    e^A = \cos\left( \frac{\vartheta}{2} \right) \hat{I} + \left[ \frac{\sin(\vartheta/2)}{\vartheta/2} \right] \tilde A.
\end{equation}
Thus the matrix exponential is reduced to closed-form ordinary arithmetic.

Two small numerical points are in order. (1) Removing the trace first, as we did here, also absorbs the small trace that round-off can add to a generator. (2) Near $\mu=0$, \bifjl{} evaluates $\sinh\mu/\mu$ from its Taylor series to avoid losing precision in dividing by a small number\src{sinhc}. 

The sensitivity step (Sec.~\ref{sec:numerical-methods-dgd}) needs, for each factor of Eq.~\eqref{eq:cf4}, the element $F$ of the block exponential $\exp \!\left[ \begin{smallmatrix} A & B \\ 0 & A \end{smallmatrix} \right] = \left[ \begin{smallmatrix} e^A & F \\ 0 & e^A \end{smallmatrix} \right]$, with $A = hM$ and $B = hM_\omega$. The element $F$ can be written as the Fr\'echet derivative of the exponential at $A$ in the direction $B$~\cite{bibkey:vanloan1978a}:
\begin{equation}
  F = \int_0^1 e^{(1 - t) A} B e^{tA}\,dt.
\end{equation}
Writing $A = c\hat{I} + \tilde A$ with $c = (1/2) \operatorname{tr}(A)$, the scalar part commutes with everything and factors out as $e^c$. Substituting $e^{x\tilde A} = \cosh(x\mu) \hat{I} + [\sinh(x\mu)/\mu] \tilde A$ into both exponentials and multiplying out leaves four terms, proportional to $B$, $\tilde AB$, $B\tilde A$, and $\tilde AB\tilde A$. Their coefficients are products of hyperbolic functions of $(1-t)\mu$ and $t\mu$. Because these two arguments add to $\mu$, product-to-sum identities reduce each integral over $t$ to elementary functions:
\begin{equation}
  F = e^{c} \left[ \phi_0 B + \phi_1 \big(\tilde{A} B + B\tilde{A} \big) + \phi_2 \tilde{A} B \tilde{A} \right],
  \label{eq:frechet2}
\end{equation}
\eqdocsec[A-step-that-stays-unitary]{exp_block_upper_triangular_2x2}
with
\begin{align*}
  \phi_0 &= \frac12 \left( \cosh\mu + \frac{\sinh\mu}{\mu} \right), \\
  \phi_1 &= \frac{\sinh\mu}{2\mu}, \\
  \phi_2 &= \frac{1}{2\mu^2} \left( \cosh\mu - \frac{\sinh\mu}{\mu} \right).
\end{align*}
\eqsrc{_frechet_2x2_coeffs}
This is a closed-form ordinary arithmetic method for computing $F$, thus completing the block computation of $J$ and its derivative together. Note again that when $\mu$ is small, \bifjl{} uses the Taylor series of the $\phi$ coefficients.

\section{PMD in spun fiber}
\label{app:spin}

We derive a few theoretical results for spun fiber, starting with a straight fiber with constant spin.

Let the fiber have length $L$, be spun at constant rate $\xi$, and have intrinsic retardance $\Dbeta \equiv \Dbeta_\mathrm{int}$. Its generator is $K(s)=\Lret(\Dbeta,\xi s)$, the linear-retarder generator of Eq.~\eqref{eq:retarders}, with its axis at angle $\varphi=\xi s$. Letting $R(\theta) = \exp(-i\theta\sigma_y)$ represent a rotation of the transverse plane and substituting $J=R(\xi s)\tilde J$ into Eq.~\eqref{eq:jones} removes the $s$ dependence:
\begin{equation}
  \frac{\dd\tilde J}{\dd s}=\tilde K\tilde J,\qquad
  \tilde K=\tfrac{i}{2}\left(\Dbeta\,\sigma_z+2\xi\,\sigma_y\right),
  \label{eq:spinframe}
\end{equation}
\eqdocsec[Integrating-in-the-frame-of-the-core]{_generator_K_material}
so, integrating to the output of the fiber, $J(L)=R(\xi L)\exp(\tilde KL)$ exactly. During propagation, the eigenmodes of the co-rotating problem accumulate relative phase at the rate $\Omega=\sqrt{\Dbeta^2+4\xi^2}$. Using the above form for $\tilde{K}$, we can write
\begin{equation}
    \exp(\tilde KL)=\cos(\Omega L/2)+i\sin(\Omega L/2)\,\hat n\cdot\bm\sigma
\end{equation}
with $\hat n \cdot \bm\sigma =(\Dbeta \, \sigma_z + 2\xi \, \sigma_y)/\Omega$. On the Poincar\'e sphere, this is a rotation by $\phi=\Omega L$ about the axis $\hat n$, which is tilted from the circular ($S_3$) axis by $\alpha = \arctan(\Dbeta/2 \xi)$.

The PMD vector $\bm\tau$ is defined through $J^\dagger \partial_\omega J=\tfrac{i}{2} \bm\tau \cdot \bm\sigma$; the length of this vector is the DGD~\cite{bibkey:gordon2000a}. Since $\partial_\omega R=0$, $R(\xi L)$ drops out, and we find
\begin{equation}
  \bm\tau = (\partial_\omega\phi) \hat n + \sin\phi \, \partial_\omega \hat n
  + (1 - \cos\phi) \, \hat n \times \partial_\omega \hat n.
  \label{eqn:tauVec}
\end{equation}
(Deriving this expression makes use of the identity $(\bm{a}\cdot \sigma)(\bm{b} \cdot \sigma) = (\bm{a} \cdot \bm{b}) \hat{I} + i(\bm{a} \times \bm{b})\cdot \sigma$, and the fact that $\hat{n} \cdot \partial_\omega \hat{n} = 0$.) Because $\hat n$ is a unit vector, its derivative is perpendicular to itself, so the three terms in Eq.~\eqref{eqn:tauVec} are mutually orthogonal. Thus
\begin{align}
    |\bm\tau|^2 &= (\partial_\omega \phi)^2 + 4\sin^2(\phi/2) \, |\partial_\omega\hat n|^2 \nonumber \\
    &= \left[ \left( \frac{\Dbeta}{\Omega} \right)^2 L^2 + 4\sin^2 \left( \frac{\Omega L}{2} \right) \left( \frac{2\xi}{\Omega^2} \right)^2 \right] (\partial_\omega \Delta \beta)^2.
    \label{eq:dgdexact_app}
\end{align}
The DGD, stated in the main text as Eq.~\eqref{eq:dgdexact}, is the square root of this expression. The square root of the term in square brackets is an effective length $L_\mathrm{eff}$; the DGD is suppressed by a factor $L_\mathrm{eff}/L$ over an unspun fiber of the same length. The second term in square brackets oscillates with $L$ but does not grow with it; this term comes from the fact that the eigenmodes tilt with $\omega$. The first term grows with $L$ and suppresses the PMD by a factor $\Dbeta/\Omega$ in the long-fiber limit, showing why the PMD is small in the fast-spin limit $\xi \gg \Delta\beta$.

Indeed, in the fast-spin limit, $\tilde{K}$ in Eq.~\eqref{eq:spinframe} points almost along $\sigma_y$, so we can approximate it by a circular-retarder generator $\tilde{K} \approx \Ccirc(\Omega)$. (This is equivalent to dropping the second term in square brackets in Eq.~\eqref{eq:dgdexact_app}.) The lab-frame rotation is itself a circular retarder, $R(\xi L) = \exp[\Ccirc(-2\xi) L]$, and generators along $\sigma_y$ commute, so their arguments add, and we find the Jones matrix to be
\begin{equation}
  J(L) \approx \exp\!\left[ \Ccirc\!\left( \Dbeta_c^\mathrm{eff}\right) L \right], \quad
  \Dbeta_c^\mathrm{eff} = \Omega - 2\xi \approx \frac{\Dbeta^2}{4\xi}.
  \label{eq:residualcirc_app}
\end{equation}
That is, the rotation of the axes nearly cancels the apparent circular birefringence of the co-rotating frame, leaving only a weak circular retarder that turns the polarization opposite to the spin. It is second order in $\Dbeta$, but it accumulates with $L$, while the discarded linear part stays bounded. For this weak circular retarder, the DGD is $L\partial_\omega \Dbeta_c^\mathrm{eff} = L (\Dbeta/\Omega) \partial_\omega \Dbeta$, which is what Eq.~\eqref{eq:dgdexact} reduces to in this limit. Ref.~\cite{bibkey:laming1989a} derived this residual exactly for spun high-birefringence fiber: at $\Omega L=2\pi m$, the linear part vanishes and the remaining rotation opposes the spin, and their elliptical beat length $L'_p$ satisfies $2\pi/L'_p=\Omega-2\xi$. Ref.~\cite{bibkey:barlow1981a}, which introduced spun fiber, took the DGD to be the frequency derivative of the eigenmode splitting, $L\,\partial_\omega\Omega = L(\Dbeta/\Omega)\,\partial_\omega\Dbeta$. This is the growing term of Eq.~\eqref{eq:dgdexact}, and its fast-spin limit $(\Dbeta/2\xi) L \partial_\omega \Dbeta$ is their Eq.~(21).

The mathematical argument for the DGD above also predicts how spin interacts with the environment. Eq.~\eqref{eqn:tauVec} holds for a derivative with respect to any parameter $p$, not only $\omega$: $J^\dagger\partial_p J = \tfrac{i}{2} \bm\tau_p \cdot \bm\sigma$ defines a vector whose length is the largest rate, over input polarizations, at which the output polarization moves on the Poincar\'e sphere as $p$ changes. Take $p=T$, the temperature. Heating stretches the fiber, but the spin is frozen and stretches with it, so the number of spin turns $\xi L$ is conserved (Sec.~\ref{sec:model:spin}). Since $\tilde K L = \tfrac{i}{2} (\Dbeta L\,\sigma_z + 2\xi L\,\sigma_y)$, $J(L)$ then depends on $T$ only through $\Dbeta L$; $R(\xi L)$ again drops out, and the derivation of Eq.~\eqref{eq:dgdexact} holds with $\partial_\omega\Dbeta$ replaced by $\partial_T(\Dbeta L)/L$. Spinning therefore suppresses thermal polarization drift by exactly the factor $L_\mathrm{eff}/L$ by which it suppresses DGD.

Last, we note an analytical limit of the DGD for a sinusoidal spin profile. Let $\xi(s) = A\sin ps$ be a fiber's spin profile, giving a modulation period $\Lambda = 2\pi/p$. At $s$, the spin phase is $\phi_\mathrm{spin}(s) = \int_0^s \xi(s')\,ds' = (A/p)(1-\cos ps)$, which oscillates between zero and $2A/p$ rather than growing indefinitely with $s$. When the modulation is fast compared to the intrinsic birefringence, $p \gg \Dbeta$, the Jones matrix changes little over one spin period, so to leading order in $\Dbeta/p$, it is generated by the average of $K(s) = \Lret(\Dbeta, \phi_\mathrm{spin}(s))$ over one spin period. Averaging Eq.~\eqref{eq:retarders} over the sinusoidal spin rate yields $\langle \cos 2\phi_\mathrm{spin}(s) \rangle = J_0(2A/p)\cos(2A/p)$ and similarly for $\langle \sin 2\phi_\mathrm{spin}(s) \rangle$, where $J_0$ is the Bessel
function of order zero, so the average is a fixed-axis linear retarder
\begin{equation}
  \langle K \rangle = \Lret \!\left(\Dbeta \, J_0(2A/p), \, A/p \right).
  \label{eq:sinavg}
\end{equation}
$A$ and $p$ do not depend on $\omega$, so the DGD grows at the reduced rate $\rho\approx|J_0(2A/p)|$. Spin suppresses PMD most when the ratio $2A/p$ sits at a zero of $J_0$: 2.405, 5.520, and so on.

The same DGD suppression rate found by analysis of Eq.~\eqref{eq:sinavg} also follows from the first order of a more direct calculation of the DGD of a spun fiber, $\tau(L) \approx \partial_\omega \Dbeta \bigl|\int_0^L e^{2i \phi_\mathrm{spin}(s)} \,ds \bigr|$, which Refs.~\cite{bibkey:pizzinat2003a,bibkey:sadik2019a} derive from coupled-mode theory for any spin profile that is fast compared with the birefringence: over each period of sinusoidal spin, the integrand averages to $J_0(2A/p)$ times a constant phase. For birefringence whose axis does not wander along the fiber, the spin-induced reduction factor of Ref.~\cite{bibkey:galtarossa2008a} for sinusoidal spin is likewise $|J_0(2A/p)|$. That work also shows that sinusoidal spin induces no deterministic circular birefringence, unlike the constant spin of Eq.~\eqref{eq:residualcirc}. The DGD reduction factor that Ref.~\cite{bibkey:sadik2019a} computes, for a 1-m spin period and $L_B=10$~m, has its minima at zeros of these period averages. Their sinusoidal optimum, 2.76~turns/m, puts $2A/p=5.52$ at the second zero of $J_0$. For their amplitude-modulated profile $\xi(s) = A\cos(ps)\cos(qs)$ with $q \ll p$, averaging over the slow modulation as well gives $\rho \approx J_0(A/p)^2$, whose first zero, $A/2\pi = 2.405$~turns/m, is within about 1\% of their optimum of 2.38~turns/m. 

Thus, we are able to show a few analytical results regarding the PMD and polarization dynamics of spun fibers. Sec.~\ref{sec:demos} shows that \bifjl{} reproduces many of these results.

\bibliography{references}

\end{document}